\documentclass[12pt,a4paper]{article}
\usepackage[margin=25mm]{geometry}
\usepackage{amsmath,amssymb,amsthm,bm,mathtools}
\usepackage{graphicx,booktabs,array,xcolor}
\usepackage{subfig,placeins}
\usepackage[numbers,sort&compress]{natbib}
\usepackage{microtype}
\usepackage[colorlinks=true,linkcolor=blue,citecolor=blue,urlcolor=blue]{hyperref}
\usepackage[capitalize,nameinlink]{cleveref}
\allowdisplaybreaks[2]
\numberwithin{equation}{section}
\newtheorem{theorem}{Theorem}[section]
\newtheorem{lemma}[theorem]{Lemma}
\newtheorem{proposition}[theorem]{Proposition}

\theoremstyle{remark}
\newtheorem{remark}[theorem]{Remark}
\renewcommand{\i}{\mathrm{i}}
\renewcommand{\Re}{\operatorname{Re}}
\renewcommand{\Im}{\operatorname{Im}}
\newcommand{\R}{\mathbb R}
\newcommand{\C}{\mathbb C}
\newcommand{\Z}{\mathbb Z}
\newcommand{\mat}{\operatorname{mat}}
\newcommand{\sn}{\operatorname{sn}}
\newcommand{\cn}{\operatorname{cn}}
\newcommand{\dn}{\operatorname{dn}}
\newcommand{\am}{\operatorname{am}}
\newcommand{\sech}{\operatorname{sech}}
\newcommand{\csch}{\operatorname{csch}}
\newcommand{\diag}{\operatorname{diag}}
\newcommand{\calC}{\mathcal C}
\newcommand{\calE}{\mathcal E}

\title{Soliton solutions on elliptic backgrounds via reductions of the KP–Toda hierarchy}
\author{%
  Changyan Shi and Bao-Feng Feng\thanks{Corresponding author,
    \href{mailto:baofeng.feng@utrgv.edu}{baofeng.feng@utrgv.edu}.}\\[0.5em]
  {\small School of Mathematical and Statistical Sciences}\\
  {\small The University of Texas Rio Grande Valley}\\
  {\small Edinburg, TX 78539, USA}%
}
\date{}
\begin{document}
\maketitle
\begin{abstract}
We propose to develop a framework for constructing soliton solutions on elliptic backgrounds associated with the Kadomtsev--Petviashvili (KP)-Toda hierarchy. The key point is to introduce an auxiliary Toda flow from a second Miwa transformation, in which two lattice parameters coalesce at a retained parameter. As a result,  the continuous KP-Toda hierarchy of elliptic type and its elliptic Gram-type determinant solution are constructed. Three typical soliton equations, the Toda lattice, the sine-Gordon equation and the nonlinear Schr\"odinger equation, are used to illustrate the method.
The dimension reduction gives soliton solutions for the  Toda-lattice equation, including the seed, one- and two-soliton ones. A 2-period reduction with independent continuous flows yields real sine-Gordon solutions on a rotating elliptic background, including kinks,
breathers and their mixtures. Dimension and complex conjugate reductions
then give the focusing nonlinear Schr\"odinger equation on the $\dn$ and $\cn$ backgrounds and the defocusing equation on the $\sn$ background. The determinant forms for the general $N$-soliton and their regularity are established. The three NLS seed solutions and their one- and two-soliton solutions are described explicitly. The limits to bright solitons and breathers for the focusing NLS and dark solitons for the defocusing NLS are revealed.
\end{abstract}

\section{Introduction}
The Kadomtsev--Petviashvili (KP) hierarchy provides a common setting
for many integrable nonlinear wave equations and their exact solutions.
Building on Hirota's bilinear method \cite{Hirota2004}, Sato and the
Kyoto school related soliton equations to flows on an infinite-dimensional
Grassmann manifold and to representations of infinite-dimensional Lie
algebras \cite{SatoSato1983,JimboMiwa1983,MiwaJimboDate2000}.
The central object is the tau function, whose bilinear identities encode
the commuting flows of a hierarchy. In the A-type KP hierarchy, usually
called AKP, finite-soliton tau functions admit determinant
representations; related B- and D-type hierarchies admit Pfaffian
constructions \cite{JimboMiwa1983}. The positive KP flows yield the
Korteweg--de Vries (KdV) and Boussinesq equations through the familiar
two- and three-reductions. The two-dimensional Toda hierarchy introduces
a discrete index and a second family of commuting times, conventionally
called negative times, thereby providing a broader setting for Toda,
sine-Gordon, and nonlinear Schr\"odinger (NLS) reductions
\cite{UenoTakasaki1984Toda,MiwaJimboDate2000}.

The \emph{KP--Toda reduction method} turns this hierarchy structure into
a practical construction of solutions. One first expresses the target
equation in bilinear form through suitable dependent-variable
transformations. One then identifies a compatible set of bilinear
equations in the parent hierarchy and imposes dimensional reductions,
restrictions or periodicity in the discrete indices, and reality or
complex conjugate conditions. These reductions must hold both for the
bilinear equations and for their tau functions. For determinant
solutions, they become explicit constraints on spectral parameters,
phase factors, and matrix entries, so that the reduced equation and its
solutions are obtained together. Representative applications include
dark--dark solitons of coupled NLS equations
\cite{OhtaWangYang2011}, general vector NLS solitons \cite{Feng2014},
and higher-order NLS rogue waves obtained by spectral differentiation
of Gram determinants \cite{OhtaYang2012Rogue}. 
A systematic account
of bilinear constructions of rogue waves and their patterns in
integrable systems is given by Bo Yang and Jianke
Yang~\cite{YangYang2024RogueBook}.
The hierarchy thus supplies
a reusable algebraic construction, although the admissible reductions
and the nonsingularity of the resulting solutions must still be
established for each equation.

The discrete KP equation gives a particularly useful starting point for
this procedure. Hirota's discrete equation and Miwa's correspondence
between lattice shifts and translations of hierarchy times connect
discrete and continuous bilinear systems
\cite{Hirota1981Discrete,Miwa1982}. Casorati and discrete Gram
determinant solutions make this correspondence explicit
\cite{OhtaEtAl1993}. Suitable Miwa limits generate positive KP and
modified KP flows, while retaining a discrete index and introducing
a second expansion yields Toda-type flows. The same tau functions
therefore connect lattice equations, continuous hierarchies, and
their reductions. Extending this construction to elliptic backgrounds
requires an elliptic counterpart of both the determinant kernel and
the compatible flow and reduction relations.

Elliptic backgrounds are important because they describe nonlinear
periodic wave trains and connect periodic and localized wave motion
through their trigonometric and hyperbolic limits. A soliton on such
a background is a localized excitation of a nonconstant carrier;
its passage generally produces a translation of the background phase.
Exact solutions make it possible to determine this displacement,
the velocity of the excitation relative to the carrier, and the
changes produced by collisions. For KdV, bright and dark breathers
on cnoidal waves provide models for soliton interactions with the
oscillatory regions of dispersive shock waves
\cite{HoeferMucalicaPelinovsky2023}. For focusing NLS, localized
breathers and rogue waves on elliptic carriers reveal how a periodic
background affects modulational instability and extreme wave
amplification \cite{ChenPelinovsky2018,FengLingTakahashi2020}.
These solutions also connect the theory of isolated coherent waves
with finite-gap dynamics and soliton gases
\cite{BertolaJenkinsTovbis2023}.

Several complementary methods have been developed to construct such
solutions. In the algebro-geometric approach, a higher-genus
Riemann-theta solution is partially degenerated so that a genus-one
component survives and the collapsed spectral bands generate localized
excitations. For KdV, Bertola, Jenkins, and Tovbis
\cite{BertolaJenkinsTovbis2023} derived explicit determinant formulas
for solitons on a cnoidal background, together with their velocities,
scattering shifts, and a soliton-gas limit. 
Date and Tanaka used the spectral
data of the discrete Hill equation to express periodic Toda solutions in
terms of Riemann theta functions~\cite{DateTanaka1976Inverse}. Their
review of periodic KdV multisolitons explains how the construction with
Abelian integrals extends to the Toda lattice~\cite{DateTanaka1976Periodic}.
Egorova, Michor, and Teschl
\cite{EgorovaMichorTeschl2009} constructed soliton solutions of the
Toda hierarchy on quasi-periodic finite-gap backgrounds using inverse
scattering and the double commutation method, and computed the
background phase shifts induced by the solitons. For short-range
perturbations of periodic and quasi-periodic finite-gap Toda lattices,
Kr\"uger and Teschl \cite{KrugerTeschl2009} established long-time
asymptotics in the soliton region by nonlinear steepest descent.
Their analysis describes individual asymptotic solitons on shifted
finite-gap backgrounds, with phase corrections determined by the
scattering data. Takahashi \cite{Takahashi2023} obtained
sine-Gordon multisolitons on an elliptic background by inverse
scattering, including theta-function determinant formulas, the
background displacement caused by the solitons, and explicit kink
and breather examples.


Darboux and Darboux--B\"acklund transformations provide another direct
route: one solves the auxiliary linear problem for an elliptic seed
and dresses it with selected spectral data. Chen and Pelinovsky
\cite{ChenPelinovsky2018} constructed rogue periodic waves on the
$\dn$ and $\cn$ backgrounds of focusing NLS using explicit
Zakharov--Shabat eigenfunctions and Darboux transformations.
Feng, Ling, and Takahashi \cite{FengLingTakahashi2020} developed
theta-function determinant formulas for NLS multibreathers and
higher-order rogue waves on elliptic backgrounds, and analyzed their
asymptotic behavior and relation to modulational instability.
Li et al.\ used Baker--Akhiezer
functions and Darboux transformations to construct breathers and rogue
waves on theta-function backgrounds for the semi-discrete NLS equation
and its continuum limit~\cite{LiGengGeng2025AL}.
For sine-Gordon, Ling and Sun \cite{LingSun2023SineGordon}
constructed elliptic kink, breather, and mixed solutions on rotational
and librational backgrounds in Pfaffian form. Their work on defocusing
NLS \cite{LingSun2024} gives multi-elliptic-dark solitons and their
asymptotic decomposition into individual dark solitons.

Elliptic Cauchy-matrix and bilinear constructions bring these questions
closer to the hierarchy reduction method. Yoo-Kong and Nijhoff
\cite{YooKongNijhoff2013} used an elliptic Cauchy kernel to construct
elliptic soliton solutions of lattice KP-type equations, together with
continuum limits and reductions. In this formulation, the elliptic
background is incorporated into the kernel, and the finite matrix
encodes the soliton dressing. Li and Zhang \cite{LiZhang2022}
developed a bilinear framework based on Lam\'e-type plane-wave factors,
including tau functions, vertex operators, bilinear identities, and
reductions. Kakei \cite{Kakei2023} described elliptic-background KP
solutions in the pseudodifferential-operator formulation and recovered
the Li--Zhang determinant solutions through repeated Darboux
transformations. These results establish substantial connections
between elliptic functions, dressing transformations, and tau-function
theory. A systematic reduction procedure additionally requires
compatible continuous flows, explicit spectral constraints for the
target equations, and conditions ensuring reality and regularity.

In our previous work, Shi and Feng \cite{shi2026elliptic} developed
elliptic analogues of the discrete AKP and BKP hierarchies and their
tau functions. Darboux and binary Darboux transformations yield
Casorati and Gram determinants for AKP, while the Moutard
transformation gives Pfaffian solutions for BKP. Higher-order
discrete bilinear identities and their Miwa limits produce the
continuous elliptic KP, modified KP, and BKP hierarchies together
with their tau functions. The resulting reductions give KP line
solitons, KP-I lumps, and soliton solutions of the KdV, focusing
and defocusing mKdV, and Sawada--Kotera equations on elliptic
backgrounds. The main contribution of that work is to place the
elliptic tau functions, their discrete and continuous bilinear
identities, and their reductions within a common construction.

The present paper extends the AKP part of this construction to the
mixed KP--Toda flows needed for the Toda lattice, sine-Gordon, and
NLS equations. We start from the elliptic discrete KP tau function
and its Gram determinant representation. In addition to the positive
Miwa limit used in \cite{shi2026elliptic}, we introduce a second
Miwa expansion in which two lattice parameters coalesce at a retained
parameter. This produces an auxiliary family of continuous flows
and the mixed bilinear equations required by the reductions below.
The elliptic Cauchy determinant identity retains a finite subset
expansion, with different subsets carrying different translates of
the elliptic seed. It thereby makes the relation between the spectral
data, soliton factors, and background phase shifts explicit.

The three equations considered here are
\begin{align}
& \ddot Q_n=e^{Q_{n-1}-Q_n}-e^{Q_n-Q_{n+1}},                         \label{intro:toda}\\
& \phi_{TT}-\phi_{XX}-\sin\phi=0,                                    \label{intro:sg}\\
& \i u_t+u_{xx}+2\varepsilon |u|^2u=0,
       \quad \varepsilon=\pm1.                                      \label{intro:nls}
\end{align}
The continuous variable in \eqref{intro:toda} is denoted by $t$,
and the dot means differentiation with respect to $t$.
In \eqref{intro:nls}, the sign $\varepsilon=1$ corresponds to the
focusing NLS equation and $\varepsilon=-1$ to the defocusing equation.

A dimensional reduction yields the Toda lattice, while a two-period
reduction in the discrete index, with independent continuous flows,
gives sine-Gordon. Dimensional and complex conjugate reductions yield
focusing NLS on the $\dn$ and $\cn$ backgrounds and defocusing NLS
on the $\sn$ background. For the spectral families specified below,
we establish sufficient conditions for real-valuedness or the required
complex conjugation symmetry and for nonsingularity at arbitrary
finite $N$. We also apply spectral differential operators to the
same parent Gram kernel to construct higher-order focusing NLS rogue
waves on elliptic backgrounds, extending the determinant reduction
approach of \cite{OhtaYang2012Rogue,YangYang2021Patterns}.
The degeneration limits connect these solutions with plane-wave
breathers, bright and dark solitons, and Peregrine-type rogue waves.
Together with \cite{shi2026elliptic}, these results develop a
systematic method in which different nonlinear equations, their
elliptic-background solutions, and the associated reduction and
regularity conditions are derived from common tau functions.

The paper is organized as follows. Section~\ref{sec:hierarchy}
recalls the elliptic function and determinant identities, reviews
the discrete KP and positive Miwa constructions, and derives the
auxiliary Toda flows and mixed bilinear equations.
Section~\ref{sec:toda} presents the Toda reduction and its general
soliton solution, including the seed, one- and two-soliton cases.
Section~\ref{sec:sg} develops the sine-Gordon reduction, establishes
regularity for the stated spectral families, and gives explicit
seed, kink, and breather solutions. Section~\ref{sec:nls} derives
the focusing and defocusing NLS determinant solutions, classifies
the three elliptic seeds, and studies one-soliton dressings and
regularity. Section~\ref{sec:nls-rogue} constructs higher-order
rogue waves by spectral differentiation, develops their
Schur-polynomial representation, and examines fundamental and
higher-order examples, far-field behavior, and the Peregrine limit.
Section~\ref{sec:conclusion} summarizes the results and discusses
further directions. Appendix~\ref{sec:nls-limits} derives the
constant-background limits of the NLS soliton determinants,
including plane-wave breathers and bright and dark multisolitons.

\section{From elliptic discrete KP to the continuous elliptic KP-Toda hierarchy}
\label{sec:hierarchy}

\subsection{Elliptic functions and determinant identities}

We follow the Gram determinant notation of
\cite{shi2026elliptic}: $M=(m_{ij})$, with constants
$c_{ij}$ and spectral parameters $p_i,q_j$, and
$M_n=(m_{ij}^{(n)})$ when a discrete variable $n$ is retained.

Throughout the paper, we use the rectangular-lattice convention of
\cite{shi2026elliptic}:
\begin{equation}
 \Lambda_p=2\omega_1\Z+2\i\omega_2\Z,\quad
 \omega_1,\omega_2>0.
 \label{lattice}
\end{equation}
The associated Weierstrass functions are $\sigma$, $\zeta$ and $\wp$,
with half-period values
\[
 e_1=\wp(\omega_1),\quad
 e_2=\wp(\i\omega_2),\quad  e_3=\wp(\omega_1+\i\omega_2),\quad
e_1>e_3>e_2.
\]
In particular, $\omega_2$ is positive and real; the imaginary
half-period is $\i\omega_2$. The elliptic scale and modulus are
\begin{equation}
 \nu=\sqrt{e_1-e_2}>0,\quad
 \kappa=\sqrt{\frac{e_3-e_2}{e_1-e_2}}\in(0,1),\quad m=\kappa^2.
 \label{jacobi-data}
\end{equation}
We retain the Jacobi parameter notation $\sn(u\mid m)$,
$\cn(u\mid m)$ and $\dn(u\mid m)$; these correspond to
$\sn(u,\kappa)$, $\cn(u,\kappa)$ and $\dn(u,\kappa)$ in
\cite{shi2026elliptic}. In particular,
\begin{equation}
 K(m)=\int_0^{\pi/2}\frac{d\theta}{\sqrt{1-m\sin^2\theta}},\quad
 \omega_1=\frac{K(m)}{\nu},\quad
 \omega_2=\frac{K(1-m)}{\nu}.
 \label{jacobi-periods}
\end{equation}
The half-period values are therefore
\begin{equation}
 e_1=\frac{\nu^2(2-m)}3,\quad
 e_3=\frac{\nu^2(2m-1)}3,\quad
 e_2=-\frac{\nu^2(1+m)}3.
 \label{roots}
\end{equation}
The corresponding Weierstrass--Jacobi relations, away from poles, are
\begin{align}
 \wp(z)&=e_2+\frac{\nu^2}{\sn^2(\nu z\mid m)},
                                                        \label{wp-jacobi}\\
 \wp(x+\i\omega_2)
   &=e_2+\nu^2m\,\sn^2(\nu x\mid m)\notag\\
   &=e_3-\nu^2m\,\cn^2(\nu x\mid m) \notag\\
   & =e_1-\nu^2\dn^2(\nu x\mid m),\quad x\in\R.
                                                        \label{wp-shift-jacobi}
\end{align}
We also use the following standard notations/identities:
\begin{align}
 \zeta(z)&=(\log\sigma(z))',\quad \wp(z)=-\zeta'(z),\notag\\
 \sigma(z+2\omega)&=-e^{2\zeta(\omega)(z+\omega)}\sigma(z),
       \quad \omega\in\{\omega_1,\i\omega_2\},\notag\\
 \zeta(\omega_1)\i\omega_2-\zeta(\i\omega_2)\omega_1
       &=\frac{\pi\i}{2},                                      \label{quasi}\\
 \frac{\sigma(z+c)\sigma(z-c)}{\sigma(z)^2\sigma(c)^2}
     &=\wp(c)-\wp(z), \\
      \Phi_\xi(v) &=\frac{\sigma(\xi+v)}{\sigma(\xi)\sigma(v)}.
     \label{sigma-addition}
\end{align}
We also use the elliptic Cauchy determinant \cite{frobenius1882ueber,NijhoffDelice2018,zabrodin2024elliptic}:
\begin{equation}
 \det_{1\leq i,j\leq N}\bigl[\Phi_\xi(p_i+q_j)\bigr]
 =\frac{\sigma(\xi+\sum_{i=1}^N(p_i+q_i))}{\sigma(\xi)}
   \frac{\prod_{i<j}\sigma(p_i-p_j)\sigma(q_i-q_j)}
        {\prod_{i,j}\sigma(p_i+q_j)}.
 \label{cauchy}
\end{equation}
This identity holds for admissible complex parameters $p_i,q_j,\xi$.

For the real reductions, we shall use the following positivity
identity, with $q=e^{-\pi\omega_2/\omega_1}\in(0,1)$:
\begin{equation}
 e^{-\zeta(\i\omega_2)x}
 \frac{\sigma(x+\i\omega_2)}{\sigma(\i\omega_2)}
 =e^{\zeta(\omega_1)x^2/(2\omega_1)}
 \frac{\vartheta_4(\pi x/(2\omega_1),q)}{\vartheta_4(0,q)}>0,
 \quad x\in\R.
 \label{sigma-positive}
\end{equation}
For $x\in\R$ and $v\in\C$, the same relation gives
\begin{equation}
 e^{-\zeta(\i\omega_2)v}
 \frac{\sigma(x+v+\i\omega_2)}{\sigma(x+\i\omega_2)}
 =e^{\zeta(\omega_1)(2xv+v^2)/(2\omega_1)}
 \frac{\vartheta_4(\pi(x+v)/(2\omega_1),q)}
      {\vartheta_4(\pi x/(2\omega_1),q)}.
 \label{sigma-ratio-theta}
\end{equation}
In particular, the normalized sigma quotient in
\eqref{sigma-ratio-theta} is strictly positive when $v\in\R$.

\subsection{The discrete KP equation and the positive Miwa limit}

We recall the discrete and continuous Gram determinant solutions
from \cite{shi2026elliptic}.
Let $T_d$ denote a lattice shift with
parameter $d$. The discrete KP equation of elliptic type is
\begin{equation}
 \begin{split}
 &\sigma(a_1)\sigma(a_2-a_3)\tau_1\tau_{23}
 +\sigma(a_2)\sigma(a_3-a_1)\tau_2\tau_{13}
 +\sigma(a_3)\sigma(a_1-a_2)\tau_3\tau_{12}=0,
 \end{split}
 \label{discrete-kp}
\end{equation}
where $\tau_j=T_{a_j}\tau$ and $\tau_{jk}=T_{a_j}T_{a_k}\tau$.
Its Gram determinant solution is
\begin{align}
 \tau&=\sigma(\xi)\det_{1\leq i,j\leq N}(m_{ij}),
       \quad \xi=x_0+\sum_{\ell}n_\ell a_\ell,                 \label{discrete-tau}\\
 m_{ij}&=c_{ij}+\Phi_\xi(p_i+q_j)
       \prod_\ell\left[\frac{\Phi_{a_\ell}(-q_j)}
            {\Phi_{a_\ell}(p_i)}\right]^{n_\ell}.
\end{align}
Here $c_{ij}$ and $x_0$ are constants, and all fixed denominators
are assumed nonzero. The bilinear identities and the determinant
construction are established in \cite{shi2026elliptic}; see
also \cite{OhtaEtAl1993,YooKongNijhoff2013}.

Since
\[
\log\left[\frac{\Phi_{a_\ell}(-q_j)}{\Phi_{a_\ell}(p_i)}\right] 
=-[\zeta(p_i)+\zeta(q_j)]a_\ell
+\sum^{\infty}_{k\geq2}
 \frac{\wp^{(k-2)}(p_i)+(-1)^{k-1}\wp^{(k-2)}(q_j)}
 {k!} a^k_\ell
\]
we can introduce the positive Miwa transformation
\begin{equation}
 x_k=\frac1k\sum_\ell n_\ell a_\ell^k,\quad l=1, 2\ldots.
 \label{miwa}
\end{equation}
We then have the following tau functions
\begin{equation}
 \begin{aligned}
 \tau(\bm x)&=\sigma(\xi)\det_{1\leq i,j\leq N}(m_{ij}),
       \quad \xi=x_1+x_0,\\
 m_{ij}&=c_{ij}+\Phi_\xi(p_i+q_j)e^{\theta_{ij}(\bm x)},
 \end{aligned}
 \label{continuous-gram}
\end{equation}
with
\begin{equation}
 \theta_{ij}(\bm x)=-[\zeta(p_i)+\zeta(q_j)]x_1+
 \sum_{k\geq2}
 \frac{\wp^{(k-2)}(p_i)+(-1)^{k-1}\wp^{(k-2)}(q_j)}
 {(k-1)!}x_k+\alpha_i+\beta_j.
 \label{continuous-phase}
\end{equation}
With Hirota's differential operator defined by
\begin{equation}
 D_x^jD_y^k f\cdot g
 =\left.(\partial_x-\partial_{x'})^j
        (\partial_y-\partial_{y'})^k
 f(x,y)g(x',y')\right|_{x'=x,\ y'=y},
 \label{Hirota}
\end{equation}
the tau function \eqref{continuous-gram} satisfies the elliptic
KP hierarchy. Its first bilinear equation is
\begin{equation}
 (D_{x_1}^4-4D_{x_1}D_{x_3}+3D_{x_2}^2-g_2)\tau\cdot\tau=0,
 \label{kp-first}
\end{equation}
where $g_2$ is the Weierstrass invariant of $\Lambda_p$.

Retaining one lattice shift $c\notin\Lambda_p$ gives the modified
KP tau function
\begin{equation}
 \begin{aligned}
 \tau_n(\bm x)&=\sigma(\xi)
       \det_{1\leq i,j\leq N}(m_{ij}^{(n)}),
       \quad \xi=x_1+nc+x_0,\\
 m_{ij}^{(n)}&=c_{ij}+\Phi_\xi(p_i+q_j)
       \left[\frac{\Phi_c(-q_j)}{\Phi_c(p_i)}\right]^n
       e^{\theta_{ij}(\bm x)}.
 \end{aligned}
 \label{mkp-gram}
\end{equation}
The first two modified KP equations are
\begin{align}
 &(D_{x_1}^2-D_{x_2}+2\zeta(c)D_{x_1}+\zeta(c)^2-\wp(c))\tau_n\cdot\tau_{n+1}=0, \label{mkp}\\
 &\big[D_{x_1}^3+3D_{x_1}D_{x_2}-4D_{x_3}+6\zeta(c)D_{x_2}
      -3(\zeta(c)^2-\wp(c))D_{x_1}\notag\\
 &\hspace{20mm}-2(\zeta(c)^3-3\zeta(c)\wp(c)-\wp'(c))\big]
                  \tau_n\cdot\tau_{n+1}=0.                    \label{mkp-second}
\end{align}

\subsection{From elliptic discrete KP to the Toda flow}
\label{subsec:toda-flow}
Following the derivation from classical discrete KP to the discrete two-dimensional Toda lattice, we set \(a_1=c\), \(a_3=c+b\) and introduce 
\[
 n=k_1+k_3,\quad
 \tau_n(k_2,k_3)=\tau(n-k_3,k_2,k_3).
\]
Thus the $a_1$ shift increments $n$, the $a_2$ shift increments
$k_2$, and the $a_3$ shift increments both $n$ and $k_3$.
Substitution into \eqref{discrete-kp}, followed by one backward
shift in $n$, gives 
\begin{equation}
 \begin{split}
&-\sigma(c)\sigma(c+b-a_2)
           \tau_n(k_2,k_3)\tau_n(k_2+1,k_3+1)\\
 &+\sigma(c-a_2)\sigma(c+b)
           \tau_n(k_2+1,k_3)\tau_n(k_2,k_3+1)\\
 &+\sigma(a_2)\sigma(b)
           \tau_{n-1}(k_2+1,k_3)\tau_{n+1}(k_2,k_3+1)=0.
 \end{split}
 \label{toda-shift-identity}
\end{equation}
Notice that
\begin{equation}
 \begin{split}
 &\left[\frac{\Phi_c(-q_j)}{\Phi_c(p_i)}\right]^{k_1}
  \left[\frac{\Phi_{a_2}(-q_j)}{\Phi_{a_2}(p_i)}\right]^{k_2}
  \left[\frac{\Phi_{c+b}(-q_j)}{\Phi_{c+b}(p_i)}\right]^{k_3}\\
 &\quad=\left[\frac{\Phi_c(-q_j)}{\Phi_c(p_i)}\right]^n
  \left[\frac{\Phi_{a_2}(-q_j)}{\Phi_{a_2}(p_i)}\right]^{k_2} 
  \left[\frac{\Phi_{c+b}(-q_j)\Phi_c(p_i)}
              {\Phi_{c+b}(p_i)\Phi_c(-q_j)}\right]^{k_3} \\
  &\quad=\left[\frac{\Phi_c(-q_j)}{\Phi_c(p_i)}\right]^n
  \left[\frac{\Phi_{a_2}(-q_j)}{\Phi_{a_2}(p_i)}\right]^{k_2} 
  \left[\frac{\Phi_b(-\tilde q_j)}{\Phi_b(\tilde p_i)}\right]^{k_3}.      \end{split}
 \label{toda-spectral-factorization}
\end{equation}
by introducing the shifted spectral parameters \( \tilde p_i=p_i+c\), \(\tilde q_j=q_j-c\).
Since 
\[
\log\left[\frac{\Phi_b(-\tilde q_j)}{\Phi_b(\tilde p_i)}\right] =\log\left[\frac{\sigma(\tilde p_i)\sigma(\tilde q_j-b)}
                  {\sigma(\tilde p_i+b)\sigma(\tilde q_j)}\right]\\
=-[\zeta(\tilde p_i)+\zeta(\tilde q_j)]b+\tfrac12[\wp(\tilde p_i)-\wp(\tilde q_j)]b^2+\cdots,
\]
one can introduce two Miwa transformations
\begin{equation}
 x_j=\frac{k_2a_2^j}{j},\quad
 s_j=\frac{k_3b^j}{j},\quad j\geq1,
 \label{toda-miwa}
\end{equation}
by taking the limits $a_2\to0$ and $b\to0$ independently.
Define $\boldsymbol x=(x_1,x_2,\ldots)$ and
$\boldsymbol s=(s_1,s_2,\ldots)$ and
\[
 \widetilde D_+=(D_{x_1},\tfrac12D_{x_2},\tfrac13D_{x_3},\ldots),
 \quad
 \widetilde D_-=(D_{s_1},\tfrac12D_{s_2},\tfrac13D_{s_3},\ldots).
\]
Then \eqref{toda-shift-identity} can be converted into
\begin{equation}
 \begin{split}
 \sum_{j,k\geq0}a_2^jb^k\Big\{&
 -\sigma(c)\sigma(c+b-a_2)
   p_j(\tfrac12\widetilde D_+)p_k(\tfrac12\widetilde D_-)\tau_n\cdot\tau_n\\
 &+\sigma(c-a_2)\sigma(c+b)
   p_j(\tfrac12\widetilde D_+)p_k(-\tfrac12\widetilde D_-)\tau_n\cdot\tau_n\\
 &+\sigma(a_2)\sigma(b)
   p_j(\tfrac12\widetilde D_+)p_k(-\tfrac12\widetilde D_-)\tau_{n-1}\cdot\tau_{n+1}\Big\}=0,
 \end{split}
 \label{toda-schur}
\end{equation}
where \(p_j\) is the elementary Schur polynomial
\begin{align*}
\exp\left(\sum_{n=1}^\infty x_n t^n\right)=\sum_{n=0}^\infty p_n(\bm x)t^n, \quad
p_n(\bm x)=\sum_{\substack{k_1,\ldots,k_n\geq0\\k_1+2k_2+\cdots+n k_n=n}}\frac{x_1^{k_1}x_2^{k_2}\cdots x_n^{k_n}}{k_1!k_2!\cdots k_n!}.
\end{align*}
Expanding the sigma coefficients as well and equating powers of
$a_2$ and $b$ gives the mixed KP--Toda equations to all orders.
Together with the expansions of \eqref{discrete-kp} for triples
 near $0$ or $c$, these identities generate the two families of
 continuous flows and their mixed equations.
In particular, the first mixed member  at order $a_2b$ is
\begin{equation}
(D_{x_1}D_{s_1}+2\wp(c))\tau_n\cdot\tau_n
       =\frac{2}{\sigma(c)^2}\tau_{n+1}\tau_{n-1}.
 \label{parent-toda}
\end{equation}
The second mixed members obtained from the coefficients of
$a_2^2b$ and $a_2b^2$ are
\begin{align}
(D_{x_2}D_{s_1}-2\wp'(c))\tau_n\cdot\tau_n
       &=\frac{2}{\sigma(c)^2}(D_{x_1}+2\zeta(c))
                         \tau_{n-1}\cdot\tau_{n+1},\label{parent-toda-second}\\
 (D_{x_1}D_{s_2}+2\wp'(c))\tau_n\cdot\tau_n
       &=-\frac{2}{\sigma(c)^2}(D_{s_1}+2\zeta(c))
                         \tau_{n-1}\cdot\tau_{n+1}.
 \label{parent-toda-second-aux}
\end{align}
In summary, we derive the elliptic KP-Toda hierarchy together with its Gram-determinant solution.
\begin{theorem}
 \label{theorem:parent}   
 The elliptic KP--Toda hierarchy \eqref{toda-schur} has the tau functions
\begin{align}
 \tau_n&=\sigma(\xi)\det M_n,\quad
       \xi=x_1+s_1+nc+x_0,                                      \label{parent}\\
 m_{ij}^{(n)}
 &=c_{ij}+\Phi_\xi(p_i+q_j)
   \left[\frac{\Phi_c(-q_j)}{\Phi_c(p_i)}\right]^n
   e^{\theta_{ij}(\boldsymbol x)+\chi_{ij}(\boldsymbol s)},
                                                               \label{parent-M}
\end{align}
where $c, p_i,q_j, c_{ij}$ are constants, \(\theta_{ij}(\boldsymbol x)\) is given in \eqref{continuous-phase} and
\begin{equation}
 \chi_{ij}(\boldsymbol s)=-[\zeta(\tilde p_i)+\zeta(\tilde q_j)]s_1+\sum_{k\geq2}
 \frac{\wp^{(k-2)}(\tilde p_i)+(-1)^{k-1}\wp^{(k-2)}(\tilde q_j)}
      {(k-1)!}s_k.
 \label{auxiliary-phase}
\end{equation}
 \end{theorem}
In
 particular, it satisfies \eqref{mkp}, the first mixed member
 \eqref{parent-toda}, and both equations
 \eqref{parent-toda-second} and \eqref{parent-toda-second-aux}
 of the second mixed member.
\begin{remark}
The auxiliary Toda flow follows from a second Miwa transformation of
 \eqref{discrete-kp}, in which two lattice parameters coalesce at the retained parameter $c$.
\end{remark}

\section{Toda lattice solitons on an elliptic background}
\label{sec:toda}
\subsection{Dimension reduction}

For the dimension reduction below, take the constant matrix in
\eqref{parent-M} to be diagonal:
\begin{equation}
 c_{ij}=\delta_{ij}c_i,\quad C=\diag(c_1,\ldots,c_N).
 \label{reduction-diagonal-C}
\end{equation}
Impose the conditions
\begin{equation}
 \zeta(p_i)+\zeta(q_i)=\zeta(\tilde p_i)+\zeta(\tilde q_i),\quad 
 q_i\equiv\tilde p_i\pmod{\Lambda_p}.
 \label{scalar-reduction}
\end{equation}
The second relation selects the nonsingular branch; the other branch
$q_i\equiv-p_i$ meets a pole of the Cauchy kernel.
It is noted that \(\det M_n \) can be written as
\begin{equation}
 |M_n|={}\left(\prod_{i=1}^{N}e^{\theta_{ii}+\chi_{ii}}\right)\\
\left|
 \delta_{ij}c_i e^{-\theta_{ij}-\chi_{ij}}
 +\Phi_\xi(p_i+q_j)
  \left[\frac{\Phi_c(-q_j)}{\Phi_c(p_i)}\right]^n
 \right|_{i,j=1}^{N}.
 \label{toda-phase-factorization}
\end{equation}
Since
\[
 (\partial_{x_1}-\partial_{s_1})(\theta_{ii}+\chi_{ii})=0,
 \quad (\partial_{x_1}-\partial_{s_1})\xi=0,
\]
we have
\[
 (\partial_{x_1}-\partial_{s_1})\tau_n=0.
\]
The mixed bilinear equation \eqref{parent-toda} therefore reduces to
\begin{equation}
 (D_{x_1}^2+2\wp(c))\tau_n\cdot\tau_n
       =\frac{2}{\sigma(c)^2}\tau_{n+1}\tau_{n-1}.
 \label{reduced-toda}
\end{equation}
This reduction will give the one-dimensional Toda lattice and the NLS equations.


\subsection{Solitons of the Toda lattice on an elliptic background}
Let $x_1=t$, $s_1=0$. 
Eq. \eqref{reduced-toda} becomes
\begin{equation}
    \label{Toda-blinear}
     \tau_n\ddot \tau_n-\dot \tau_n^{\,2}+\wp(c)\tau_n^2
        =\frac{1}{\sigma(c)^2}\tau_{n+1}\tau_{n-1}.
\end{equation}
Introduce the bond variable
\begin{equation}
 b_n=\frac{\tau_{n+1}\tau_{n-1}}{\sigma(c)^2\tau_n^2}.
 \label{toda-bond}
\end{equation}
Dividing by $\tau_n^2$
and using
Eq. \eqref{Toda-blinear} gives
\begin{equation}
 (\log \tau_n)_{tt}=b_n-\wp(c).
 \label{toda-log}
\end{equation}
Now define the lattice displacement by
\begin{equation}
 Q_n(t)=\log\frac{\tau_{n-1}(t)}{\tau_n(t)}+n\log[\sigma(c)^2].
 \label{toda-Q}
\end{equation}
It follows
\begin{equation}
 \begin{split}
 Q_n-Q_{n+1}
   &=\log\frac{\tau_{n-1}\tau_{n+1}}{\tau_n^2}-\log[\sigma(c)^2],\\
 e^{Q_n-Q_{n+1}}&=b_n.
 \end{split}
 \label{toda-exponential}
\end{equation}
Differentiating \eqref{toda-Q} twice with respect to $t$ and applying
\eqref{toda-log} at the adjacent sites $n-1$ and $n$, we obtain
\begin{equation}
 \begin{split}
 \ddot Q_n
   &=(\log \tau_{n-1})_{tt}-(\log \tau_n)_{tt}\\
   &=(b_{n-1}-\wp(c))-(b_n-\wp(c))\\
   &=e^{Q_{n-1}-Q_n}-e^{Q_n-Q_{n+1}},
 \end{split}
 \label{toda-derived}
\end{equation}
which is exactly the Toda-lattice equation \eqref{intro:toda}.
Next, let us give genus-1 $N$-soliton solutions. 
\begin{theorem}\label{thm:toda}
Choose $N$ distinct wave numbers or spectral parameters from either of the two intervals
\begin{equation}
 p_j\in\left(-\frac c2,0\right)\cup
       \left(0,\omega_1-\frac c2\right),\quad 
 j=1,\ldots,N, \quad 0<c<2\omega_1,
 \label{toda-data}
\end{equation}
and let
\begin{align}
 \xi_n&=t+nc+x_0,
 \quad r_j=\frac{\sigma(p_j)}{\sigma(\tilde p_j)}\ne0,
       \notag\\
 \theta_{j,n}&=2n\log|r_j|-[\zeta(p_j)+\zeta(\tilde p_j)]t+\delta_j,
 \label{toda-parameters}
\end{align}
where $x_0$ and $\delta_j$ are real constants.
Then the bilinear equation \eqref{Toda-blinear} admits a Gram-type determinant
\begin{equation}
 \tau_n(t)=\frac{e^{-\zeta(\i\omega_2)\xi_n}
                   \sigma(\xi_n+\i\omega_2)}{\sigma(\i\omega_2)}
                   \det(I_N+K_n),
 \label{toda-det}
\end{equation}
where
\begin{equation}
 \begin{aligned}
 (K_n)_{ij}={}&\sqrt{\sigma(p_i+\tilde p_i)\sigma(p_j+\tilde p_j)}
 e^{(\theta_{i,n}+\theta_{j,n})/2-\zeta(\i\omega_2)(p_i+\tilde p_j)}\Phi_{\xi_n+\i\omega_2}(p_i+\tilde p_j).
 \end{aligned}
 \label{toda-kernel}
\end{equation}
Moreover, $\tau_n(t)>0$ for every $n\in\Z$, $t\in\R$.
Consequently,
\begin{equation}
 \begin{aligned}
 Q_n={}&\log\left[e^{c\zeta(\i\omega_2)}
       \frac{\sigma(\xi_n-c+\i\omega_2)}{\sigma(\xi_n+\i\omega_2)}\right]+\log\frac{\det(I_N+K_{n-1})}{\det(I_N+K_n)}+n\log[\sigma(c)^2]
 \end{aligned}
 \label{toda-Q-det}
\end{equation}
is a globally smooth real solution of \eqref{intro:toda}. Its
 bond variable is
\begin{equation}
 b_n=\bigl[\wp(c)-\wp(\xi_n+\i\omega_2)\bigr]
       \frac{\det(I_N+K_{n+1})\det(I_N+K_{n-1})}
            {\det(I_N+K_n)^2}.
 \label{toda-bond-det}
\end{equation}
\end{theorem}

\begin{proof}
As discussed previously, let $q_j=\tilde p_j$, so that
$\tilde q_j=p_j$, and take
$c_{ij}=\delta_{ij}$ in its determinant. In this way, the  reduction condition \eqref{scalar-reduction} is satisfied.
Let $x_0 \to x_0+\i\omega_2$ and
choose the separable phases so that
\[
 e^{\alpha_i+\beta_j}
=\sqrt{\sigma(p_i+\tilde p_i)\sigma(p_j+\tilde p_j)}
    e^{(\delta_i+\delta_j)/2-\zeta(\i\omega_2)(p_i+\tilde p_j)}.
\]
Since
\[
 \frac{\Phi_c(-\tilde p_j)}{\Phi_c(p_i)}=r_ir_j,
\]
we define $\varepsilon_j=\operatorname{sgn}(r_j)$ and
$S_n=\diag(\varepsilon_1^n,\ldots,\varepsilon_N^n)$.
Since $(r_ir_j)^n=\varepsilon_i^n\varepsilon_j^n|r_ir_j|^n$
and $S_n^{-1}=S_n$, conjugation by $S_n$ removes all sign
factors without changing the determinant. This justifies
the real logarithms $\log|r_j|$ even for mixed choices of interval.

The phase factor
$e^{-\zeta(\i\omega_2)(p_i+\tilde p_j)}$ gives the normalized Cauchy
kernel in \eqref{toda-kernel}.
Conjugation by the diagonal matrix
\[
 \diag
 \left(e^{[\zeta(p_1)-\zeta(\tilde p_1)]t/2},\ldots, 
 e^{[\zeta(p_N)-\zeta(\tilde p_N)]t/2}\right)
\]
allows us to change the time factor
$e^{-[\zeta(p_i)+\zeta(\tilde p_j)]t}$ in \eqref{parent}
to the symmetric time factor
in \eqref{toda-kernel}, without changing the determinant.
Thus, the two tau functions only differ by a gauge 
\[
G=\frac{e^{-\zeta(\i\omega_2)\xi_n}}{\sigma(\i\omega_2)}.
\]
However, this gauge is exponential-linear in $t$ and $n$, and therefore
preserves \eqref{reduced-toda}. It follows that the determinant
\eqref{toda-det} satisfies \eqref{Toda-blinear}.

To prove positivity directly in determinant form, observe that
$K_n$ is real and symmetric, using
$p_i+\tilde p_j=p_j+\tilde p_i$. For each $\ell=1,\ldots,N$,
the elliptic Cauchy identity \eqref{cauchy} gives its leading
principal minor
\begin{equation}
 \begin{aligned}
 \det_{1\leq i,j\leq\ell}\bigl[(K_n)_{ij}\bigr]
  ={}&e^{\sum_{j=1}^{\ell}[\theta_{j,n}-\zeta(\i\omega_2)(p_j+\tilde p_j)]}
    \frac{\sigma(\xi_n+\sum_{j=1}^{\ell}(p_j+\tilde p_j)+\i\omega_2)}
         {\sigma(\xi_n+\i\omega_2)}\\
 &\times\prod_{1\leq i<j\leq\ell}
      \left[\frac{\sigma(p_i-p_j)}
                       {\sigma(p_i+\tilde p_j)}\right]^2>0.
 \end{aligned}
 \label{toda-minors}
\end{equation}
For any mixture of the two intervals, $0<p_j+\tilde p_j<2\omega_1$ and
$0<p_i+\tilde p_j<2\omega_1$, so the fixed denominators are nonzero;
distinct spectral points make every factor in the product positive.
The normalized sigma quotient is positive by
\eqref{sigma-ratio-theta}.
Sylvester's criterion now shows that $K_n$ is positive definite.
Hence $I_N+K_n$ is positive definite, and the positive prefactor
in \eqref{sigma-positive} gives $\tau_n>0$. 

The derivation above proves that \eqref{toda-Q-det} solves the
Toda lattice. Formula \eqref{toda-bond-det} follows from
\eqref{toda-bond} and the sigma addition identity
\eqref{sigma-addition}. All entries are smooth for real $t$,
and the positive determinants in the denominators establish
global regularity of both $Q_n$ and $b_n$.
\end{proof}

Thus either interval, or a mixture of the two, gives a positive
Gram matrix and globally regular displacement and bond variables.
The construction gives a genus-one family of solutions to the Toda-lattice equation 
on quasi-periodic backgrounds
\cite{EgorovaMichorTeschl2009}.

\subsection{The seed, one- and two-soliton solutions}
\subsubsection*{The seed solution:} For $N=0$, the determinant is one, so
\begin{equation}
 \begin{aligned}
 \tau_n^{(0)}&=\frac{e^{-\zeta(\i\omega_2)\xi_n}
                         \sigma(\xi_n+\i\omega_2)}{\sigma(\i\omega_2)},\\
 Q_n^{(0)}&=\log\left[e^{c\zeta(\i\omega_2)}
       \frac{\sigma(\xi_n-c+\i\omega_2)}{\sigma(\xi_n+\i\omega_2)}\right]
       +n\log[\sigma(c)^2].
 \end{aligned}
 \label{toda-seed-Q}
\end{equation}
The bond variable takes a particularly simple form:
\begin{align}
 b_n^{(0)}
 &=\frac{\sigma(\xi_n+c+\i\omega_2)\sigma(\xi_n-c+\i\omega_2)}
         {\sigma(c)^2\sigma(\xi_n+\i\omega_2)^2}\notag\\
 &=\wp(c)-\wp(\xi_n+\i\omega_2)\notag\\
 &=\wp(c)-e_2-\nu^2m\,\sn^2(\nu\xi_n\mid m).
 \label{toda-seed-b}
\end{align}
This seed gives Toda's
cnoidal wave~\cite[Sec.~3.4]{Toda1976NonlinearLattice}.

\subsubsection*{The one-soliton solution}
For $N=1$, 
the Gram matrix has a single entry,
\[
 H_n=(K_n)_{11}
 =\sigma(p_1+\tilde p_1)e^{\theta_n-\zeta(\i\omega_2)(p_1+\tilde p_1)}
                  \Phi_{\xi_n+\i\omega_2}(p_1+\tilde p_1),
\]
where
\begin{equation}
 \theta_n=2n\log\left|\frac{\sigma(p_1)}{\sigma(\tilde p_1)}\right|
       -[\zeta(p_1)+\zeta(\tilde p_1)]t+\delta,\quad \delta\in\R.
 \label{toda-one-phase}
\end{equation}
In both intervals, $p_1\in (-c/2,0)\cup( 0,\omega_1-c/2)$, $0<p_1+\tilde p_1<2\omega_1$, and positivity follows
 from \eqref{sigma-ratio-theta}. 
Therefore
\begin{equation}
 \begin{aligned}
 \tau_n=\frac{e^{-\zeta(\i\omega_2)\xi_n}}{\sigma(\i\omega_2)}
 \Bigl[&\sigma(\xi_n+\i\omega_2)+e^{\theta_n-\zeta(\i\omega_2)(p_1+\tilde p_1)}
             \sigma(\xi_n+p_1+\tilde p_1+\i\omega_2)\Bigr].
 \end{aligned}
 \label{toda-one-tau}
\end{equation}
The displacement and bond are therefore
\begin{align}
 Q_n&=Q_n^{(0)}+\log\frac{1+H_{n-1}}{1+H_n},                 \label{toda-one-Q}\\
 b_n&=b_n^{(0)}
          \frac{(1+H_{n+1})(1+H_{n-1})}{(1+H_n)^2}.          \label{toda-one-b}
\end{align}

The actual growth of $H_n$ includes the Gaussian factor in
\eqref{sigma-ratio-theta}. Separating the positive,
$2\omega_1$-periodic theta factors gives
\begin{equation}
 H_n=e^{\kappa_{\rm T} n+\Omega t+\delta_*}
           \frac{\vartheta_4(\pi(\xi_n+p_1+\tilde p_1)/(2\omega_1),q)}
                {\vartheta_4(\pi\xi_n/(2\omega_1),q)},
 \label{toda-one-Bloch}
\end{equation}
where
\begin{equation}
 \begin{split}
 \kappa_{\rm T}&=2\log\left|\frac{\sigma(p_1)}{\sigma(\tilde p_1)}\right|
                 +\frac{\zeta(\omega_1)}{\omega_1}c(p_1+\tilde p_1),\\
 \Omega&=-\zeta(p_1)-\zeta(\tilde p_1)+\frac{\zeta(\omega_1)}{\omega_1}(p_1+\tilde p_1),\\
 \delta_*&=\delta+\frac{\zeta(\omega_1)}{2\omega_1}
                         (2x_0(p_1+\tilde p_1)+(p_1+\tilde p_1)^2).
 \end{split}
 \label{toda-velocity-data}
\end{equation}
The mean envelope velocity is
$v=-\Omega/\kappa_{\rm T}$ when $\kappa_{\rm T}\ne0$.
Both choices have $\kappa_{\rm T}<0$, but their velocities have
opposite signs:
\begin{equation}
 \begin{aligned}
 0<p_1<\omega_1-\frac c2&:\quad \Omega<0,\quad v<0, \\
 -\frac c2<p_1<0&:\quad \Omega>0,\quad v>0.
 \end{aligned}
 \label{toda-one-velocity-signs}
\end{equation}

\begin{figure}[!htbp]
  \centering
  \subfloat[Left-moving soliton.]{%
    \includegraphics[width=0.48\textwidth]{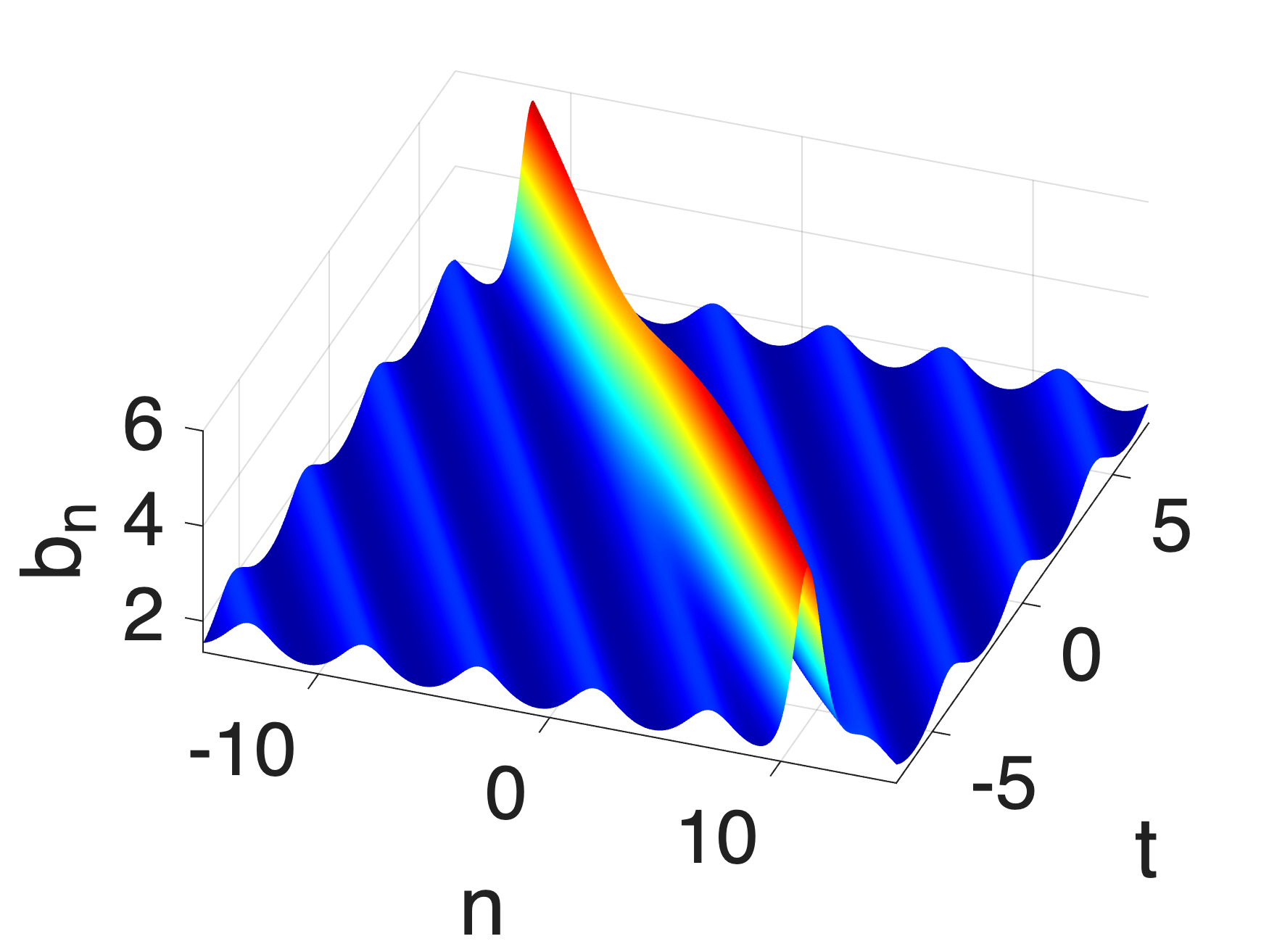}}
  \hfill
  \subfloat[Right-moving soliton.]{%
    \includegraphics[width=0.48\textwidth]{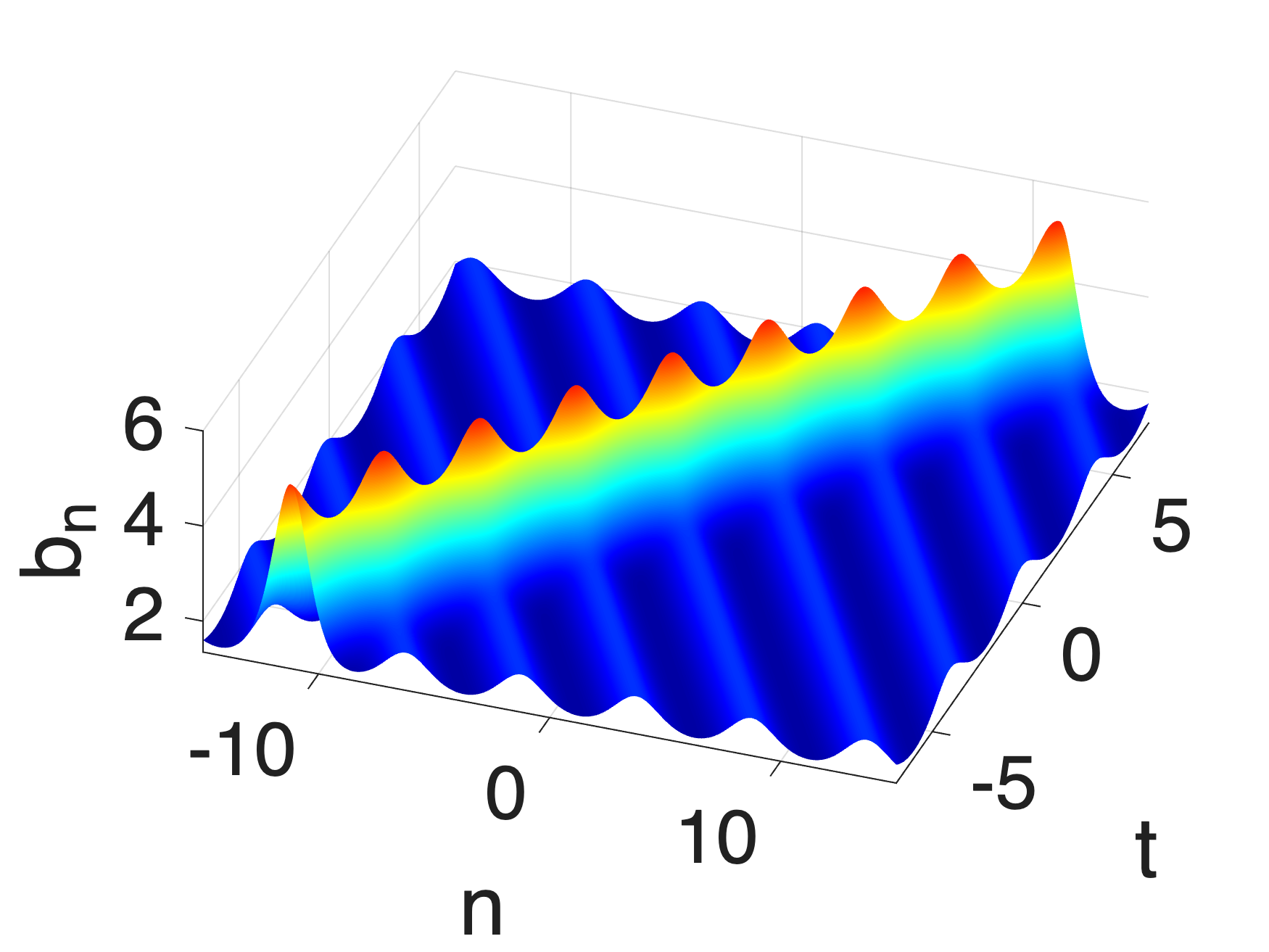}}
  \caption{The one-soliton Toda bond $b_n(t)$ with $\nu=1$, $m=0.64$,
    $c=0.8$, $x_0=0$, and $H_0(0)=1$.
    (a) $p_1=0.32$. (b) $p_1=-0.2$.}
  \label{fig:toda-background-phase-shift}
\end{figure}

Figure~\ref{fig:toda-background-phase-shift} illustrates both branches
for $\nu=1$, $m=0.64$, $c=0.8$ and $x_0=0$, with $\delta$ chosen
so that $H_0(0)=1$. The parameters $p_1=0.32$ and $p_1=-0.2$ give $v=-1.635680, 1.596707$,
respectively,
 whereas $v_{\rm bg}=-1.25$ in both cases. 

\subsubsection*{The two-soliton solution}
For $N=2$, the Gram-type determinant is
\begin{equation}
 \tau_n=\frac{e^{-\zeta(\i\omega_2)\xi_n}
                   \sigma(\xi_n+\i\omega_2)}{\sigma(\i\omega_2)}
 \begin{vmatrix}
  1+(K_n)_{11}&(K_n)_{12}\\
  (K_n)_{12}&1+(K_n)_{22}
 \end{vmatrix},
 \label{toda-two-det}
\end{equation}
where the entries are given by \eqref{toda-kernel}. Expanding
this $2\times2$ determinant displays the two individual
excitations and their interaction:
\begin{equation}
 \begin{split}
 \tau_n=\frac{e^{-\zeta(\i\omega_2)\xi_n}}{\sigma(\i\omega_2)}
 \Bigl[&\sigma(\xi_n+\i\omega_2)\\
 &+e^{\theta_{1,n}-\zeta(\i\omega_2)(p_1+\tilde p_1)}
                          \sigma(\xi_n+p_1+\tilde p_1+\i\omega_2)\\
 &+e^{\theta_{2,n}-\zeta(\i\omega_2)(p_2+\tilde p_2)}
                          \sigma(\xi_n+p_2+\tilde p_2+\i\omega_2)\\
 &+A_{12}e^{\theta_{1,n}+\theta_{2,n}-2\zeta(\i\omega_2)(p_1+p_2+c)}
                  \sigma(\xi_n+2p_1+2p_2+2c+\i\omega_2)\Bigr],
 \end{split}
 \label{toda-two}
\end{equation}
with
\begin{equation}
 A_{12}=
   \left[\frac{\sigma(p_1-p_2)}{\sigma(p_1+\tilde p_2)}\right]^2.
 \label{toda-A12}
\end{equation}
Substitution of \eqref{toda-two} into \eqref{toda-Q} and
\eqref{toda-bond} gives the two-soliton displacement and bond variables.

For two-soliton interaction, we have (i) an \emph{overtaking collision}, where 
$p_1,p_2$ are in the same spectral interval and give distinct velocities; (ii) a \emph{head-on collision}, in which $-c/2<p_1<0<p_2<\omega_1-c/2$, so that $v_1>0>v_2$.

\begin{figure}[!htbp]
  \centering
  \subfloat[Overtaking collision.]{%
    \includegraphics[width=0.48\textwidth]{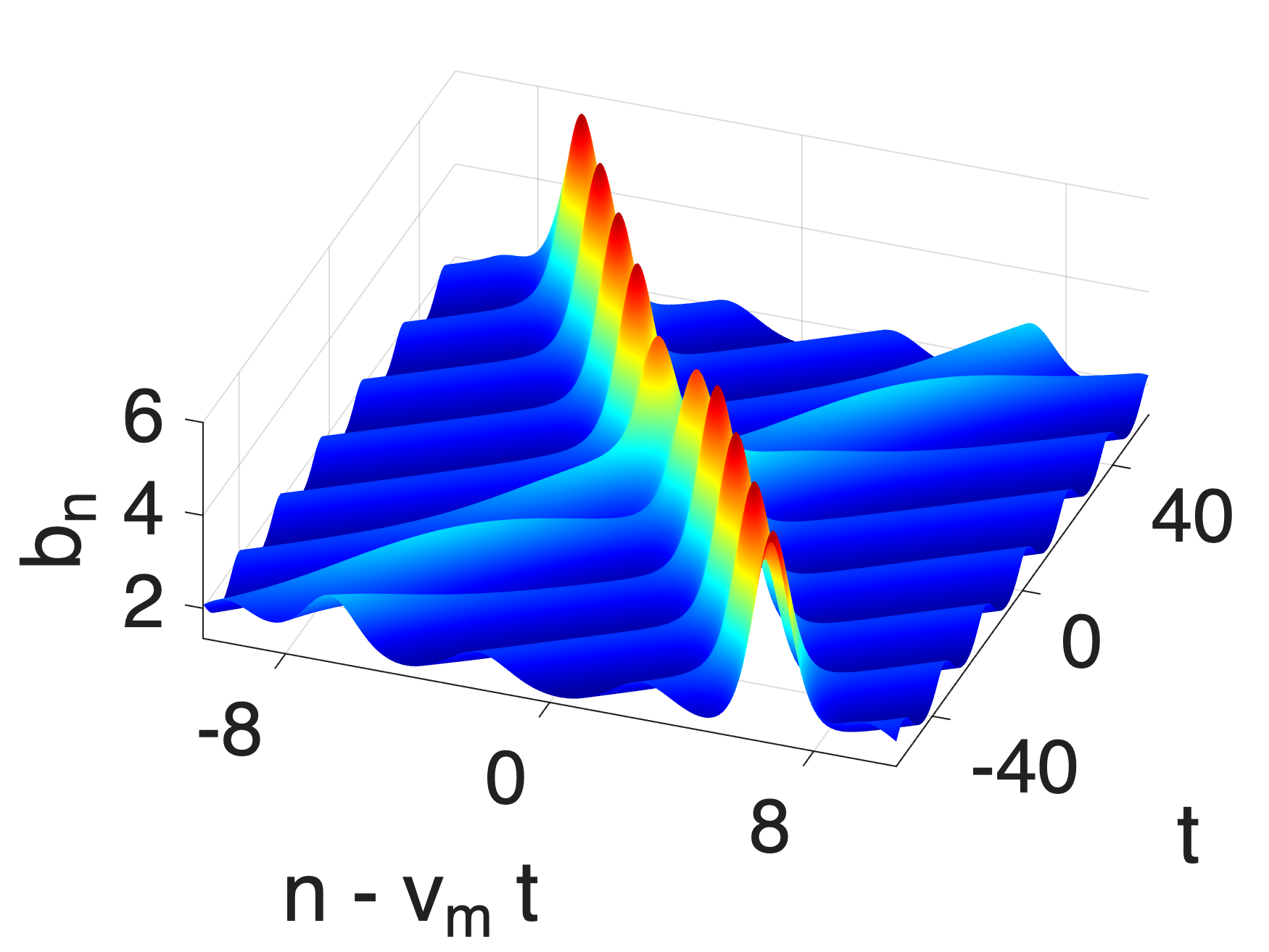}}
  \hfill
  \subfloat[Head-on collision.]{%
    \includegraphics[width=0.48\textwidth]{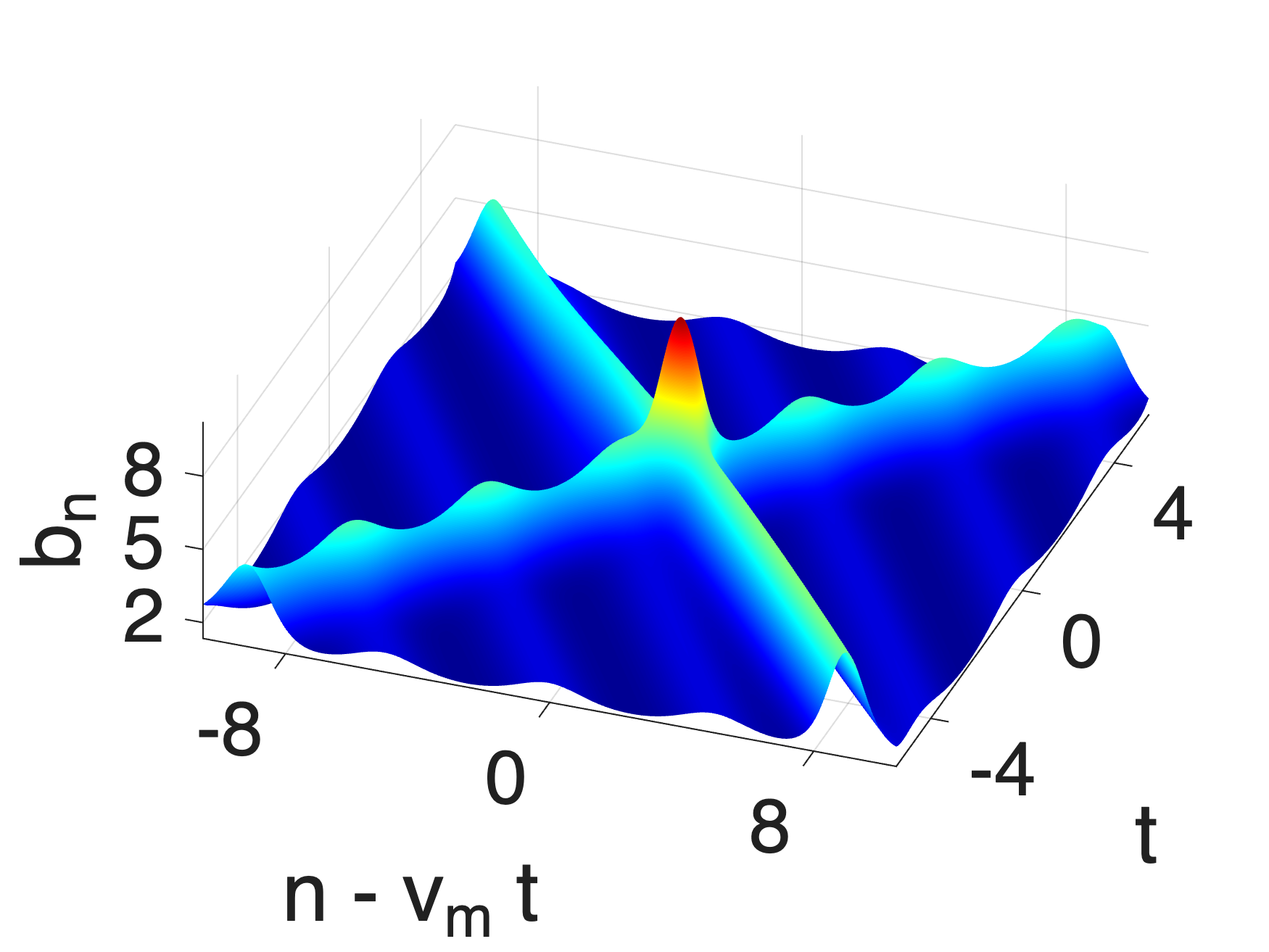}}
  \caption{The two-soliton Toda bond $b_n(t)$ in the frame moving at
    $v_{\rm m}=(v_1+v_2)/2$, with $\nu=1$, $m=0.64$, $c=0.8$, and $x_0=0$.
    (a) $(p_1,p_2)=(0.67,0.32)$ and $(\delta_1,\delta_2)\simeq(0.8765,1.1100)$.
    (b) $(p_1,p_2)=(-0.2,0.32)$ and $(\delta_1,\delta_2)\simeq(0.4993,0.3210)$.}
  \label{fig:toda-two-shifts}
\end{figure}

Figure~\ref{fig:toda-two-shifts} illustrates both collisions.

\FloatBarrier

\section{Sine-Gordon solitons on an elliptic background}
\label{sec:sg}

\subsection{Bilinear derivation of the sine-Gordon equation}
To derive soliton solutions for the sine-Gordon equation on an elliptic background, we start from \eqref{parent-toda}
\begin{equation}
 (D_{x_1}D_{s_1}+2\wp(c))\tau_n\cdot\tau_n
       =\frac{2}{\sigma(c)^2}\tau_{n+1}\tau_{n-1}.
 \label{sg-unreduced-toda}
\end{equation}
Here we choose the imaginary half-period and normalization
\begin{equation}
 c=\i\omega_2,\quad \eta=\zeta(\i\omega_2),\quad
 \mu^2=-\frac{e^{\eta c}}{\sigma(c)^2}>0.
 \label{sg-data}
\end{equation}
Here $\mu>0$ is the positive square root and $\wp(c)=e_2$.
The positivity follows because
$\eta c$ is real and $\sigma(c)$ is purely imaginary and nonzero.

The following two lemmas establish the period-2
and complex conjugate reductions.
For the real sine-Gordon solutions constructed below, the spectral
parameters or wavenumbers $p_1,\ldots,p_N$ are distinct and are chosen as follows.
A real number may be chosen anywhere in $0<p_j<\omega_1$.
A nonreal number must be included together with its complex conjugate:
\[
 p_j=a+\i b,\quad p_k=a-\i b,\quad
 0<a<\omega_1,\quad 0<b<\omega_2.
\]

\begin{lemma}[Two-periodic reduction]\label{lem:sg-two-site}
Let $c,\eta,\mu$ be given by \eqref{sg-data}. In the determinant solution  \eqref{parent}--\eqref{parent-M} for the KP-Toda hierarchy, take
\[
 q_j=p_j,\quad c_{ij}=\delta_{ij},\quad x_0=-c/2,
 \quad e^{\alpha_j}=\gamma_j,\quad e^{\beta_j}=1,
\]
where the spectral parameters are distinct and satisfy
\begin{equation}\label{sg-spectral-domain}
    p_j\in\{p\in\C:0<\Re p<\omega_1,\ |\Im p|<\omega_2\}, \quad j=1, \ldots, N.
\end{equation}
Then
\begin{equation}
 \tau_{n+2}
   =-e^{2\eta[x_1+s_1+(n+1/2)c]}\tau_n.
 \label{sg-closure}
\end{equation}
The normalized sequence satisfies
\begin{equation}
 \hat\tau_n=e^{\eta(1/2-n)(x_1+s_1)-\eta c n(n-1)/2}\tau_n,
 \quad \hat\tau_{n+2}=-\hat\tau_n.
 \label{sg-gauge}
\end{equation}
Moreover, it obeys the bilinear equation
\begin{equation}
 (D_{x_1}D_{s_1}+2\wp(c))\hat\tau_n\cdot\hat\tau_n
       =-2\mu^2\hat\tau_{n+1}\hat\tau_{n-1}.
 \label{sg-gauged-bilinear}
\end{equation}
\end{lemma}
\begin{proof}
With \(\xi_n=x_1+s_1+(n-\tfrac12)c\), the  determinant is
\[
 \begin{aligned}
 \tau_n&=\sigma(\xi_n)\det(I_N+\calC_n),\\
 (\calC_n)_{ij}
   &=\gamma_i\Phi_{\xi_n}(p_i+p_j)
       \left[\frac{\Phi_c(-p_j)}{\Phi_c(p_i)}\right]^n 
       e^{-[\zeta(p_i)+\zeta(p_j)]x_1
          -[\zeta(\tilde p_i)+\zeta(\tilde q_j)]s_1}.
 \end{aligned}
\]
Put $r_j=\sigma(p_j)/\sigma(\tilde p_j)$. Since $c$ is a half-period,
sigma quasi-periodicity gives
\[
 \sigma(-\tilde q_j)=e^{-2\eta p_j}\sigma(\tilde p_j),\quad
 \frac{\Phi_c(-p_j)}{\Phi_c(p_i)}
       =-\frac{r_i}{r_j}e^{-2\eta p_j},\quad
 \Phi_{w+2c}(v)=e^{2\eta v}\Phi_w(v).
\]
Consequently,
\[
 (\calC_{n+2})_{ij}
  =e^{2\eta(p_i+p_j)}
     \left(-\frac{r_i}{r_j}e^{-2\eta p_j}\right)^2
        (\calC_n)_{ij}
  =\frac{r_i^2e^{2\eta p_i}}{r_j^2e^{2\eta p_j}}
        (\calC_n)_{ij}.
\]
Thus $\calC_{n+2}=U\calC_nU^{-1}$, where
$U=\diag(r_j^2e^{2\eta p_j})_{j=1}^N$, and the determinant
factor is unchanged. The prefactor satisfies
\[
 \sigma(\xi_n+2c)=-e^{2\eta(\xi_n+c)}\sigma(\xi_n),
 \quad \xi_n+c=x_1+s_1+(n+\tfrac12)c,
\]
which proves \eqref{sg-closure}.

Write $G_n=e^{\eta(1/2-n)(x_1+s_1)-\eta c n(n-1)/2}$. Direct calculation gives
\[
 \frac{G_{n+2}}{G_n}
   =e^{-2\eta[x_1+s_1+(n+1/2)c]},\quad
 \frac{G_n^2}{G_{n+1}G_{n-1}}=e^{\eta c}.
\]
The first identity cancels the exponential multiplier in
\eqref{sg-closure}, leaving $\hat\tau_{n+2}=-\hat\tau_n$.
Since $(\log G_n)_{x_1s_1}=0$,
\[
 (D_{x_1}D_{s_1}+2\wp(c))\hat\tau_n\cdot\hat\tau_n
   =G_n^2(D_{x_1}D_{s_1}+2\wp(c))
           \tau_n\cdot\tau_n.
\]
Using \eqref{sg-unreduced-toda}, the second gauge identity and
$e^{\eta c}/\sigma(c)^2=-\mu^2$ proves
\eqref{sg-gauged-bilinear}.
\end{proof}

Define the two independent tau functions by
\begin{equation}
 \hat\tau_0=f,\quad \hat\tau_1=g,\quad
 \hat\tau_{-1}=-g,\quad \hat\tau_2=-f.
 \label{sg-fg}
\end{equation}
The equations at $n=0$ and $n=1$ are the coupled bilinear system
\begin{equation}
 \begin{aligned}
 (D_{x_1}D_{s_1}+2\wp(c))f\cdot f&=2\mu^2 g^2,\\
 (D_{x_1}D_{s_1}+2\wp(c))g\cdot g&=2\mu^2 f^2.
 \end{aligned}
 \label{sg-lightcone}
\end{equation}
\begin{lemma}[Complex conjugate reduction]\label{lem:sg-conjugate}
Under the assumptions of Lemma~\ref{lem:sg-two-site}, require every nonreal spectral parameter to occur together with its
complex conjugate.
Choose the nonzero constants $\gamma_j$ so that
\begin{equation}
 \gamma_k=-e^{2\eta p_k}\overline{\gamma_j}
 \quad \text{whenever} \quad p_k=\overline{p_j}.
 \label{sg-pairing}
\end{equation}
At a real spectral point, choose $e^{-\eta p_j}\gamma_j$ to be any
nonzero purely imaginary number. At a nonreal pair, choose one
nonzero constant freely and determine the other by \eqref{sg-pairing}.
Then the normalized pair
\eqref{sg-fg} satisfies
\begin{equation}
 g=\overline f
 \label{sg-reality}
\end{equation}
and hence provides a complex conjugate reduction of
\eqref{sg-lightcone}.
\end{lemma}
\begin{proof}
For the rectangular lattice,
\[
 \overline{\sigma(w)}=\sigma(\overline w),\quad
 \overline{\zeta(w)}=\zeta(\overline w),\quad
 \overline c=-c,\quad \overline\eta=-\eta.
\]
If $p_k=\overline{p_i}$, the half-period identity
$\zeta(w+2c)=\zeta(w)+2\eta$ gives
\[
 \overline{\zeta(p_k+c)-\eta}
   =\zeta(p_i-c)+\eta
   =\zeta(p_i+c)-\eta.
\]
Since $\zeta(\tilde p_i)+\zeta(\tilde q_j)
=\zeta(p_i+c)+\zeta(p_j+c)-2\eta$, conjugating the continuous
exponential factors replaces their spectral arguments by their
complex conjugates. Moreover, \eqref{sg-pairing} and
\(\xi_n=x_1+s_1+(n-\tfrac12)c\) give
\[
 \overline{\gamma_k}=-e^{-2\eta p_i}\gamma_i,\quad
 \overline{\xi_0}=\xi_1.
\]
With $r_j=\sigma(p_j)/\sigma(\tilde p_j)$ as in the preceding
proof, the half-period multiplier therefore yields
\[
 \overline{(\calC_0)_{kl}}
   =\frac{r_j e^{2\eta p_j}}{r_i e^{2\eta p_i}}
      (\calC_1)_{ij},
 \quad p_k=\overline{p_i},\quad p_l=\overline{p_j}.
\]
Let $\pi$ be the involution defined by $p_{\pi(i)}=\overline{p_i}$,
and set $P_{ij}=\delta_{j,\pi(i)}$. Taking $k=\pi(i)$ and $l=\pi(j)$ gives
\[
 P\overline{\calC_0}P=V^{-1}\calC_1V,
\]
where $V=\diag(r_j e^{2\eta p_j})_{j=1}^N$ is invertible.
Since $P^{-1}=P$, we can add $I_N$ to both sides and take determinants to obtain
\[
 \det(I_N+\overline{\calC_0})=\det(I_N+\calC_1),
\]
which leads to
\[
 \tau_1=\sigma(\xi_1)\det(I_N+\calC_1)
       =\overline{\sigma(\xi_0)\det(I_N+\calC_0)}
       =\overline{\tau_0}.
\]
The two gauge factors are conjugates because $x_1+s_1$ is real:
\[
 \overline{\hat\tau_0}
   =\overline{e^{\eta(x_1+s_1)/2}\tau_0}
   =e^{-\eta(x_1+s_1)/2}\tau_1=\hat\tau_1.
\]
This proves \eqref{sg-reality}. Finally, $\wp(c)$ and $\mu^2$
are real, so conjugating the first equation of
\eqref{sg-lightcone} under this reduction gives the second.
\end{proof}

To obtain the sine-Gordon equation from \eqref{sg-lightcone} and
\eqref{sg-reality}, introduce the transformation between light-cone coordinates and laboratory coordinates
\begin{equation}
 x_1=\frac{X+T}{4\mu},\quad
 s_1=\frac{X-T}{4\mu},\quad
 D_{x_1}D_{s_1}=4\mu^2(D_X^2-D_T^2).
 \label{sg-coordinates}
\end{equation}
Dividing \eqref{sg-lightcone} by $4\mu^2$ therefore yields
\begin{equation}
 \begin{aligned}
 \left(D_X^2-D_T^2+\frac{\wp(c)}{2\mu^2}\right)f\cdot f
       &=\frac12g^2,\\
 \left(D_X^2-D_T^2+\frac{\wp(c)}{2\mu^2}\right)g\cdot g
       &=\frac12f^2.
 \end{aligned}
 \label{sg-bilinear}
\end{equation}
Subtracting the first equation from the second eliminates the
background constant:
\begin{equation}
 \left(\log\frac gf\right)_{XX}
 -\left(\log\frac gf\right)_{TT}
   =\frac14\left[\left(\frac fg\right)^2
                 -\left(\frac gf\right)^2\right].
 \label{sg-log-ratio}
\end{equation}
We therefore define the
real field by
\begin{equation}
 \phi=-2\i\log\frac gf\pmod{2\pi},
 \quad e^{\i\phi}=\left(\frac gf\right)^2.
 \label{sg-field}
\end{equation}
Since $(f/g)^2=e^{-\i\phi}$,
\eqref{sg-log-ratio} becomes
\[
 \frac{\i}{2}(\phi_{XX}-\phi_{TT})
     =\frac14(e^{-\i\phi}-e^{\i\phi})
     =-\frac{\i}{2}\sin\phi,
\]
which is nothing but the sine-Gordon equation \eqref{intro:sg}. 

We next give the explicit Gram-type determinant pair supplied by
Lemmas~\ref{lem:sg-two-site} and \ref{lem:sg-conjugate}, and prove
its nonvanishing so that the preceding derivation applies globally.

\subsection{Soliton solutions and regularity}

Choose $N$ distinct spectral values $p_j$ in \eqref{sg-spectral-domain}, with each
nonreal value accompanied by its conjugate, 
i.e., any number of pairs $a\pm\i b$ with $0<a<\omega_1$ and $0<b<\omega_2$.
Parametrize the norming constants in \eqref{sg-pairing} by
\[
 \gamma_j=\i\sigma(2p_j)e^{\eta p_j+\delta_j},\quad
 e^{\delta_k}=\overline{e^{\delta_j}}
 \quad\text{whenever }p_k=\overline{p_j}.
\]
Here $\delta_j\in\C$, $e^{\delta_j}$ is a nonzero
real number of either sign for a real point,  
and $e^{\delta_j}\in\C\setminus\{0\}$ for a nonreal pair.
Define
\begin{equation}
 \rho_j^2=\sigma(2p_j),\quad
 P_{ij}=\begin{cases}
  1,&p_i=\overline{p_j},\\
  0,&p_i\ne\overline{p_j}.
 \end{cases}
 \label{sg-paired-roots}
\end{equation}
Obviously, $P=P^\dagger=P^{-1}$. Choose $\rho_j>0$ at real points, and choose conjugate square roots
at each nonreal pair. Moreover, we assume
\begin{equation}
 \begin{aligned}
 a_j&=\zeta(p_j),\quad b_j=\zeta(\tilde p_j)-\eta,\\
 \theta_j&=-\frac{(a_j+b_j)X+(a_j-b_j)T}{2\mu},\\
 D&=\diag(e^{\delta_1},\ldots,e^{\delta_N}), \quad \overline D=PDP^{-1}
 \end{aligned}
 \label{sg-spectral}
\end{equation}

\begin{theorem}[Soliton solutions and regularity]\label{thm:sg}
Let $p_1,\ldots,p_N$ be distinct values in \eqref{sg-spectral-domain},
each either real or accompanied by its complex conjugate, and choose
the associated constants to satisfy \eqref{sg-pairing}.
With \eqref{sg-data}, \eqref{sg-paired-roots}
and \eqref{sg-spectral}, we define the Gram-type determinants
\begin{equation}
 \begin{aligned}
 f_N(X,T)&=e^{\eta X/(4\mu)}\sigma\!\left(\frac{X}{2\mu}-\frac c2\right)\det(I_N+\i D K),\\
 g_N(X,T)&=e^{-\eta X/(4\mu)}\sigma\!\left(\frac{X}{2\mu}+\frac c2\right)\det(I_N-\i\overline D\,\overline K),
 \end{aligned}
 \label{sg-det}
\end{equation}
where the complex symmetric matrix $K$ has entries
\begin{equation}
 K_{ij}=\rho_i\rho_j \Phi_{\frac{X}{2\mu}-\frac c2}(p_i+p_j)
 e^{\frac 12 [\theta_i+\theta_j+\eta(p_i+p_j)]}.
 \label{sg-K}
\end{equation}
Then $g_N=\overline f_N$, the pair satisfies
\eqref{sg-bilinear}, and $f_N$ has no zeros on $\R^2$.
Hence
\begin{equation}
 \phi_N=-2\i\log\frac{g_N}{f_N}\pmod{2\pi},\quad
 e^{\i\phi_N}=\left(\frac{g_N}{f_N}\right)^2
 \label{sg-solution}
\end{equation}
is a globally smooth real solution of the sine-Gordon equation
\eqref{intro:sg}.
\end{theorem}

\begin{proof}
Take the determinant of Lemma~\ref{lem:sg-two-site} with
the constants $\gamma_j$ of Lemma~\ref{lem:sg-conjugate}, and
write $\calC_n$ as in the proof of the first lemma.
The coordinates \eqref{sg-coordinates} imply
$x_1+s_1=X/(2\mu)$ and $\theta_j=-2a_j x_1-2b_j s_1$. Substitution of
\eqref{sg-K} gives
\[
 \calC_0=D_0(\i D K)D_0^{-1},\quad
 D_0=\diag\left(
       \rho_j e^{\eta p_j/2}
                       \right)_{j=1}^N.
\]
Hence $\hat\tau_0=e^{\eta X/(4\mu)}\tau_0=f_N$.
Lemma~\ref{lem:sg-conjugate} gives $\hat\tau_1=\overline{f_N}=g_N$,
where the last equality follows by conjugating the first formula
in \eqref{sg-det}. Lemma~\ref{lem:sg-two-site} gives
\eqref{sg-lightcone}, and the coordinate transformation gives
\eqref{sg-bilinear}. The derivation of \eqref{sg-log-ratio} shows that
\eqref{sg-solution} solves the sine-Gordon equation.

For $N=0$, nonvanishing follows from $\sigma\!\left(\frac{X}{2\mu}-\frac c2\right)\ne0$.
Suppose $N\geq1$ and fix real
$X,T$. We prove the positivity of
\[
 H=\frac 12 (PK+K^\dagger P)
\]
for an arbitrary mixture of real spectral points and nonreal
conjugate pairs, and then use it to show $\det(I_N+\i DK)\ne0$.

\smallskip\noindent
\emph{The pairing and the entries of $H$.}
Write $N=r+2s$, where $r$ is the number of real points and $s$
the number of nonreal pairs. After simultaneous reordering of
rows and columns, the real points come first, followed by the
pairs $a_\ell\pm\i b_\ell$, with
$0<a_\ell<\omega_1$ and $0<b_\ell<\omega_2$. Then
\[
 P=\diag(I_r,J,\ldots,J),\quad
 J=\begin{pmatrix}0&1\\1&0\end{pmatrix},
 \quad P=P^\dagger=P^{-1}.
\]
Either $r$ or $s$ may be zero. Let $\pi$ be the corresponding
index involution, so $p_{\pi(j)}=\overline{p_j}$ and
$P_{ij}=\delta_{j,\pi(i)}$. The conjugation identities for
$\zeta$ and its half-period shift give
$\theta_{\pi(j)}=\overline{\theta_j}$. Together with the chosen
square roots, this implies
\[
 d_j:=\rho_j e^{\theta_j/2}\ne0,\quad
 d_{\pi(j)}=\overline{d_j}.
\]
In particular, $d_j$ is positive at a real spectral point.
Define
\[
 \begin{aligned}
 \Psi_-(v;X)&=e^{\eta v/2}\Phi_{\frac X{2\mu}-\frac c2}(v),\\
 \Psi_+(v;X)&=\overline{\Psi_-(\overline v;X)}
          =e^{-\eta v/2}\Phi_{\frac X{2\mu}+\frac c2}(v),\\
 h_X(v)&=\frac{\Psi_-(v;X)+\Psi_+(v;X)}2.
 \end{aligned}
\]
Thus $h_X$ is meromorphic and satisfies
$\overline{h_X(\overline v)}=h_X(v)$. 
We can show that
\[
 H_{ij}=\overline{d_i}d_jh_X(\overline{p_i}+p_j).
\]
When all spectral values are real,
$P=I_N$ and $H=\Re K$.

\smallskip\noindent
\emph{A positive series for the scalar kernel.}
By setting
\[
 \kappa_0=\frac\pi{\omega_2}>0,\quad
 \alpha_X=\frac{\eta X}{2\i\mu\omega_2}\in\R,
\]
let us first show
\begin{equation}
 h_X(v)=\kappa_0
 \sum_{n\in\Z}\frac{e^{(\alpha_X+\kappa_0 n)v}}
 {1+e^{\kappa_0(4n\omega_1-X/\mu)}},
 \quad 0<\Re v<4\omega_1.
 \label{sg-positive-series}
\end{equation}
 Sigma quasi-periodicity and the
Legendre relation $\i\omega_2\eta_1-\eta\omega_1=\pi\i/2$ give
\[
 \begin{aligned}
 \Psi_-(v+2\omega_1;X)&=-\i e^{\eta_1X/\mu}\Psi_-(v;X),\\
 \Psi_+(v+2\omega_1;X)&=\i e^{\eta_1X/\mu}\Psi_+(v;X),
 \end{aligned}
\]
where $\eta_1=\zeta(\omega_1)$.
Both functions have residue one at $v=0$. Their residues
therefore cancel at the odd real translates of $2\omega_1$.
Both also acquire the same multiplier $e^{\eta X/\mu}$ under
$v\mapsto v+2\i\omega_2$. It follows that the poles of $h_X$ lie in
$4\omega_1\Z+2\i\omega_2\Z$, its residue at zero is one, and
\[
 h_X(v+2\i\omega_2)=e^{\eta X/\mu}h_X(v),\quad
 h_X(v+4\omega_1)=-e^{2\eta_1X/\mu}h_X(v).
\]
In particular, $h_X$ is holomorphic in $0<\Re v<4\omega_1$.
Next, if we define
 $G_X(v)=e^{-\alpha_Xv}h_X(v)$, it then follows
\[
 G_X(v+2\i\omega_2)=G_X(v),\quad
 G_X(v+4\omega_1)=-e^{\kappa_0X/\mu}G_X(v),\quad
 \mathop{\rm Res}_{v=0}G_X(v)=1.
\]

The imaginary periodicity gives a Laurent expansion in
$e^{\kappa_0v}$, or equivalently
\[
 G_X(v)=\sum_{n\in\Z}a_n e^{\kappa_0nv},\quad
 a_n=\frac1{2\i\omega_2}
       \int_{a-\i\omega_2}^{a+\i\omega_2}
          G_X(v)e^{-\kappa_0nv}\,dv,
 \quad 0<a<4\omega_1.
\]
One can show that
\[
 a_n=\frac{\kappa_0}
           {1+e^{\kappa_0(4n\omega_1-X/\mu)}}>0,
\]
which proves \eqref{sg-positive-series}.
For $n\to-\infty$, $a_n\to\kappa_0$; for $n\to+\infty$,
$a_n=O(e^{-4\kappa_0n\omega_1})$. Thus both tails converge absolutely
and locally uniformly in $0<\Re v<4\omega_1$.

\smallskip\noindent
\emph{Strict positive definiteness for the mixed spectral set.}
The spectral assumptions give
\[
 0<\Re(\overline{p_i}+p_j)<2\omega_1<4\omega_1.
\]
We may therefore substitute \eqref{sg-positive-series} into
every entry of $H$. Since $\alpha_X+\kappa_0n$ is real, this gives
\begin{equation}
 \begin{gathered}
 H_{ij}=\sum_{n\in\Z}w_n
       \overline{\bigl(d_i e^{(\alpha_X+\kappa_0n)p_i}\bigr)}
                    \bigl(d_j e^{(\alpha_X+\kappa_0n)p_j}\bigr),\\
 w_n=\frac{\kappa_0}{1+e^{\kappa_0(4n\omega_1-X/\mu)}}>0.
 \end{gathered}
 \label{sg-Gram}
\end{equation}
For a vector $v$, the quadratic form $v^\dagger Hv$ is a sum
of nonnegative squares. If it is zero, the terms
$n=0,\ldots,N-1$ give a Vandermonde system with distinct nodes
$e^{\kappa_0p_j}$. These nodes are distinct: equality would imply
$p_i-p_j\in2\i\omega_2\Z$, which is excluded by distinctness
and $|\Im p_j|<\omega_2$. Therefore $v=0$, and $H>0$.



\smallskip\noindent
\emph{Nonvanishing of the tau determinant.}
We now use this positivity to prove nonvanishing. Write
$PK=H+\i C$, where $H$ and $C$ are Hermitian.
Since $\overline D=PDP$ and $D$ is invertible, the matrix
$PD^{-1}$ is Hermitian. Hence
\begin{equation}
 PD^{-1}(I+\i D K)=(PD^{-1}-C)+\i H = H^{1/2}(S_0+\i I_N)H^{1/2},
 \label{sg-accretive}
\end{equation}
where $S_0=H^{-1/2}(PD^{-1}-C)H^{-1/2}$.
Therefore
\begin{equation}
 |f_N|^2=|\sigma\!\left(\frac{X}{2\mu}-\frac c2\right)|^2|\det D|^2(\det H)^2\det(I+S_0^2)>0.
 \label{sg-modulus}
\end{equation}

Here 
$\det(I_N+S_0^2)=\prod_j(1+\lambda_j(S_0)^2)>0$.
Thus \eqref{sg-solution} defines a globally smooth real
sine-Gordon solution.
\end{proof}

\subsection{The seed, one- and two-soliton solutions}
\subsubsection*{The seed solution:}
For $N=0$, there are no spectral parameters $p_j$, and the empty
determinants give
\begin{equation}
 \begin{aligned}
 f_0(X)&=e^{\eta X/(4\mu)}\sigma\!\left(\frac{X}{2\mu}-\frac c2\right),\\
 g_0(X)&=e^{-\eta X/(4\mu)}\sigma\!\left(\frac{X}{2\mu}+\frac c2\right).
 \end{aligned}
 \label{sg-seed-tau}
\end{equation}

The Jacobi parameter of the physical sine-Gordon wave differs
from the parameter $m$ of the original lattice. Put
\begin{equation}
 M=\frac{4\sqrt m}{(1+\sqrt m)^2},\quad
 \mu^2=\nu^2\sqrt m .
 \label{sg-Landen}
\end{equation}
With the representative $\phi_0(0)=0$, the seed is
\begin{equation}
 \phi_0(X)=-2\am\left(\frac{X}{\sqrt M}\,\middle|\,M\right),
 \quad
 \phi_{0,X}=-\frac2{\sqrt M}
             \dn\left(\frac{X}{\sqrt M}\,\middle|\,M\right).
 \label{sg-seed}
\end{equation}
This is a rotating wave. Its unwrapped phase decreases by $2\pi$
over a spatial interval $2\sqrt M K(M)$, while $e^{\i\phi_0}$
and $\phi_{0,X}$ are periodic.


\subsubsection*{The one-soliton solution (\texorpdfstring{$N=1$}{N=1}):}

For $N=1$, we must have $p_1\in(0,\omega_1)$ and
$e^{\delta_1}\in\R\setminus\{0\}$. 
A nonreal point cannot be used.
The tau functions are
\begin{equation}
 \begin{aligned}
 k_p&=e^{\theta_1+\delta_1+\eta p}
             \frac{\sigma\!\left(\frac{X}{2\mu}+2p-\frac c2\right)}{\sigma\!\left(\frac{X}{2\mu}-\frac c2\right)},\\
 f_1&=e^{\eta X/(4\mu)}\sigma\!\left(\frac{X}{2\mu}-\frac c2\right)(1+\i k_p),\quad
 g_1=\overline f_1.
 \end{aligned}
 \label{sg-one-det}
\end{equation}
Thus
\begin{equation}
 \phi_1=\phi_0-2\i\log\frac{1-\i\overline{k_p}}{1+\i k_p}
                 \pmod{2\pi}.
 \label{sg-one}
\end{equation}

To describe its motion, separate the real exponential growth of
the sigma quotient in \eqref{sg-one-det}. For real $X$,
\[
 \frac{d}{dX}\log\left|\sigma\!\left(\frac{X}{2\mu}-\frac c2\right)\right|
                  -\frac{\zeta(\omega_1)X}{4\mu^2\omega_1}
\]
is $4\mu\omega_1$-periodic in $X$, by sigma quasi-periodicity.
Thus the real exponential coefficients are
\begin{equation}
 \begin{gathered}
 \kappa_{\rm SG}=-\frac{a_1+b_1}{2\mu}
                    +\frac{\zeta(\omega_1)p}{\mu\omega_1},\quad
 \Omega_{\rm SG}=-\frac{a_1-b_1}{2\mu},\\
 v=-\frac{\Omega_{\rm SG}}{\kappa_{\rm SG}}\quad(\kappa_{\rm SG}\ne0).
 \end{gathered}
 \label{sg-velocity}
\end{equation}
The periodic factor produces a modulation about this mean
trajectory. A convenient observable, independent of branch choices,
is
\begin{equation}
 \phi_{1,X}=-4\Im\frac{f_{1,X}}{f_1}.
 \label{sg-gradient}
\end{equation}
This formula follows directly by differentiating the logarithm in
\eqref{sg-field} and using $g_1=\overline{f_1}$.
This real-spectral one-soliton subfamily exhibits a background
displacement consistent with the role
of lattice phase shifts in elliptic sine-Gordon scattering
\cite{Takahashi2023}.

\begin{figure}[!htbp]
  \centering
  \subfloat[Left-moving kink.]{%
    \includegraphics[width=0.48\textwidth]{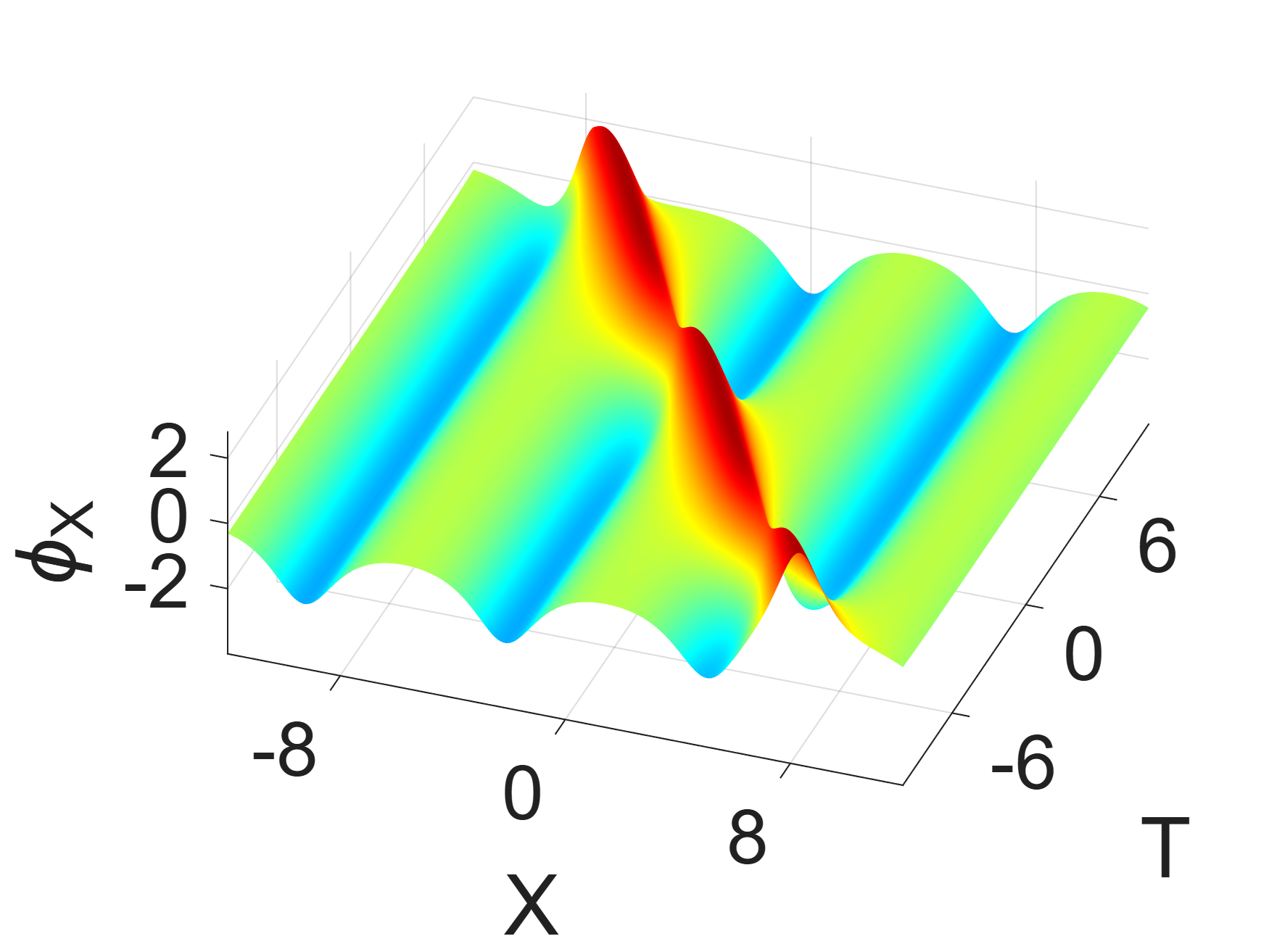}}
  \hfill
  \subfloat[Right-moving kink.]{%
    \includegraphics[width=0.48\textwidth]{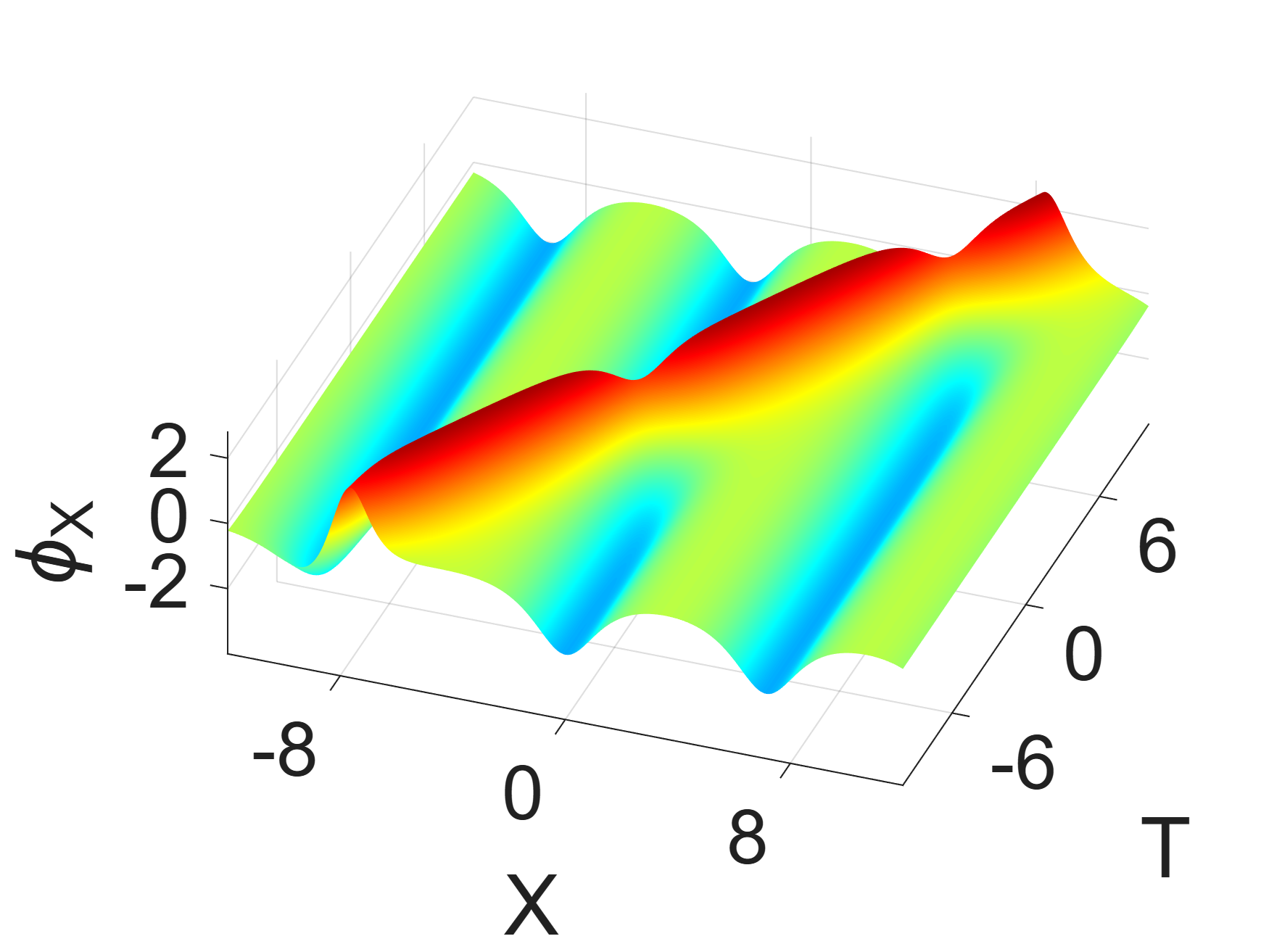}}
  \caption{The sine-Gordon kink phase gradient with $\nu=1$, $m=0.64$,
    $c=\i\omega_2$, $p_1=0.6$, and $\delta_1=0$.
    (a) $\phi_{1,X}(X,T)$, $v\simeq-0.7973$.
    (b) $\phi_{1,X}(X,-T)$, $v\simeq0.7973$.}
  \label{fig:sg-kinks}
\end{figure}

Figure~\ref{fig:sg-kinks} shows both directions of kink propagation.
Time reversal in \eqref{intro:sg} reverses the velocity and preserves
the stationary elliptic background.

\subsubsection*{Breathers from conjugate spectral pairs:}
\label{subsec:sg-breathers}

For $N=2$, Theorem~\ref{thm:sg} allows either two distinct real
points in $(0,\omega_1)$ or one nonreal conjugate pair. In this
subsection we take the latter choice:
\begin{equation}
 \begin{gathered}
 p_1=p=a+\i b,\quad p_2=\overline p=a-\i b,
 \quad 0<a<\omega_1,\quad 0<b<\omega_2,\\
 \delta_1=\delta\in\C,\quad \delta_2=\overline\delta.
 \end{gathered}
 \label{sg-breather-data}
\end{equation}
Set $\theta=\theta_1+\delta$,
$\theta_2+\overline\delta=\overline\theta$ and define
\begin{equation}
 \begin{gathered}
 B(X)=e^{\eta X/(4\mu)}\sigma\!\left(\frac{X}{2\mu}-\frac c2\right),\\
 A_B=\left[\frac{\sigma(p-\overline p)}
                   {\sigma(p+\overline p)}\right]^2
     =\left[\frac{\sigma(2\i b)}{\sigma(2a)}\right]^2<0.
 \end{gathered}
 \label{sg-breather-coefficient}
\end{equation}
The tau functions and the breather solution are
\begin{equation}
 \begin{aligned}
 f_B(X,T)={}&B(X)
   +\i e^\theta B(X+4\mu p)
   +\i e^{\overline\theta}B(X+4\mu\overline p)\\
   &-A_Be^{\theta+\overline\theta}B\!\left(X+4\mu(p+\overline p)\right),\\
 \phi_B={}&-2\i\log\frac{g_B}{f_B}\pmod{2\pi},\quad
 g_B=\overline{f_B}.
 \end{aligned}
 \label{sg-breather-tau}
\end{equation}
With the convention in \eqref{sg-field}, Theorem~\ref{thm:sg}
establishes both reality and global regularity of this formula. 

To distinguish envelope motion from internal oscillation,
define
\begin{equation}
 \begin{aligned}
 \kappa(p)&=-\frac{\zeta(p)+\zeta(p+c)-\eta-2p \zeta(\omega_1)/\omega_1}{2\mu},\\
 \Omega(p)&=-\frac{\zeta(p)-\zeta(p+c)+\eta}{2\mu},\\
 v_B&=-\frac{\Re\Omega(p)}{\Re\kappa(p)},\quad
 \omega_{\rm int}=\Im\Omega(p)+v_B\Im\kappa(p).
 \end{aligned}
 \label{sg-breather-dispersion}
\end{equation}

Within this conjugate-pair family, the choice $b=\omega_2/2$
gives a stationary breather:
\begin{equation}
 p=a+c/2,\quad \overline p=a-c/2,\quad 0<a<\omega_1.
 \label{sg-stationary-breather-data}
\end{equation}
Since $p+c=\overline p+2c$, quasi-periodicity gives
\begin{equation}
 \Omega(p)=\i\omega_B,\quad
 v_B=0,\quad T_B=\frac{2\pi}{\omega_B},
 \label{sg-breather-period}
\end{equation}
with
\begin{equation}
 \begin{aligned}
 \omega_B&=\frac{\Im\eta-2\Im\zeta(a+c/2)}{2\mu}\\
 &=-\tfrac12\phi_{0,X}(2\mu a)
   =\frac1{\sqrt M}\dn\!\left(\frac{2\mu a}{\sqrt M}\,\middle|\,M\right)>0.
 \end{aligned}
 \label{sg-breather-period2}
\end{equation}
Here $M$ is the Landen parameter in \eqref{sg-Landen}.
In terms of the
phase gradient, its spatial asymptotics are
\begin{equation}
 \begin{aligned}
 \phi_{B,X}(X,T)-\phi_{0,X}(X)&\longrightarrow0,
       &&X\to+\infty,\\
 \phi_{B,X}(X,T)-\phi_{0,X}(X+8\mu a)&\longrightarrow0,
       &&X\to-\infty.
 \end{aligned}
 \label{sg-breather-spatial-asymptotics}
\end{equation}
Every term of \eqref{sg-breather-tau} is $T_B$-periodic in $T$:
$\phi_B(X,T+T_B)=\phi_B(X,T)$.

For example, $\nu=1$, $m=0.64$, $a=0.6$ and $\delta=0$ give
\begin{equation}
 \begin{gathered}
 p_{1,2}\simeq0.6\pm0.8753769015\i,\quad
 \Re\kappa(p)\simeq-0.4927881107,\\
 \omega_B\simeq0.6175864083,\quad T_B\simeq10.1737752361.
 \end{gathered}
 \label{sg-breather-example}
\end{equation}
These two spectral points describe one breather. 
Breathers on elliptic backgrounds
and their spectral symmetry conditions are also discussed in
\cite[Sections~9--10]{Takahashi2023}.

\begin{figure}[!htbp]
  \centering
  \subfloat[Moving breather.]{%
    \includegraphics[width=0.48\textwidth]{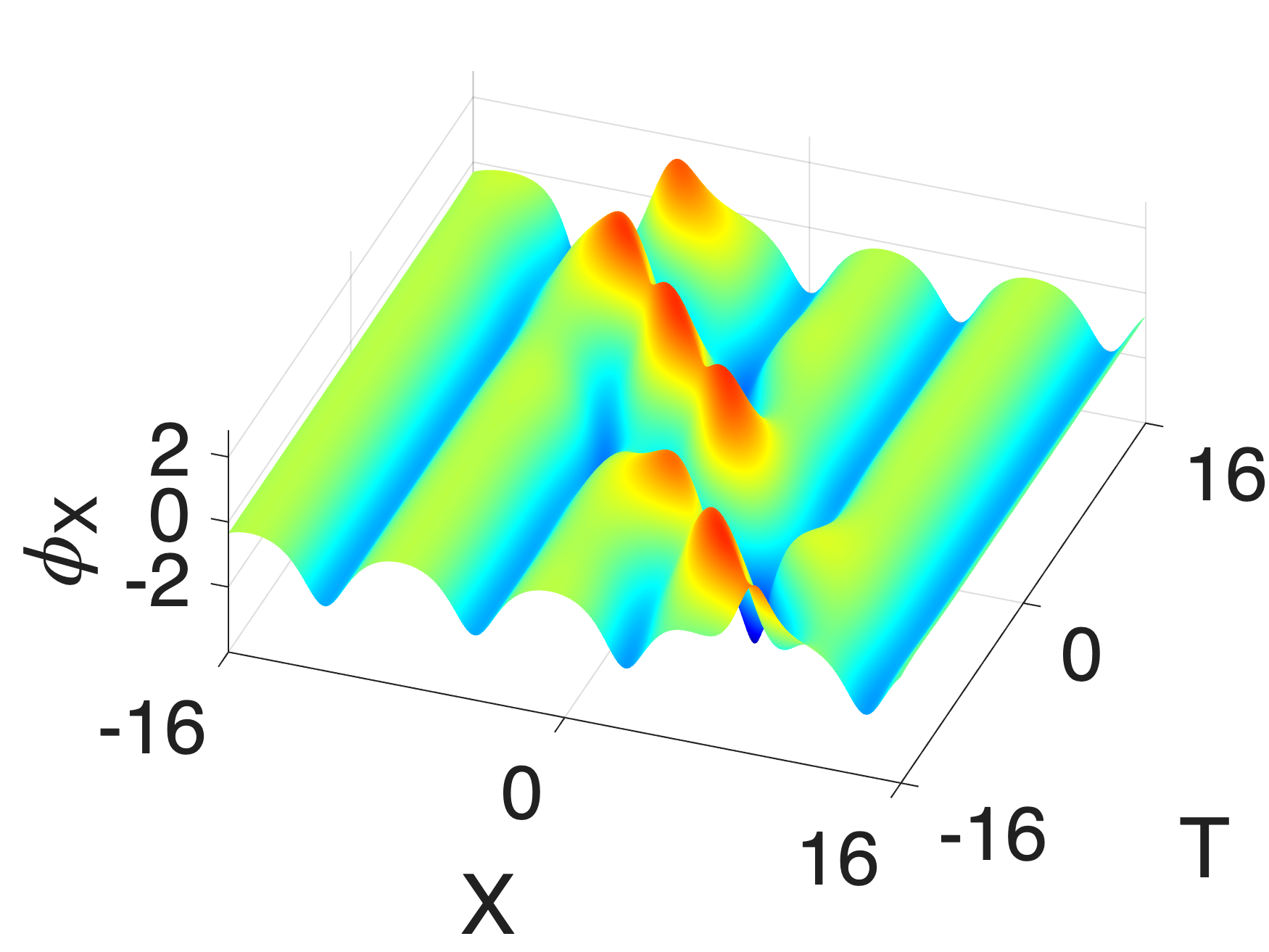}}
  \hfill
  \subfloat[Stationary breather.]{%
    \includegraphics[width=0.48\textwidth]{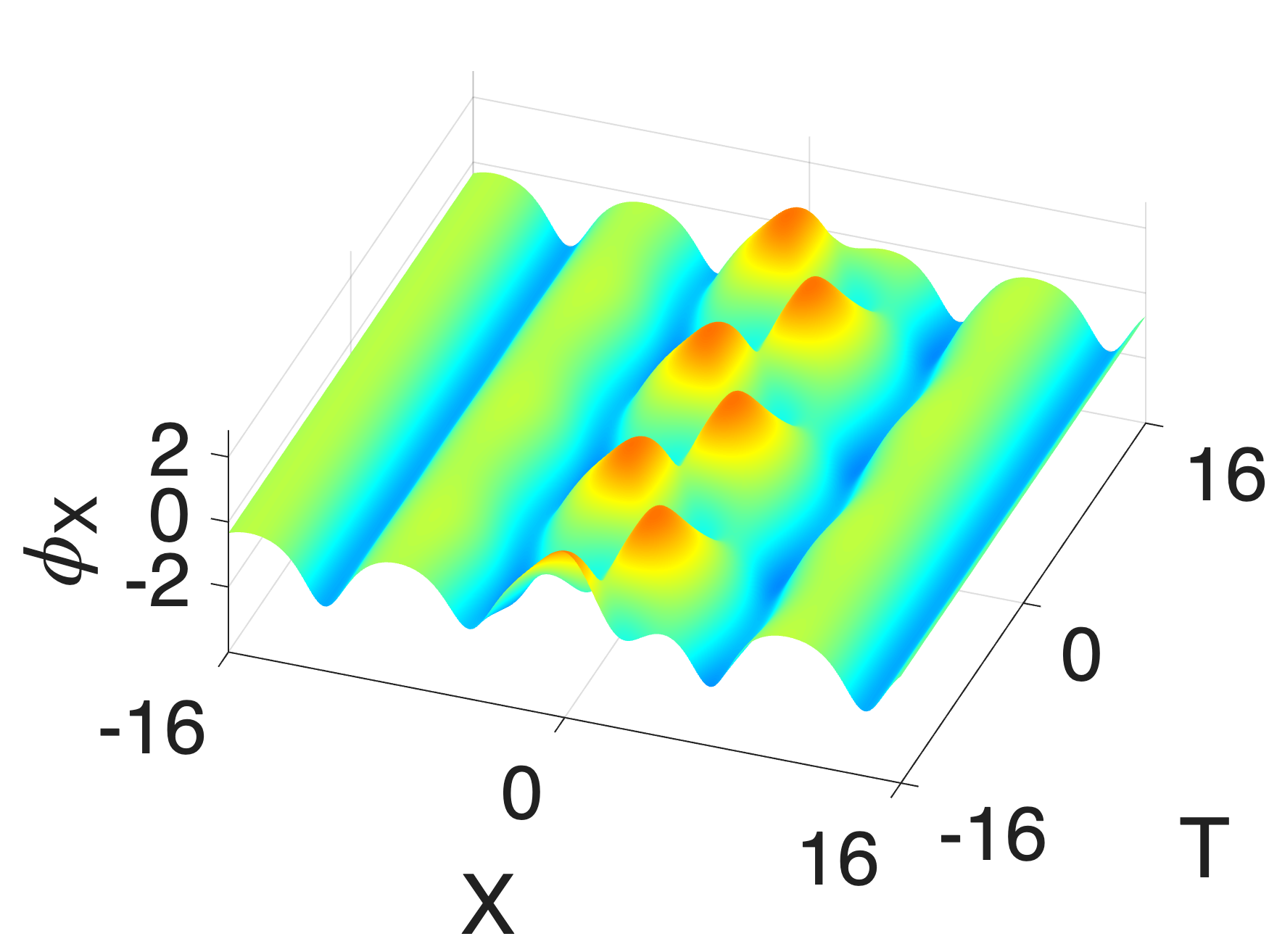}}
  \caption{The sine-Gordon breather phase gradient $\partial_X\phi_B(X,T)$
    with $\nu=1$, $m=0.64$, $c=\i\omega_2$, $\delta=0$, and $p_{1,2}=0.6\pm\i b$.
    (a) $b=0.30\omega_2$. (b) $b=\omega_2/2$.}
  \label{fig:sg-breathers}
\end{figure}

Figure~\ref{fig:sg-breathers} compares a moving breather with the
stationary breather in \eqref{sg-breather-example}.
\FloatBarrier

\section{Nonlinear Schr\"odinger equations on elliptic backgrounds}
\label{sec:nls}

\subsection{Bilinear derivation and the complex conjugate reduction}

We start from the modified KP equation \eqref{mkp} and the
reduced Toda equation \eqref{reduced-toda}. The tau function evaluated at $x_1=x$, $x_2=-\i t$ gives
\begin{equation}
 \begin{aligned}
& (\i D_t+D_x^2-2\zeta(c)D_x+\zeta(c)^2-\wp(c))
       \tau_{n+1}\cdot\tau_n=0,\\
& (D_x^2+2\wp(c))\tau_n\cdot\tau_n
       =\frac{2}{\sigma(c)^2}\tau_{n+1}\tau_{n-1}.
 \end{aligned}
 \label{nls-parent-bilinear}
\end{equation}
The three real families below use
\begin{equation}
 \varepsilon=1\quad(c=\omega_1,\omega_1+\i\omega_2),\quad
 \varepsilon=-1\quad(c=\i\omega_2).
 \label{nls-halfperiod-sign}
\end{equation}
In each case $\wp(c)$ is real. In order to impose complex conjugation, we normalize the tau sequence by
\begin{equation}
 \hat \tau_n= G_n\tau_n,\quad
  G_n(x,t)=\frac{e^{\wp(c)x^2/2-\zeta(\i\omega_2)x}}{\sigma(\i\omega_2)}
     \varepsilon^{n(n-1)/2}\sigma(c)^{-n^2}\rho^{\,n}
       e^{-n\zeta(c)x+3\i n\wp(c)t}.
 \label{nls-gauge}
\end{equation}
Here \(\rho\) satisfies \(|\rho|^2=e^{\zeta(\mathrm i\omega_2)(\overline c-c)}\). Subsequently,
\begin{align*}
    \partial_x\log\frac{ G_{n+1}}{ G_n}=-\zeta(c),\quad
    \partial_t\log\frac{ G_{n+1}}{ G_n}=3\i \wp(c),\quad
 \partial_x^2\log G_n&=\wp(c), \quad
 \frac{ G_n^2}{ G_{n+1} G_{n-1}}=\varepsilon \sigma(c)^2,
\end{align*}
so the two equations \eqref{nls-parent-bilinear} become
\begin{equation}
 \begin{aligned}
& (\i D_t+D_x^2)\hat\tau_{n+1}\cdot\hat\tau_n=0,\\
&D_x^2\hat\tau_n\cdot\hat\tau_n=2\varepsilon\hat\tau_{n+1}\hat\tau_{n-1}.
 \end{aligned}
 \label{nls-normalized-pair}
\end{equation}
We now impose the complex conjugate condition which will be realized in the subsection below
\begin{equation}
\hat\tau_n=\overline{\hat\tau_{-n}},\quad  n\in\Z.
 \label{real-reduction}
\end{equation}
In particular, set
\begin{equation}
 f=\hat\tau_0=\overline{\hat\tau_0}\in\R,\quad
 g=\hat\tau_1,\quad \hat\tau_{-1}=\overline g.
 \label{nls-fg}
\end{equation}
The two independent equations at $n=0$ become
\begin{equation}
 (\i D_t+D_x^2)g\cdot f=0,\quad
 D_x^2f\cdot f=2\varepsilon g\overline g.
 \label{nls-standard}
\end{equation}
Under the transformation $u=g/f$, the NLS equation \eqref{intro:nls} follows, with
\begin{equation}
 u=\frac{\hat\tau_1}{\hat\tau_0}
   =\frac{\rho}{\sigma(c)}e^{-\zeta(c)x+3\i \wp(c)t}
                    \frac{\tau_1}{\tau_0}.
 \label{nls-tau-quotient}
\end{equation}
In the subsequent subsections, we will verify \eqref{real-reduction} for the determinant families
and prove the nonsingularity of the solutions.

\subsection{Gram-type determinant solutions}
\label{subsec:nls-det}
We recall the tau function 
\begin{align}
\begin{split}
    &\tau_n=\sigma(\xi) \det \left(M_n\right), \quad M_n =  \mat_{1\leq i,j \leq K} (m_{ij}^{(n)}), \quad \xi_n=x+nc+\i\omega_2,\\
 &m_{ij}^{(n)} = c_i \delta_{ij}+\Phi_{\xi_n}(p_i+q_j)\left[\frac{\Phi_c(-q_j)}{\Phi_c(p_i)}\right]^n e^{\theta_{ij}},\\
 &\theta_{ij} = -[\zeta(p_i)+\zeta(q_j)]x
             -\i[\wp(p_i)-\wp(q_j)]t+\gamma_{ij},
\end{split}
 \label{nls-kernel}
\end{align}
from the KP-Toda hierarchy \eqref{parent-M}. Here $x_1=x, x_2=-\i t$ and \(K\) is a positive integer.

\begin{theorem}[Focusing NLS solutions]\label{thm:focusing}
Let \(K=2N\), and assume $N$ spectral parameters $p_1,\ldots,p_{N}$ such that $\Re p_j\in(-\omega_1,0)\cup(0,\omega_1)$,  
\begin{align}
 \begin{split}
      &q_j=\tilde p_j, \quad p_{N+j}=\overline{\tilde p_j}, \quad q_{N+j}=\overline{p_j},  \quad c_{N+j}=c_j, \quad j=1,\ldots,N,
 \end{split}\label{focus-data}
\end{align}
where \(c_j > 0\), \(\gamma_{ij}=-\zeta(\i\omega_2)(p_i+q_j)\), \(p_i-p_j\notin\Lambda_p\) for \(1\le i<j\le 2N\).
Moreover, for either of the following choices of $c$ and $\rho$
\begin{enumerate}
    \item $c=\omega_1$ and $\rho=\nu/\Phi_{\omega_1}(\i\omega_2)$, where \(\nu^2=\wp(\omega_1)-\wp(\mathrm i\omega_2)\).
    \item  $c=\omega_1+\i\omega_2$ and $\rho=\nu\sqrt m/\Phi_{\omega_1+\i\omega_2}(\i \omega_2)$, where $\nu^2m=\wp(\omega_1+\mathrm i\omega_2)-\wp(\mathrm i\omega_2)$.
\end{enumerate}
 the tau function \eqref{nls-kernel} with the above parameter restrictions satisfies \eqref{nls-standard} for \(\varepsilon=1\). Therefore, it gives the soliton solution to the focusing NLS equation by \eqref{nls-tau-quotient}. In addition, the solution is nonsingular due to \(\hat \tau_0 > 0\).
\end{theorem}

\begin{proof}
From \eqref{focus-data} we have
\begin{align*}
\tilde p_j=q_j,\quad \tilde q_j=p_j,\quad \tilde p_{N+j}=q_{N+j}+2\omega_1,\quad
\tilde q_{N+j}=p_{N+j}-2\omega_1,
\quad 1\le j\le N,
\end{align*}
which implies \(q_i\equiv\tilde p_i\pmod{\Lambda_p}\), \(\zeta(p_i)+\zeta(q_i)=\zeta(\tilde p_i)+\zeta(\tilde q_i)\), for $i=1,\ldots,2N$. For both \(c=\omega_1\) and \(c=\omega_1+\i\omega_2\) cases, the parameter \(\rho\) satisfies \(|\rho|^2=e^{\zeta(\mathrm i\omega_2)(\overline c-c)}\) and for $i,j=1,\ldots,N$,
\begin{align*}
    \overline{\xi_n}
&=\xi_{-n}+2n\omega_1-2\mathrm i\omega_2, \\
\overline{\theta_{ji}}
&=
\theta_{N+i,N+j}
+2\zeta(\mathrm i\omega_2)(p_{N+i}+q_{N+j}),\\
\overline{\Phi_{\xi_n}(p_j+q_i)}
&=
e^{[2n\zeta(\omega_1)-2\zeta(\mathrm i\omega_2)]
(p_{N+i}+q_{N+j})}
\Phi_{\xi_{-n}}(p_{N+i}+q_{N+j}),\\
\overline{\left[\frac{\Phi_c(-q_i)}{\Phi_c(p_j)}\right]}
&=
e^{-2\zeta(\omega_1)(p_{N+i}+q_{N+j})}
\left[\frac{\Phi_c(-q_{N+j})}{\Phi_c(p_{N+i})}\right]^{-1}.
\end{align*}
It follows that
\begin{align*}
  \overline{m_{ji}^{(n)}}
&=c_i\delta_{ij}
+\Phi_{\xi_{-n}}(p_{N+i}+q_{N+j})
\left[\frac{\Phi_c(-q_{N+j})}{\Phi_c(p_{N+i})}\right]^{-n}
e^{\theta_{N+i,N+j}}=m_{N+i,N+j}^{(-n)}. 
\end{align*}
Similarly, we have
\begin{align*}
\overline{m_{N+j,i}^{(n)}}=m_{N+i,j}^{(-n)},\quad
\overline{m_{j,N+i}^{(n)}}=m_{i,N+j}^{(-n)},\quad
\overline{m_{N+j,N+i}^{(n)}}=m_{ij}^{(-n)},
\end{align*}
so
\[
M_n^\dagger=PM_{-n}P, \quad P=\left(\begin{smallmatrix}0&I_N\\I_N&0\end{smallmatrix}\right).
\]
Taking determinants and using \(P^2=I_{2N}\), we obtain \(\overline{\det M_n}=\det M_{-n}\). Subsequently \(\overline{\hat\tau_{n}} = \hat\tau_{-n}\) as
\[
\overline{G_n\sigma(\xi_n)}
=
\left(
|\rho|^2e^{2\zeta(\mathrm i\omega_2)(c-\omega_1)}
\right)^n G_{-n}\sigma(\xi_{-n}).
\]
Let us show the nonsingularity. The normalized denominator is
\begin{equation*}
 f=\hat\tau_0
 =\frac{e^{\wp(c)x^2/2-\zeta(\i\omega_2)x}
              \sigma(\xi_0)}{\sigma(\i\omega_2)}
       \det M_0,
 \quad \xi_0=x+\i\omega_2.
\end{equation*}
The prefactor is positive by \eqref{sigma-positive}.
Thus it suffices to prove $\det M_0>0$. Since $\Re p_{N+j}=\Re p_j+\omega_1$, simultaneously
interchange rows $j,N+j$ and columns $j,N+j$ whenever
$\Re p_j<0$. After relabeling,
\[
 0<\Re p_j<\omega_1,\quad
 \Re p_{N+j}\in(-\omega_1,0)\cup(\omega_1,2\omega_1), \quad j=1,\ldots, N.
\]
These interchanges preserve the determinant and the relations
$q_{N+j}=\overline{p_j}$, $q_j=\overline{p_{N+j}}$ and
$c_{N+j}=c_j$.

Write \(A=\mat_{1\leq i,j\leq N}\bigl(m_{ij}^{(0)}\bigr)\), \(B_+=\mat_{1\leq i,j\leq N}\bigl(m_{i,N+j}^{(0)}\bigr)\), \(B_-=-\mat_{1\leq i,j\leq N}\bigl(m_{N+i,j}^{(0)}\bigr)\),
\begin{equation}
 M_0=
 \begin{pmatrix}
 A&B_+\\
 -B_-&A^\dagger
 \end{pmatrix}.
\end{equation}
The conjugation identities give $B_\pm^\dagger=B_\pm$. Note that
\begin{equation}
 \begin{aligned}
 \det M_0
 &=\det B_+\,
   \det\!\left(B_-+A^\dagger B_+^{-1}A\right).
 \end{aligned}
 \label{focus-positive-N}
\end{equation}
We show each determinant is positive.
For each $h=1,\ldots,N$, the elliptic Cauchy determinant
identity \eqref{cauchy} gives
\[
 \begin{aligned}
&
\det_{1\le i,j\le h}\bigl(m_{i,N+j}^{(0)}\bigr)=
 \exp\left(
 \sum_{i=1}^h
 \left[\theta_{i,N+i}+2\zeta(\i\omega_2)\Re p_i\right]
 \right) \\
& \quad 
 \left[
 e^{-2\zeta(\i\omega_2)\sum_{i=1}^h\Re p_i}
 \frac{\sigma\!\left(\xi_0+2\sum_{i=1}^h\Re p_i\right)}
      {\sigma(\xi_0)}
 \right]
 \frac{\displaystyle
       \prod_{1\leq i<j\leq h}|\sigma(p_i-p_j)|^2}
      {\displaystyle
       \prod_{i=1}^h\sigma(2\Re p_i)
       \prod_{1\leq i<j\leq h}
                         |\sigma(p_i+\overline{p_j})|^2}
 >0.
 \end{aligned}
\]
Indeed,
\[
 \sum_{i=1}^h
 \left[\theta_{i,N+i}+2\zeta(\i\omega_2)\Re p_i\right]
 =
 2\Re\sum_{i=1}^h
 \left[-\zeta(p_i)x-\i\wp(p_i)t\right]\in\R,
\]
so the exponential is positive. The bracketed sigma quotient
is positive by \eqref{sigma-ratio-theta}, and
$\sigma(2\Re p_i)>0$ because $0<\Re p_i<\omega_1$. Thus all leading principal minors of $B_+$ are positive, and Sylvester's
criterion shows that $B_+$ is Hermitian positive definite. Similarly, one finds that $B_-$ is also Hermitian positive definite.

For every nonzero $\bm v\in\C^N$,
\[
 \begin{aligned}
 \bm v^\dagger
 \left(B_-+A^\dagger B_+^{-1}A\right)\bm v
 &=
 \bm v^\dagger B_-\bm v
 +(A\bm v)^\dagger B_+^{-1}(A\bm v)>0.
 \end{aligned}
\]
The first term is strictly positive and the second is
nonnegative. Hence $B_-+A^\dagger B_+^{-1}A$ is Hermitian
positive definite, and
\[
 \det\!\left(B_-+A^\dagger B_+^{-1}A\right)>0.
\]
Therefore
$\hat\tau_0>0$.
\end{proof}
\begin{theorem}[Defocusing NLS solutions]\label{thm:defocusing}
Let \(K=N\), $c=\i\omega_2$, and take \(N\) distinct spectral parameters \(p_1, \ldots, p_N\) such that \(p_j\in(0,\omega_1)\pm\frac{\i\omega_2}{2}\). Set
\begin{equation}
q_j=\overline{p_j},\quad \rho = e^{-\zeta(\i\omega_2)\i\omega_2}, \quad j=1,\ldots, N,
 \label{defocus-data}
\end{equation}
where \(c_j> 0\), \(\gamma_{ij}=-\zeta(\i\omega_2)(p_i+q_j)+\delta_i+\overline{\delta_j},\delta_j\in\C\).
The tau function \eqref{nls-kernel} with the above parameter restrictions satisfies \eqref{nls-standard} for \(\varepsilon=-1\). Therefore, it gives the soliton solution to the defocusing NLS equation by \eqref{nls-tau-quotient}. In addition,  \(\hat \tau_0 > 0\). In other words, the solution is nonsingular.
\end{theorem}
\begin{proof}
From the given parameters,
\[
\begin{aligned}
\tilde p_j=q_j+2c,\quad \tilde q_j=p_j-2c,
&\quad p_j\in(0,\omega_1)+\frac c2,\\
\tilde p_j=q_j,\quad \tilde q_j=p_j,
&\quad p_j\in(0,\omega_1)-\frac c2.
\end{aligned}
\]
Since \(2c\in\Lambda_p\), we obtain
\[
q_j\equiv\tilde p_j\pmod{\Lambda_p},
\quad
\zeta(p_j)+\zeta(q_j)
=\zeta(\tilde p_j)+\zeta(\tilde q_j),
\]
which gives the required dimension reduction. Moreover,
\[
|\rho|^2
=e^{-2\zeta(\mathrm i\omega_2)\mathrm i\omega_2}
=e^{\zeta(\mathrm i\omega_2)(\overline c-c)}.
\]
Using \(q_j=\overline{p_j}\), \(\overline c=-c\), and the prescribed \(\gamma_{ij}\), we have, for \(1\le i,j\le N\),
\[
\begin{aligned}
\overline{\xi_n}
&=\xi_{-n}-2\mathrm i\omega_2,\\
\overline{\theta_{ji}}
&=\theta_{ij}
+2\zeta(\mathrm i\omega_2)(p_i+q_j),\\
\overline{\Phi_{\xi_n}(p_j+q_i)}
&=
e^{-2\zeta(\mathrm i\omega_2)(p_i+q_j)}
\Phi_{\xi_{-n}}(p_i+q_j),\\
\overline{\left[\frac{\Phi_c(-q_i)}{\Phi_c(p_j)}\right]}
&=
\frac{\sigma(q_j)\sigma(p_i+c)}
{\sigma(q_j-c)\sigma(p_i)}
=
\left[\frac{\Phi_c(-q_j)}{\Phi_c(p_i)}\right]^{-1},
\end{aligned}
\]
which lead to
\[
\overline{m_{ji}^{(n)}}
=
c_i\delta_{ij}
+\Phi_{\xi_{-n}}(p_i+q_j)
\left[\frac{\Phi_c(-q_j)}{\Phi_c(p_i)}\right]^{-n}
e^{\theta_{ij}}
=m_{ij}^{(-n)}.
\]
Consequently,
\[
M_n^\dagger=M_{-n},
\quad
\overline{\det M_n}=\det M_{-n}.
\]
Moreover, since
\begin{align*}
\overline{G_n\sigma(\xi_n)}
&=
\left(
|\rho|^2e^{2\zeta(\mathrm i\omega_2)\mathrm i\omega_2}
\right)^nG_{-n}\sigma(\xi_{-n})=G_{-n}\sigma(\xi_{-n}),
\end{align*}
one obtains
\begin{align*}
\overline{\hat\tau_n}
&=
\overline{G_n\sigma(\xi_n)}\,\overline{\det M_n}
=
G_{-n}\sigma(\xi_{-n})\det M_{-n}
=\hat\tau_{-n}.
\end{align*}
Let us show the nonsingularity. 
Similar to the focusing case, it suffices to prove $\det M_0>0$.
Since $q_j=\overline{p_j}$, expansion along the constant
diagonal gives
\[
 \det M_0
 =
 \sum_{I\subseteq\{1,\ldots,N\}}
 \left(\prod_{j\notin I}c_j\right)
 \det_{i,j\in I}
 \left(\Phi_{\xi_0}(p_i+\overline{p_j})e^{\theta_{ij}}\right).
\]
For every nonempty $I$, the phase condition gives
\[
 \sum_{i\in I}
 \left[\theta_{ii}+2\zeta(\i\omega_2)\Re p_i\right]
 =
 2\Re\sum_{i\in I}
 \left[-\zeta(p_i)x-\i\wp(p_i)t+\delta_i\right]
 \in\R.
\]
Thus the elliptic Cauchy identity \eqref{cauchy} and
\eqref{sigma-ratio-theta} give
\[
 \begin{aligned}
 &\det_{i,j\in I}
 \left(\Phi_{\xi_0}(p_i+\overline{p_j})e^{\theta_{ij}}\right)\\
 &\quad=
 \exp\left(
 \sum_{i\in I}
 \left[\theta_{ii}+2\zeta(\i\omega_2)\Re p_i\right]
 \right)
 \left[
 e^{-2\zeta(\i\omega_2)\sum_{i\in I}\Re p_i}
 \frac{\sigma\!\left(\xi_0+2\sum_{i\in I}\Re p_i\right)}
      {\sigma(\xi_0)}
 \right]\\
 &\quad\times
 \frac{\displaystyle
       \prod_{\substack{i<j\\i,j\in I}}|\sigma(p_i-p_j)|^2}
      {\displaystyle
       \prod_{i\in I}\sigma(2\Re p_i)
       \prod_{\substack{i<j\\i,j\in I}}
                         |\sigma(p_i+\overline{p_j})|^2}
 >0.
 \end{aligned}
\]
Here $\sigma(2\Re p_i)>0$ since $0<\Re p_i<\omega_1$.
As $c_j>0$, all terms in the expansion are positive.
Therefore $\det M_0>0$ gives $\hat\tau_0>0$.
\end{proof}

\subsection{Classification of the three elliptic seed solutions}
\label{subsec:nls-examples}

For $N=0$, the empty determinant is one and
$\tau_n=\sigma(\xi_n)$. Hence
\[
 u_0^{(c)}=r_c(x)e^{3\i\wp(c)t},\quad
 r_c(x)=\rho e^{-\zeta(c)x}\Phi_c(x+\i\omega_2).
\]
With the choices of $c$ and $\rho$ in
Theorems~\ref{thm:focusing} and \ref{thm:defocusing}, the
Weierstrass--Jacobi identities give
\begin{equation}
 \begin{aligned}
 r_{\omega_1}(x)&=\nu\dn(\nu x\mid m),\\
 r_{\omega_1+\i\omega_2}(x)
     &=\nu\sqrt m\,\cn(\nu x\mid m),\\
 r_{\i\omega_2}(x)&=\nu\sqrt m\,\sn(\nu x\mid m).
 \end{aligned}
 \label{three-r}
\end{equation}
The three seed solutions are therefore
\begin{align}
 u_{0,\dn}
   &=\nu\dn(\nu x\mid m)e^{\i\nu^2(2-m)t},
 \label{seed-dn}\\
 u_{0,\cn}
   &=\nu\sqrt m\,\cn(\nu x\mid m)e^{\i\nu^2(2m-1)t},
 \label{seed-cn}\\
 u_{0,\sn}
   &=\nu\sqrt m\,\sn(\nu x\mid m)e^{-\i\nu^2(1+m)t}.
 \label{seed-sn}
\end{align}
The $\dn$ and $\cn$ seeds correspond to
$c=\omega_1$ and $c=\omega_1+\i\omega_2$ and solve focusing NLS.
The $\sn$ seed corresponds to $c=\i\omega_2$ and solves
defocusing NLS.

These formulas can also be verified directly. Substitution of
$u_0^{(c)}=r_c(x)e^{3\i\wp(c)t}$ into \eqref{intro:nls} gives
\begin{equation}
 r_c''-3\wp(c)r_c+2\varepsilon r_c^3=0.
 \label{seed-ode}
\end{equation}
The Jacobi differential equations and \eqref{roots} give
the frequencies $\nu^2(2-m)$, $\nu^2(2m-1)$ and
$-\nu^2(1+m)$ in \eqref{seed-dn}--\eqref{seed-sn}.

The $\dn$ profile is strictly positive, whereas the $\cn$ and
$\sn$ profiles change sign and have simple zeros.
The spatial period of the field is $2K(m)/\nu$ for $\dn$ and
$4K(m)/\nu$ for $\cn$ and $\sn$. All three intensities have
period $2K(m)/\nu$.
Each seed depends on one elliptic spatial argument and is
therefore a one-phase elliptic wave. The index $N$ counts the
additional solitons on this seed.

\subsection{One-soliton solutions (\texorpdfstring{$N=1$}{N=1})}

For focusing NLS, $N=1$ uses two spectral points and a
$2\times2$ determinant. For defocusing NLS, it uses one
spectral point and a $1\times1$ determinant.

\subsubsection*{One focusing dressing}

For $N=1$, the spectral data are
\[
 q_1=\tilde p_1,\quad
 p_2=\overline{\tilde p_1},\quad
 q_2=\overline{p_1},\quad
 c_2=c_1>0.
\]
The matrix and tau function are
\begin{equation}
 M_n=
 \begin{pmatrix}
 m_{11}^{(n)}&m_{12}^{(n)}\\
 m_{21}^{(n)}&m_{22}^{(n)}
 \end{pmatrix},
 \quad
 \tau_n=\sigma(\xi_n)\det M_n,
 \label{focus-one-matrix}
\end{equation}
where the entries are given by \eqref{nls-kernel}.
In particular, the diagonal entries include the constant $c_1$.
Expanding the determinant gives
\begin{equation}
 \det M_n
 =m_{11}^{(n)}m_{22}^{(n)}
  -m_{12}^{(n)}m_{21}^{(n)}.
 \label{focus-one-det}
\end{equation}
The one-soliton solution on either focusing seed is
\begin{equation}
 u_1^{(c)}
 =u_0^{(c)}
 \frac{m_{11}^{(1)}m_{22}^{(1)}
                  -m_{12}^{(1)}m_{21}^{(1)}}
      {m_{11}^{(0)}m_{22}^{(0)}
                  -m_{12}^{(0)}m_{21}^{(0)}},
 \quad c=\omega_1,\ \omega_1+\i\omega_2.
 \label{focus-one}
\end{equation}
At a zero of the $\cn$ seed, this expression is evaluated
through the full tau quotient \eqref{nls-tau-quotient}.

For real $p_1$, the nonconstant diagonal terms
$m_{11}^{(n)}-c_1$ and $m_{22}^{(n)}-c_1$ have time factors
\[
 e^{-\i[\wp(p_1)-\wp(\tilde p_1)]t},
 \quad
 e^{\i[\wp(p_1)-\wp(\tilde p_1)]t},
\]
respectively, while the off-diagonal entries are independent
of $t$. Thus
\begin{equation}
 T_{\rm B}
 =\frac{2\pi}{|\wp(p_1)-\wp(\tilde p_1)|}
 \label{breather-period}
\end{equation}
is an intensity period whenever
$\wp(p_1)\ne\wp(\tilde p_1)$.

The spatial exponential coefficient is
\begin{equation}
 \kappa_{\rm f}
 =-\zeta(p_1)-\zeta(\tilde p_1)
  +\frac{\zeta(\omega_1)}{\omega_1}
                         (p_1+\tilde p_1).
 \label{Bloch-rate}
\end{equation}
When $\Re\kappa_{\rm f}\ne0$, the solution is localized
relative to translated elliptic backgrounds.
This holds for sufficiently small positive $p_1$, since
$\Re\kappa_{\rm f}=-1/p_1+O(1)$.
For real spectral data, the localized solution is a breather
with intensity period \eqref{breather-period}.

Positivity of the denominator is explicit at this order.
At $n=0$, quasi-periodicity gives
\begin{equation}
 \begin{aligned}
 m_{22}^{(0)}&=\overline{m_{11}^{(0)}},\quad
 m_{21}^{(0)}=-\Gamma(x,t)m_{12}^{(0)},\\
 \Gamma(x,t)
 &=\exp\Bigl\{
   2\bigl[\zeta(\omega_1)+\Re\zeta(p_1)
                    -\Re\zeta(\tilde p_1)\bigr]x\\
 &\hspace{24mm}
   -2\bigl[\Im\wp(p_1)+\Im\wp(\tilde p_1)\bigr]t
       \Bigr\}>0.
 \end{aligned}
 \label{one-block}
\end{equation}
Moreover, $m_{12}^{(0)}$ is real and nonzero by
\eqref{sigma-ratio-theta}, since
$2\Re p_1\in(-2\omega_1,0)\cup(0,2\omega_1)$.
Consequently,
\begin{equation}
 \det M_0
 =|m_{11}^{(0)}|^2
   +\Gamma(x,t)\bigl(m_{12}^{(0)}\bigr)^2>0.
 \label{one-positive}
\end{equation}

\subsubsection*{One defocusing dressing}

Take $c=\i\omega_2$,
$p_1\in(0,\omega_1)\pm\i\omega_2/2$ and
$q_1=\overline{p_1}$. The one-row tau function is
\begin{equation}
 \tau_n
 =c_1\sigma(\xi_n)
 +\frac{\sigma(\xi_n+2\Re p_1)}{\sigma(2\Re p_1)}
   \left[\frac{\Phi_c(-q_1)}{\Phi_c(p_1)}\right]^n
   e^{\theta_{11}},
 \label{sn-one-tau}
\end{equation}
where
\begin{equation}
 \theta_{11}
 =-2\Re\zeta(p_1)x+2\Im\wp(p_1)t
  -2\zeta(\i\omega_2)\Re p_1+2\Re\delta_1.
 \label{sn-one-phase}
\end{equation}
Thus the one-soliton solution is
\begin{equation}
 \begin{aligned}
 u_{1,\sn}
 ={}&\frac{\rho}{\sigma(c)}
       e^{-\zeta(c)x+3\i e_2t}\\
 &\times
 \frac{
 c_1\sigma(\xi_1)
 +\dfrac{\sigma(\xi_1+2\Re p_1)}{\sigma(2\Re p_1)}
       \dfrac{\Phi_c(-q_1)}{\Phi_c(p_1)}e^{\theta_{11}}
 }{
 c_1\sigma(\xi_0)
 +\dfrac{\sigma(\xi_0+2\Re p_1)}{\sigma(2\Re p_1)}
       e^{\theta_{11}}
 }.
 \end{aligned}
 \label{sn-one-field}
\end{equation}
The denominator determinant satisfies
\begin{equation}
 m_{11}^{(0)}
 =c_1+\Phi_{\xi_0}(2\Re p_1)e^{\theta_{11}}
 >c_1>0.
 \label{sn-one-positive}
\end{equation}
Indeed, \eqref{sigma-ratio-theta} gives positivity of the
normalized sigma quotient, and $\sigma(2\Re p_1)>0$.

\begin{figure}[!htbp]
  \centering
  \subfloat[Focusing $\dn$ breather.]{%
    \includegraphics[width=0.32\textwidth]{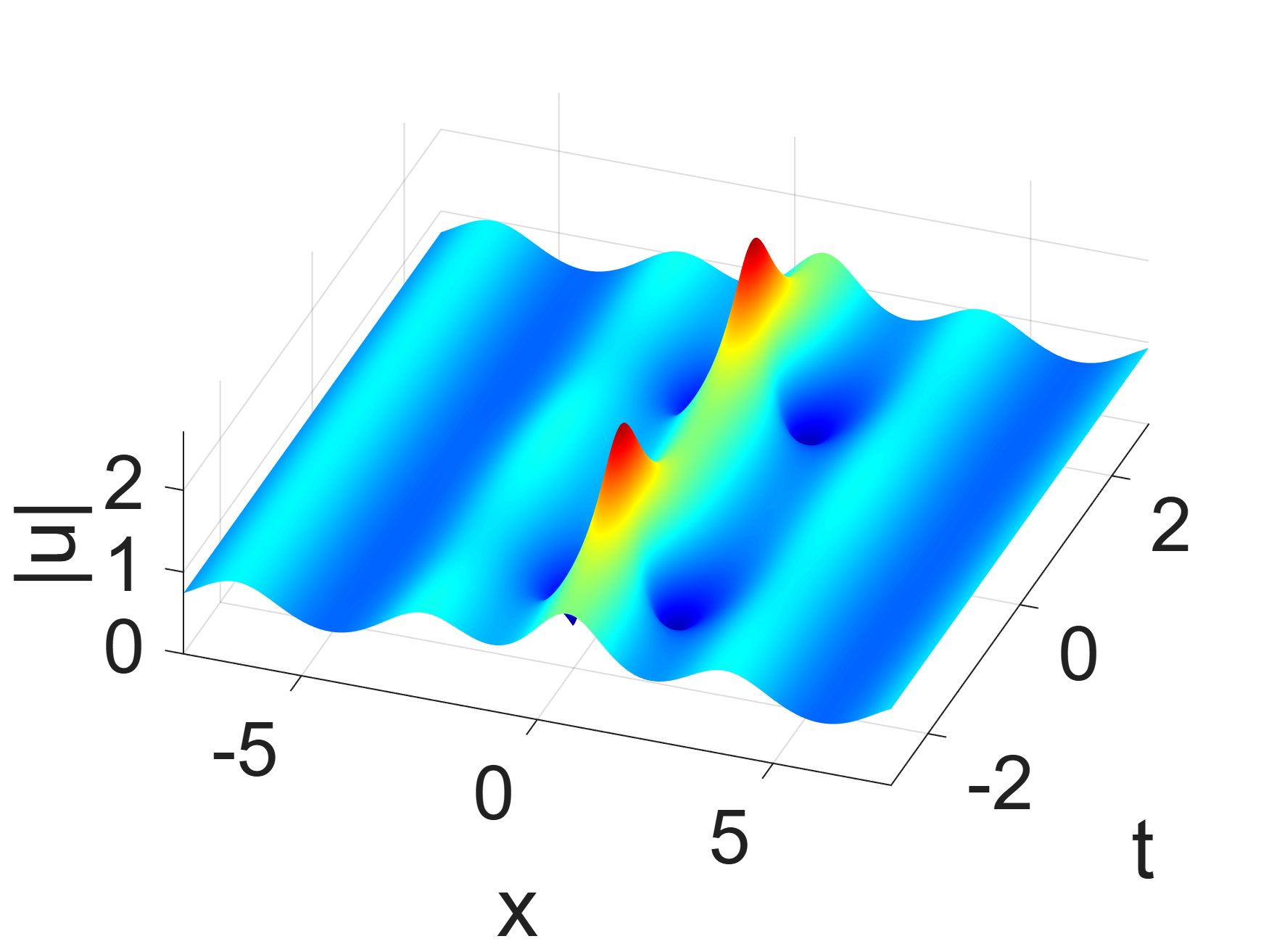}}
  \hfill
  \subfloat[Focusing $\cn$ breather.]{%
    \includegraphics[width=0.32\textwidth]{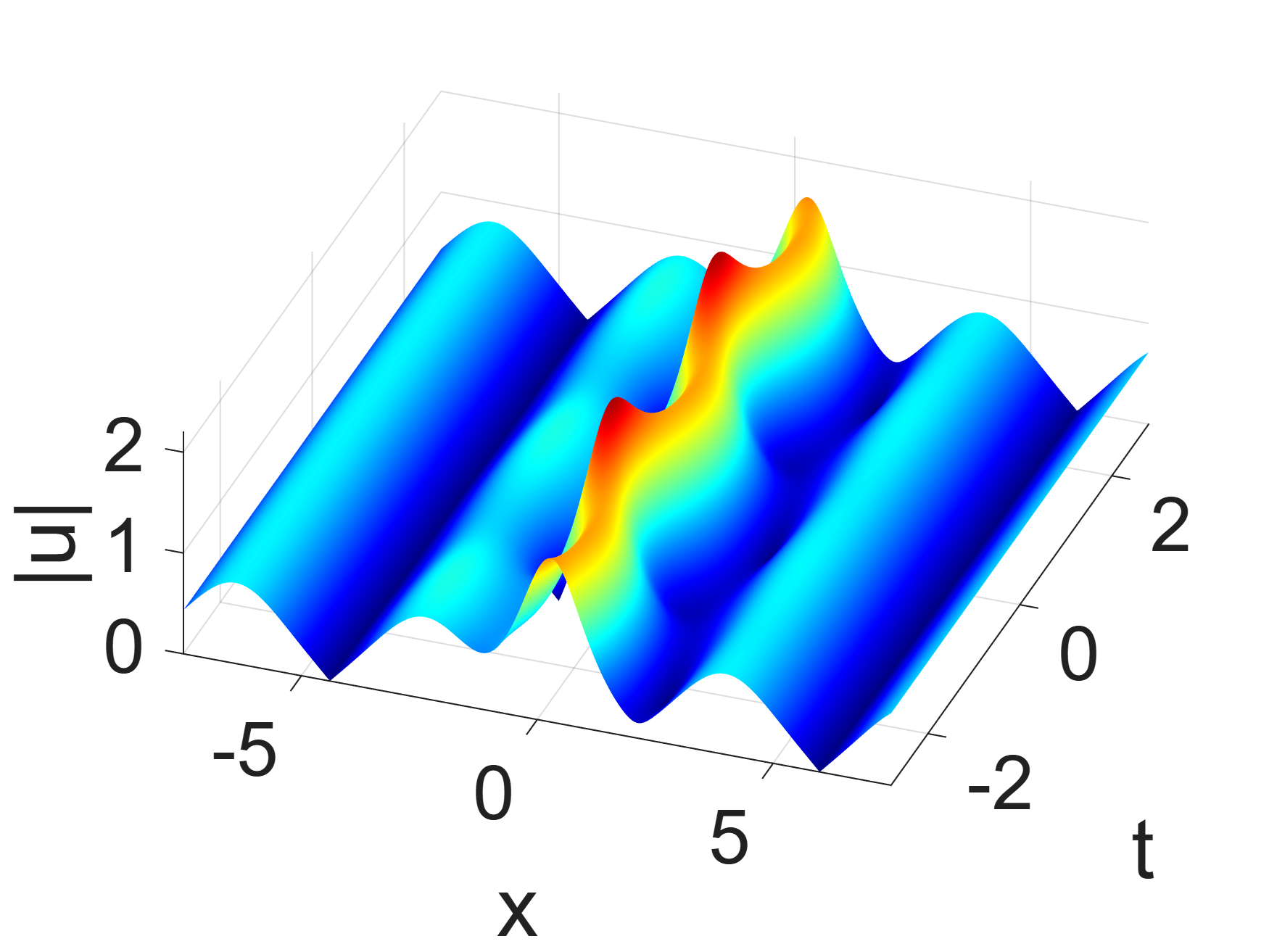}}
  \hfill
  \subfloat[Dark $\sn$ soliton.]{%
    \includegraphics[width=0.32\textwidth]{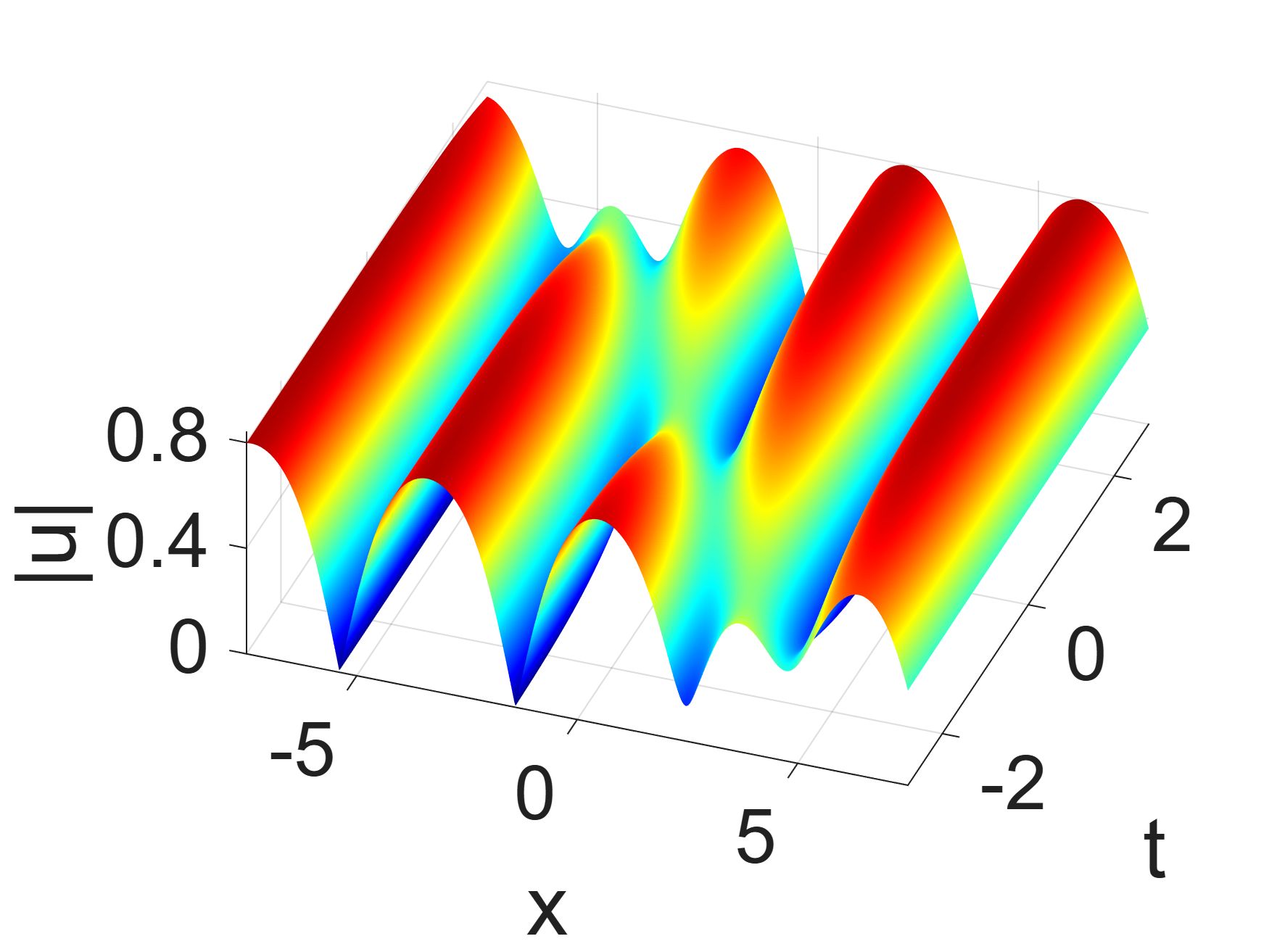}}
  \caption{The one-soliton NLS amplitude $|u|$ with $N=1$, $\nu=1$, $m=0.64$,
    $c_j=1$, and $\delta_1=0$.
    (a) $c=\omega_1$, $p_1=0.6$. (b) $c=\omega_1+\i\omega_2$, $p_1=0.6$.
    (c) $c=\i\omega_2$, $p_1=0.7+\i\omega_2/2$.}
  \label{fig:nls-one-solitons}
\end{figure}

The spatial exponential coefficient and mean velocity are
\begin{equation}
 \kappa_{\sn}
 =-2\Re\zeta(p_1)
  +\frac{2\zeta(\omega_1)}{\omega_1}\Re p_1,
 \quad
 v_{\sn}=-\frac{2\Im\wp(p_1)}{\kappa_{\sn}}.
 \label{sn-velocity}
\end{equation}
When $\kappa_{\sn}\ne0$, the solution joins two translated
periodic backgrounds and describes an elliptic dark excitation.
The bounded periodic factor in \eqref{sn-one-positive}
modulates its position about the mean trajectory.
Figure~\ref{fig:nls-one-solitons} shows the one-soliton amplitude on each
of the three elliptic backgrounds.

\FloatBarrier
\section{Higher-order rogue waves on elliptic backgrounds}
\label{sec:nls-rogue}

We construct higher-order rogue waves of focusing NLS by applying
spectral derivatives to the same parent Gram kernel. Fix $0<m<1$
and take $c=\omega_1$ or $c=\omega_1+\i\omega_2$ for the $\dn$
or $\cn$ background, respectively. We retain $\rho$, $r_c$ and
the normalization of Section~\ref{sec:nls}, with
$\xi_n=x+nc+\i\omega_2$,
$\tau_n=\sigma(\xi_n)\det M_n$,
$\hat\tau_n=G_n\tau_n$ and
$u_0^{(c)}=r_c(x)e^{3\i\wp(c)t}$.
Here $N$ denotes the rogue-wave order and the determinant size;
in Theorem~\ref{thm:focusing}, it counts spectral pairs.

The construction extends the spectral-operator method of
\cite{OhtaYang2012Rogue} to the elliptic kernel, using the
exponential parametrization of Yang and Yang
\cite[Appendix~A]{YangYang2021Patterns}.
Rogue waves on elliptic backgrounds constructed by Darboux
transformations are given in
\cite{ChenPelinovsky2018,FengLingTakahashi2020}.

\subsection{Spectral differential operators and the NLS reduction}
\label{subsec:nls-rogue-reduction}

Take the Gram determinant tau function \eqref{parent}--\eqref{parent-M}
with $c_{ij}=0$, and use $c=\omega_1,\omega_1+\i\omega_2$ and $\rho$ from
Theorem~\ref{thm:focusing}. Choose
\begin{equation}
 a\in\left\{\frac c2,\frac c2+\i\omega_2\right\},
 \label{nls-rogue-branch}
\end{equation}
and note that \(2a\equiv2\bar a\equiv c\pmod{\Lambda_p}, a+\bar a=\omega_1\).
For $N\geq1$, take $a_1,\ldots,a_{2N-1}\in\C$. Following
\cite[Appendix~A]{YangYang2021Patterns}, define
\begin{align}
\label{nls-rogue-kernel}
  m^{(n)}(p,q)
 ={}&\Phi_{\xi_n}(p+q)
 \left[\frac{\Phi_c(-q)}{\Phi_c(p)}\right]^n
 e^{\theta(p,q)},\quad \xi_n=x_1+s_1+nc+\i\omega_2,\\
 \theta(p,q)={}&-[\zeta(p)+\zeta(q)]x_1
       -\i[\wp(p)-\wp(q)]t
       -[\zeta(p+c)+\zeta(q-c)]s_1+\gamma(p,q),\nonumber\\
 \gamma(p,q)={}&
-\zeta(\mathrm i\omega_2)(p+q)
+\sum_{k=1}^{2N-1}
\left[
a_k(p-a)^k+\bar a_k(q-\bar a)^k
\right],\nonumber
\end{align}
and
\begin{equation}
 A_i=\frac{1}{i!}\partial_p^i,\quad
 B_j=\frac{1}{j!}\partial_q^j,\quad i,j\geq0.
 \label{nls-rogue-operators}
\end{equation}
Differentiate in $p,q$ independently and then set
$p=a$, $q=\bar a$:
\begin{equation}
 \begin{aligned}
 m_{ij}^{(n)}
 &=A_iB_jm^{(n)}(a,\bar a),\\
 M_n&=\mat_{1\leq i,j\leq N}
          \bigl(m_{2i-1,\,2j-1}^{(n)}\bigr),\quad
 \tau_n=\sigma(\xi_n)\det M_n.
 \end{aligned}
 \label{nls-rogue-operator-tau}
\end{equation}
As in Section~\ref{sec:nls}, the normalized sequence is
$\hat\tau_n=G_n\tau_n$. As in \cite{OhtaYang2012Rogue}, the differential operators \(A_i\) and \(B_j\) preserve the differential relations underlying the Gram determinant construction, so \(\tau_n\) satisfies \eqref{mkp} and \eqref{parent-toda}.

To establish the dimensional reduction, consider
\begin{equation}
\begin{aligned}
 (\partial_{x_1}-\partial_{s_1})m^{(n)}
 &=\bigl[
\zeta(p+c)-\zeta(p)
+\zeta(q-c)-\zeta(q)
\bigr]m^{(n)}\\
&=\bigl[
\zeta(p+c)-\zeta(p)
+\zeta(q+c)-\zeta(q) - 2\zeta(c)\bigr]m^{(n)}\\
   &=[F(p)+F(q)]m^{(n)},\\
 F(p)&=\zeta(p+c)-\zeta(p)-\zeta(c)
      =\frac{\wp'(p)}{2[\wp(p)-\wp(c)]}.
 \end{aligned}
 \label{nls-rogue-F}
\end{equation}
Here $\zeta(q-c)=\zeta(q+c)-2\zeta(c)$.
The half-period identities give
\[
 F(-p)=F(p+c)=-F(p),\quad F(c-p)=F(p).
\]
Together with \eqref{nls-rogue-branch}, this implies
\[
 F(a+\lambda)=F(a-\lambda),\quad
 F(\bar a+\lambda)=F(\bar a-\lambda),
\]
so
\[
 F^{2k+1}(a)=0, \quad F^{2k+1}(\bar a)=0,\quad k=1,2,\ldots.
\]
Thus the reduction multiplier has an even expansion at
each evaluation point.
For any analytic function $v$, Leibniz's rule gives
\begin{equation}
 \left.A_i(Fv)\right|_{p=a}
 =
 \sum_{k=0}^{\lfloor i/2\rfloor}
 \frac{F^{(2k)}(a)}{(2k)!}
 \left.A_{i-2k}v\right|_{p=a}.
 \label{nls-rogue-lower}
\end{equation}
For the odd orders $1,3,\ldots,2N-1$, every term with
$k>0$ duplicates a preceding row in the differentiated
determinant. The column calculation is the same.
Since $(\partial_{x_1}-\partial_{s_1})\xi_n=0$, we obtain
\begin{equation}
 (\partial_{x_1}-\partial_{s_1})\tau_n
 =N[F(a)+F(\bar a)]\tau_n.
 \label{nls-rogue-reduction}
\end{equation}
The coefficient on the right is constant, so
\[
 D_{x_1}D_{s_1}\tau_n\cdot\tau_n
 =D_{x_1}^2\tau_n\cdot\tau_n.
\]
The Toda equation therefore gives
\eqref{nls-parent-bilinear}. We can therefore set \(x_1=x, s_1 = 0\) and write
\[
 \theta(p,q)
 =-[\zeta(p)+\zeta(q)]x
  -\i[\wp(p)-\wp(q)]t+\gamma,
 \quad
 \xi_n=x+nc+\i\omega_2.
\]
For the complex conjugation reduction, quasi-periodicity and
$\bar c=2\omega_1-c$ give
\begin{align*}
 \overline{\xi_n}
 &=\xi_{-n}+2n\omega_1-2\i\omega_2,\\
 \overline{\theta(\bar q,\bar p)}
 &=\theta(p,q)+2\zeta(\i\omega_2)(p+q),\\
 \overline{\Phi_{\xi_n}(\bar q+\bar p)}
 &=
 e^{[2n\zeta(\omega_1)-2\zeta(\i\omega_2)](p+q)}
 \Phi_{\xi_{-n}}(p+q),\\
 \overline{\left[
 \frac{\Phi_c(-\bar p)}{\Phi_c(\bar q)}
 \right]}
 &=
 e^{-2\zeta(\omega_1)(p+q)}
 \left[\frac{\Phi_c(-q)}{\Phi_c(p)}\right]^{-1}.
\end{align*}
It follows that
\[
 \overline{m^{(n)}(\bar q,\bar p)}
 =
 \Phi_{\xi_{-n}}(p+q)
 \left[\frac{\Phi_c(-q)}{\Phi_c(p)}\right]^{-n}
 e^{\theta(p,q)}
 =
 m^{(-n)}(p,q).
\]
Applying $A_iB_j$ and then setting $p=a$, $q=\bar a$, we obtain
\[
 \overline{m_{ji}^{(n)}}
 =
 \left.
 A_iB_j\overline{m^{(n)}(\bar q,\bar p)}
 \right|_{p=a,\,q=\bar a}
 =
 m_{ij}^{(-n)}.
\]
Consequently,
\[
 M_n^\dagger=M_{-n},
 \quad
 \overline{\det M_n}=\det M_{-n}.
\]
Moreover, the normalization \eqref{nls-gauge} gives
\[
 \overline{G_n\sigma(\xi_n)}
 =
 \left(
 |\rho|^2e^{2\zeta(\i\omega_2)(c-\omega_1)}
 \right)^n
 G_{-n}\sigma(\xi_{-n})
 =
 G_{-n}\sigma(\xi_{-n}),
\]
where the last equality follows from
$\bar c+c=2\omega_1$ and the condition on $|\rho|^2$.
Therefore,
\[
 \overline{\hat\tau_n}
 =
 \overline{G_n\sigma(\xi_n)}\,
 \overline{\det M_n}
 =
 G_{-n}\sigma(\xi_{-n})\det M_{-n}
 =
 \hat\tau_{-n}.
\]
Thus the normalized pair satisfies \eqref{nls-standard}.
Its nonsingularity is proved below.

\subsection{General determinant formulas and nonsingularity}
\label{subsec:nls-rogue-determinant}

\begin{theorem}[Elliptic-background rogue waves]
\label{thm:nls-rogue}
For the spectral data and phase parameters in
\eqref{nls-rogue-branch}--\eqref{nls-rogue-operator-tau},
the focusing NLS equation admits the solution of the form \eqref{nls-tau-quotient}
where
\[
\begin{aligned}
 \hat\tau_n&=G_n\tau_n,\quad
 \tau_n=\sigma(\xi_n)\det M_n,\quad
 \xi_n=x+nc+\i\omega_2,\\
 M_n&=\mat_{1\le i,j\le N}
       \bigl(m_{2i-1,\,2j-1}^{(n)}\bigr), \quad m_{ij}^{(n)}=A_i B_j m^{(n)}(a,\bar a),\\
        m^{(n)}(p,q)
 &=\Phi_{\xi_n}(p+q)
 \left[\frac{\Phi_c(-q)}{\Phi_c(p)}\right]^n
 e^{\theta(p,q)},\\
 \theta(p,q)&=-[\zeta(p)+\zeta(q)]x
       -\i[\wp(p)-\wp(q)]t+\gamma(p,q),\nonumber\\
 \gamma(p,q)&=
-\zeta(\mathrm i\omega_2)(p+q)
+\sum_{k=1}^{2N-1}
\left[
a_k(p-a)^k+\bar a_k(q-\bar a)^k
\right].
\end{aligned}
\]
Here $A_i,B_j$ are defined in \eqref{nls-rogue-operators} and $G_n$ is given by \eqref{nls-gauge}
with $\varepsilon=1$.
The normalized denominator satisfies $\hat\tau_0>0$,
and the solution is globally smooth.
Its elliptic background and algebraic decay are given in
Section~\ref{subsec:nls-rogue-higher}.
\end{theorem}
\begin{proof}
The bilinear and complex conjugate reductions have been
established above. In particular, $\overline{m_{ji}^{(0)}}=m_{ij}^{(0)}$.
For $h=0,1,\ldots,2N-1$, take distinct $p_0,\ldots,p_h$
near $a$ and set $q_k=\bar p_k$. By \eqref{cauchy},
\[
\begin{aligned}
\det_{0\le i,j\le h}\bigl(m_{ij}^{(0)}\bigr)
&=
\lim_{p_0,\ldots,p_h\to a}
\frac{
\det\limits_{0\le k,l\le h}
\bigl(m^{(0)}(p_k,\bar p_l)\bigr)
}{
\displaystyle\prod_{0\le k<l\le h}|p_k-p_l|^2
}\\
&=
\lim_{p_0,\ldots,p_h\to a}
\exp\!\left(\sum_{k=0}^{h}\theta(p_k,\bar p_k)\right)
\frac{
\sigma\!\left(\xi_0+\displaystyle\sum_{k=0}^{h}
(p_k+\bar p_k)\right)
}{
\sigma(\xi_0)
\displaystyle\prod_{k,l=0}^{h}\sigma(p_k+\bar p_l)
}
\prod_{0\le k<l\le h}
\left|
\frac{\sigma(p_k-p_l)}{p_k-p_l}
\right|^2\\
&=
e^{(h+1)\theta(a,\bar a)}
\frac{
\sigma(\xi_0+(h+1)\omega_1)
}{
\sigma(\xi_0)\sigma(\omega_1)^{(h+1)^2}
},
\end{aligned}
\]
where we used $a+\bar a=\omega_1$ and $\lim_{p_0,\ldots,p_h\to a}
\prod_{0\le k<l\le h}
\left|
\frac{\sigma(p_k-p_l)}{p_k-p_l}
\right|^2=1.$
Since \(\theta(a,\bar a)
=
2\Re[-\zeta(a)x-\i\wp(a)t]
-\zeta(\i\omega_2)\omega_1\),
we obtain
\[
\begin{aligned}
\det_{0\le i,j\le h}\bigl(m_{ij}^{(0)}\bigr)
&=
\frac{
e^{2(h+1)\Re[-\zeta(a)x-\i\wp(a)t]}
}{
\sigma(\omega_1)^{(h+1)^2}
}
\left[
e^{-(h+1)\zeta(\i\omega_2)\omega_1}
\frac{\sigma(\xi_0+(h+1)\omega_1)}{\sigma(\xi_0)}
\right]
>0.
\end{aligned}
\]
The inequality follows from \eqref{sigma-ratio-theta}
and $\sigma(\omega_1)>0$. Hence \(\mat_{0\le i,j<2N}\bigl(m_{ij}^{(0)}\bigr)\)
is Hermitian positive definite by Sylvester's criterion.
Its principal submatrix on the odd indices is $M_0$,
so $\det M_0>0$. Consequently, \eqref{sigma-positive} gives
\[
\hat\tau_0
=
\frac{
e^{\wp(c)x^2/2-\zeta(\i\omega_2)x}\sigma(\xi_0)
}{
\sigma(\i\omega_2)
}
\det M_0>0.
\]
\end{proof}

\subsection{Schur-polynomial representation}
\label{subsec:nls-rogue-schur}

Recall the elementary Schur polynomials
\begin{equation}
 \exp\left(\sum_{k\geq1}v_k\lambda^k\right)
 =\sum_{j\geq0}p_j(\boldsymbol v)\lambda^j,
 \quad
 p_0=1,\quad p_1=v_1,\quad
 p_2=v_2+\tfrac12v_1^2.
 \label{nls-rogue-Schur}
\end{equation}
Set $a_k=0$ for $k\geq2N$. For $n=0,1$ and $k\geq1$,
define
$\boldsymbol x^\pm(n)=(x_k^\pm(n))_{k\geq1}$ and
$\boldsymbol h(n)=(h_k(n))_{k\geq1}$ by
\begin{subequations}\label{nls-rogue-schur-times}
\begin{align}
 x_k^+(n)
 &=
 a_k+
 \frac{-x\zeta^{(k)}(a)-\i t\wp^{(k)}(a)
       -n[\zeta^{(k-1)}(a+c)-\zeta^{(k-1)}(a)]}{k!}
 -\delta_{k1}\zeta(\i\omega_2),
 \label{nls-rogue-plus}\\
 x_k^-(n)
 &=
 \bar a_k+
 \frac{-x\zeta^{(k)}(\bar a)+\i t\wp^{(k)}(\bar a)
       +n[\zeta^{(k-1)}(\bar a-c)
                         -\zeta^{(k-1)}(\bar a)]}{k!}
 -\delta_{k1}\zeta(\i\omega_2),
 \label{nls-rogue-minus}\\
 h_k(n)
 &=
 \frac{\zeta^{(k-1)}(\xi_n+\omega_1)
                  -\zeta^{(k-1)}(\omega_1)}{k!}.
 \label{nls-rogue-mixed}
\end{align}
\end{subequations}

\begin{theorem}[Schur-polynomial representation of elliptic rogue waves]
\label{thm:nls-rogue-schur}
For the data of Theorem~\ref{thm:nls-rogue}, define
\begin{equation}
 \widetilde m_{ij}^{(n)}
 =
 \sum_{r=0}^{i}\sum_{s=0}^{j}
 \binom{r+s}{r}
 p_{r+s}(\boldsymbol h(n))
 p_{i-r}(\boldsymbol x^+(n))
 p_{j-s}(\boldsymbol x^-(n)),
 \quad 0\leq i,j\leq2N-1.
 \label{nls-rogue-schur-entry}
\end{equation}
Then, for $n=0,1$,
\[
 \tau_n
 =
 \sigma(\xi_n)\bigl[m^{(n)}(a,\bar a)\bigr]^N
 \det_{1\leq k,l\leq N}
 \bigl(\widetilde m_{2k-1,\,2l-1}^{(n)}\bigr).
\]
The solution is given by \eqref{nls-tau-quotient}.
Its normalized denominator satisfies
$\hat\tau_0=G_0\tau_0>0$ for all real $x,t$.
\end{theorem}

\begin{proof}
Set $p=a+\lambda$, $q=\bar a+\mu$,
where $\lambda,\mu$ are independent variables.
The Taylor expansion of the kernel at $p=a$, $q=\bar a$ is
\[
\begin{aligned}
m^{(n)}(a+\lambda,\bar a+\mu)
&=
\sum_{i,j\geq0}
\left.
A_iB_jm^{(n)}(p,q)
\right|_{p=a,\,q=\bar a}
\lambda^i\mu^j=
\sum_{i,j\geq0}m_{ij}^{(n)}\lambda^i\mu^j.
\end{aligned}
\]
Using $a+\bar a=\omega_1$ and
\[
 \partial_p\log\Phi_c(p)=\zeta(p+c)-\zeta(p),
 \quad
 \partial_q\log\Phi_c(-q)=\zeta(q-c)-\zeta(q),
\]
expansion around $\lambda=\mu=0$ gives
\begin{align*}
e^{\theta(a+\lambda,\bar a)-\theta(a,\bar a)}
\left[\frac{\Phi_c(a)}{\Phi_c(a+\lambda)}\right]^n
&=
\exp\left(\sum_{k\geq1}x_k^+(n)\lambda^k\right)
=
\sum_{k\geq0}p_k(\boldsymbol x^+(n))\lambda^k,\\
e^{\theta(a,\bar a+\mu)-\theta(a,\bar a)}
\left[\frac{\Phi_c(-\bar a-\mu)}{\Phi_c(-\bar a)}\right]^n
&=
\exp\left(\sum_{l\geq1}x_l^-(n)\mu^l\right)
=
\sum_{l\geq0}p_l(\boldsymbol x^-(n))\mu^l,\\
\frac{\Phi_{\xi_n}(\omega_1+\lambda+\mu)}
     {\Phi_{\xi_n}(\omega_1)}
&=
\exp\left(\sum_{d\geq1}h_d(n)(\lambda+\mu)^d\right)
=
\sum_{d\geq0}p_d(\boldsymbol h(n))(\lambda+\mu)^d\\
&=
\sum_{r,s\geq0}
\binom{r+s}{r}
p_{r+s}(\boldsymbol h(n))\lambda^r\mu^s.
\end{align*}
Therefore
\[
\begin{aligned}
\frac{m^{(n)}(a+\lambda,\bar a+\mu)}
     {m^{(n)}(a,\bar a)}
={}&
\frac{\Phi_{\xi_n}(\omega_1+\lambda+\mu)}
     {\Phi_{\xi_n}(\omega_1)}
\left[\frac{\Phi_c(a)}{\Phi_c(a+\lambda)}\right]^n
\left[\frac{\Phi_c(-\bar a-\mu)}{\Phi_c(-\bar a)}\right]^n
e^{\theta(a+\lambda,\bar a+\mu)-\theta(a,\bar a)}\\
={}&
\left(\sum_{k\geq0}p_k(\boldsymbol x^+(n))\lambda^k\right)
\left(\sum_{l\geq0}p_l(\boldsymbol x^-(n))\mu^l\right)\\
&\times\left(
\sum_{r,s\geq0}
\binom{r+s}{r}
p_{r+s}(\boldsymbol h(n))\lambda^r\mu^s
\right).
\end{aligned}
\]
The coefficient of $\lambda^i\mu^j$ is obtained by taking
$k=i-r$ and $l=j-s$, with $0\leq r\leq i$ and
$0\leq s\leq j$. Comparing with the Taylor expansion yields
\[
\frac{m_{ij}^{(n)}}{m^{(n)}(a,\bar a)}
=
\sum_{r=0}^{i}\sum_{s=0}^{j}
\binom{r+s}{r}
p_{r+s}(\boldsymbol h(n))
p_{i-r}(\boldsymbol x^+(n))
p_{j-s}(\boldsymbol x^-(n))
=
\widetilde m_{ij}^{(n)}.
\]
Factoring $m^{(n)}(a,\bar a)$ from each row gives the
stated formula for $\tau_n$. These are the tau functions
of Theorem~\ref{thm:nls-rogue}, so
\eqref{nls-tau-quotient} gives the corresponding solution
and $\hat\tau_0>0$.
\end{proof}

Moreover, at removable singularities, the expression \(u\) is understood by continuity.

\subsection{Fundamental rogue waves on the
\texorpdfstring{$\dn$ and $\cn$}{dn and cn} backgrounds}
\label{subsec:nls-rogue-fundamental}

Take $N=1$, $a=c/2$, and $a_1=0$. Let
\[
 \nu=\sqrt{\wp(\omega_1)-\wp(\i\omega_2)}>0,
 \quad
 m=
 \frac{\wp(\omega_1+\i\omega_2)-\wp(\i\omega_2)}
      {\nu^2}\in(0,1),
\]
and choose
\[
 \rho=
 \begin{cases}
 \displaystyle
 \frac{\nu}{\Phi_{\omega_1}(\i\omega_2)},
 &c=\omega_1,\\[8pt]
 \displaystyle
 \frac{\nu\sqrt m}
      {\Phi_{\omega_1+\i\omega_2}(\i\omega_2)},
 &c=\omega_1+\i\omega_2.
 \end{cases}
\]

For $N=1$ and $a=c/2$, \eqref{nls-rogue-tail-jacobi} gives the two
far fields with spatial shift $\omega_1$ and respective phase factors
$-1$ for $\dn$ and $-\i$ for $\cn$. At the center, $a_1=0$ gives
\[
 \left.\bigl(x_1^+(0)+h_1(0)\bigr)\right|_{(x,t)=(0,0)}=0.
\]
Applying \eqref{nls-rogue-schur-entry} with $i=j=1$ and the
Weierstrass--Jacobi identities gives the following peak amplitudes.

\begin{figure}[!htbp]
  \centering
  \subfloat[$\dn$ background.]{%
    \includegraphics[width=0.32\textwidth]{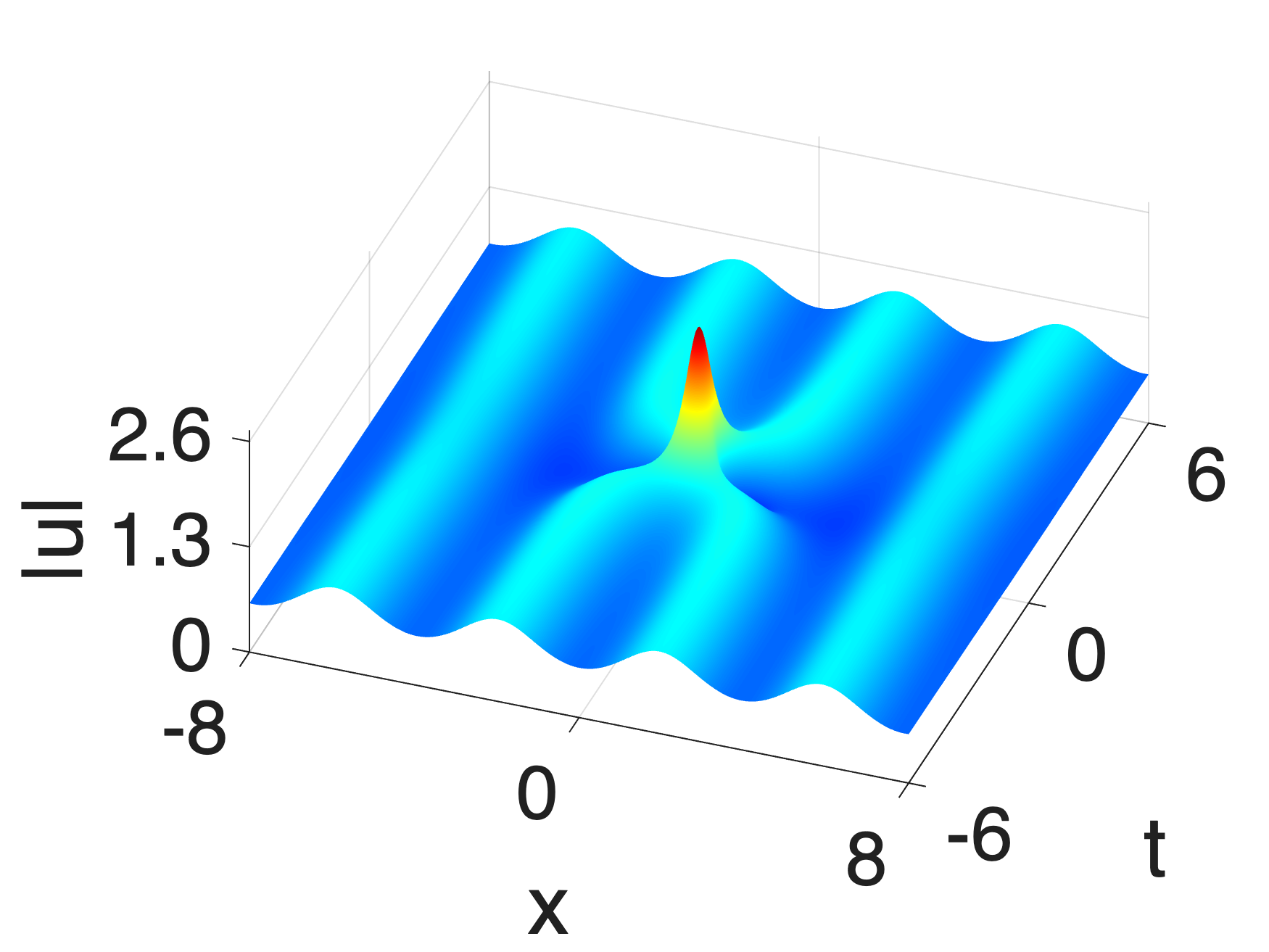}}
  \hfill
  \subfloat[$\cn$ background.]{%
    \includegraphics[width=0.32\textwidth]{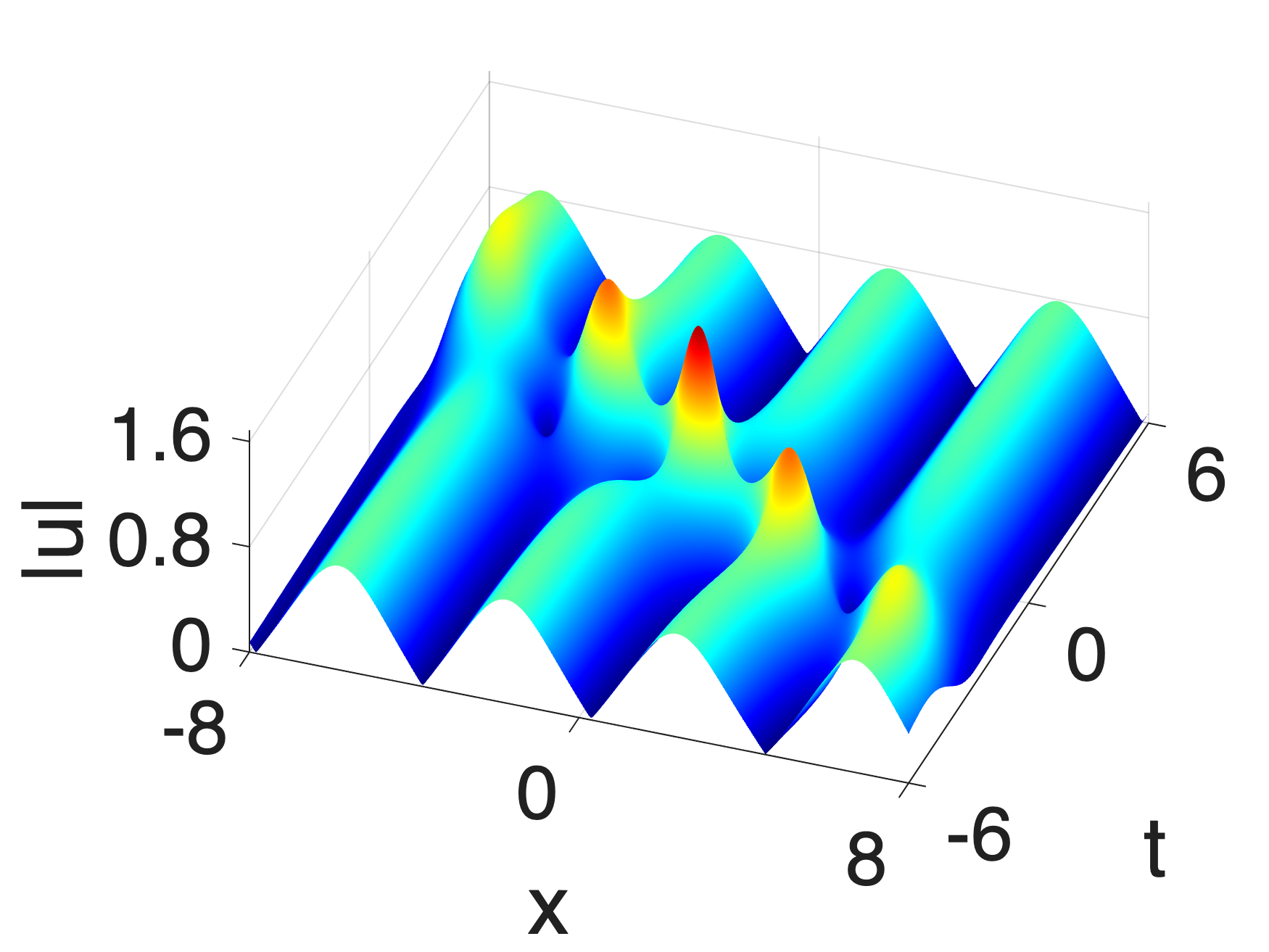}}
  \hfill
  \subfloat[Peregrine limit.]{%
    \includegraphics[width=0.32\textwidth]{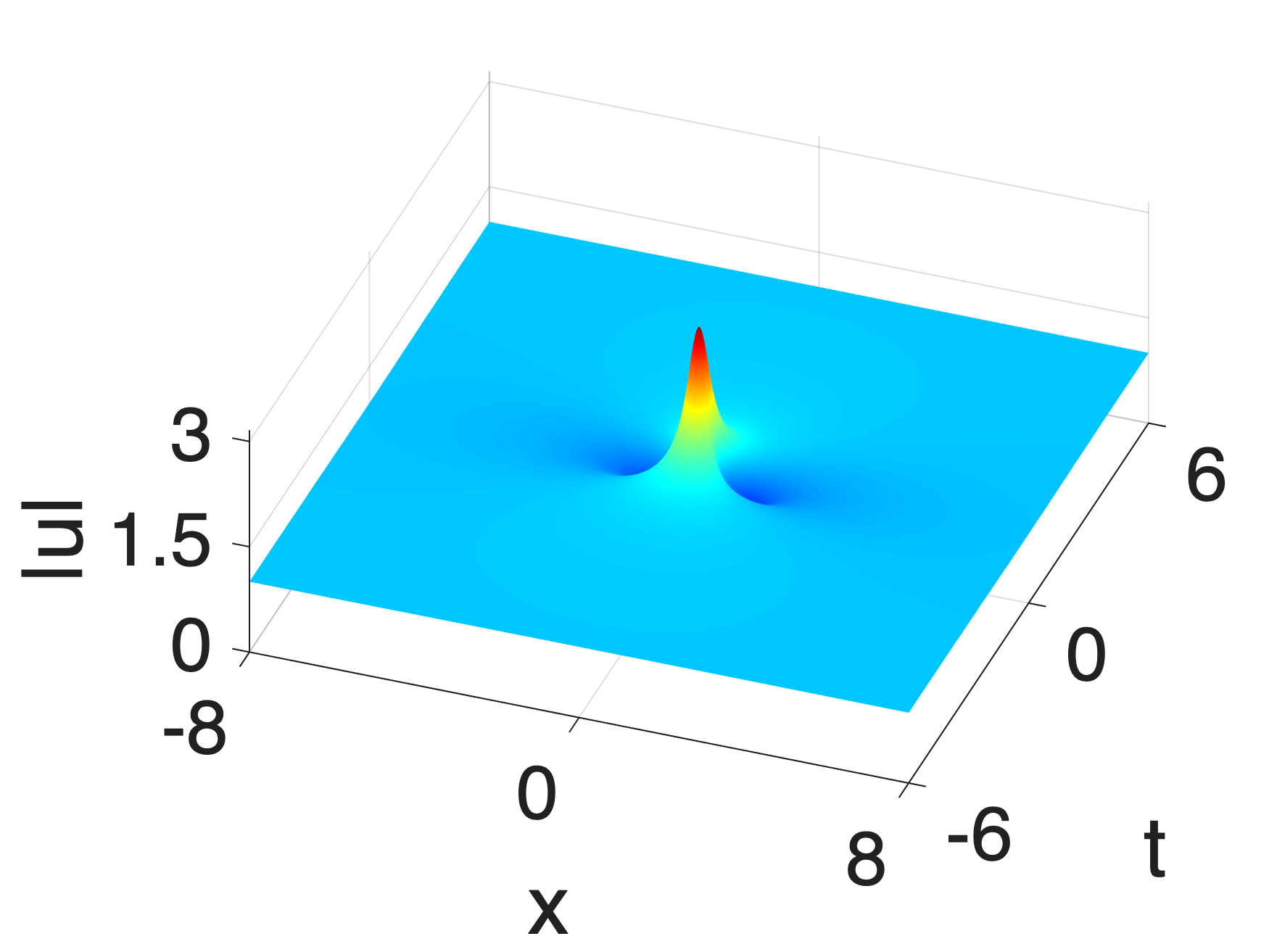}}
  \caption{The fundamental focusing NLS rogue-wave amplitude $|u|$
    with $N=1$, $\nu=1$, $a=c/2$, and $a_1=0$. (a) $m=0.64$, $c=\omega_1$.
    (b) $m=0.64$, $c=\omega_1+\i\omega_2$. (c) The $m\to0$ limit of (a).}
  \label{fig:nls-rogue-fundamental}
\end{figure}

\begin{itemize}
\item
For $c=\omega_1$, the solution has a $\dn$ background.
At the origin,
\[
 \dn(\nu\omega_1\mid m)=\sqrt{1-m},
 \quad
 \widetilde m_{11}^{(0)}(0,0)=\nu^2(1-m).
\]
Direct substitution gives
\[
 \begin{aligned}
 u(0,0)
 &=
 \nu\sqrt{1-m}
 \left[
 -1+
 \frac{2\bigl((1-m)+\sqrt{1-m}\bigr)}{1-m}
 \right]\\
 &=\nu(2+\sqrt{1-m}).
 \end{aligned}
\]
The Jacobi shift identities and the Cauchy--Schwarz
inequality also give
\[
 |u(x,t)|
 \leq
 \nu\dn(\nu x\mid m)+\nu(1+\sqrt{1-m})
 \leq\nu(2+\sqrt{1-m}).
\]
Hence the solution attains its global maximum amplitude
at the origin:
\[
 \max_{x,t\in\mathbb R}|u(x,t)|
 =
 |u(0,0)|
 =
 \nu(2+\sqrt{1-m}).
\]

\item
For $c=\omega_1+\i\omega_2$, the solution has a
$\cn$ background. 
At the origin,
\[
 \cn(\nu\omega_1\mid m)=0,
 \quad
 \left.
 \partial_x\cn\bigl(\nu(x+\omega_1)\mid m\bigr)
 \right|_{x=0}
 =-\nu\sqrt{1-m},
\]
and
\[
 \widetilde m_{11}^{(0)}(0,0)=\nu^2(1-m).
\]
Only the derivative term in the field expression
remains, giving
\[
 \begin{aligned}
 u(0,0)
 &=
 -\i\nu\sqrt m\,
 \frac{
 2(-\i\nu\sqrt{1-m})(-\nu\sqrt{1-m})
 }{\nu^2(1-m)}\\
 &=2\nu\sqrt m.
 \end{aligned}
\]
The Jacobi shift identities and the Cauchy--Schwarz
inequality yield
\[
 |u(x,t)|
 \leq
 \nu\sqrt m\bigl(1+|\cn(\nu x\mid m)|\bigr)
 \leq2\nu\sqrt m.
\]
Thus the solution attains its global maximum amplitude
at the origin:
\[
 \max_{x,t\in\mathbb R}|u(x,t)|
 =
 |u(0,0)|
 =
 2\nu\sqrt m.
\]
\end{itemize}
The maximum amplitude calculations agree with the results in \cite{ChenPelinovsky2018}.
Figure~\ref{fig:nls-rogue-fundamental} shows the two elliptic rogue waves
alongside the Peregrine limit of the $\dn$ solution.

\subsection{Higher-order examples and far-field behavior}
\label{subsec:nls-rogue-higher}

For $N=2$, the row and column orders are $1,3$.
Theorem~\ref{thm:nls-rogue-schur} gives
\begin{equation}
 \tau_n
 =
 \sigma(\xi_n)\bigl[m^{(n)}(a,\bar a)\bigr]^2
 \left(
 \widetilde m_{11}^{(n)}\widetilde m_{33}^{(n)}
 -
 \widetilde m_{13}^{(n)}\widetilde m_{31}^{(n)}
 \right),
 \quad n=0,1.
 \label{nls-rogue-second-order}
\end{equation}
The solution $u(x,t)$ is given by \eqref{nls-tau-quotient}.

For $N=3$, the row and column orders are $1,3,5$, so
\[
 \tau_n
 =
 \sigma(\xi_n)\bigl[m^{(n)}(a,\bar a)\bigr]^3
 \det\begin{pmatrix}
 \widetilde m_{11}^{(n)}&
 \widetilde m_{13}^{(n)}&
 \widetilde m_{15}^{(n)}\\
 \widetilde m_{31}^{(n)}&
 \widetilde m_{33}^{(n)}&
 \widetilde m_{35}^{(n)}\\
 \widetilde m_{51}^{(n)}&
 \widetilde m_{53}^{(n)}&
 \widetilde m_{55}^{(n)}
 \end{pmatrix},
 \quad n=0,1.
\]

\begin{figure}[!htbp]
  \centering
  \subfloat[$N=2$, $\dn$ background.]{%
    \includegraphics[width=0.48\textwidth]{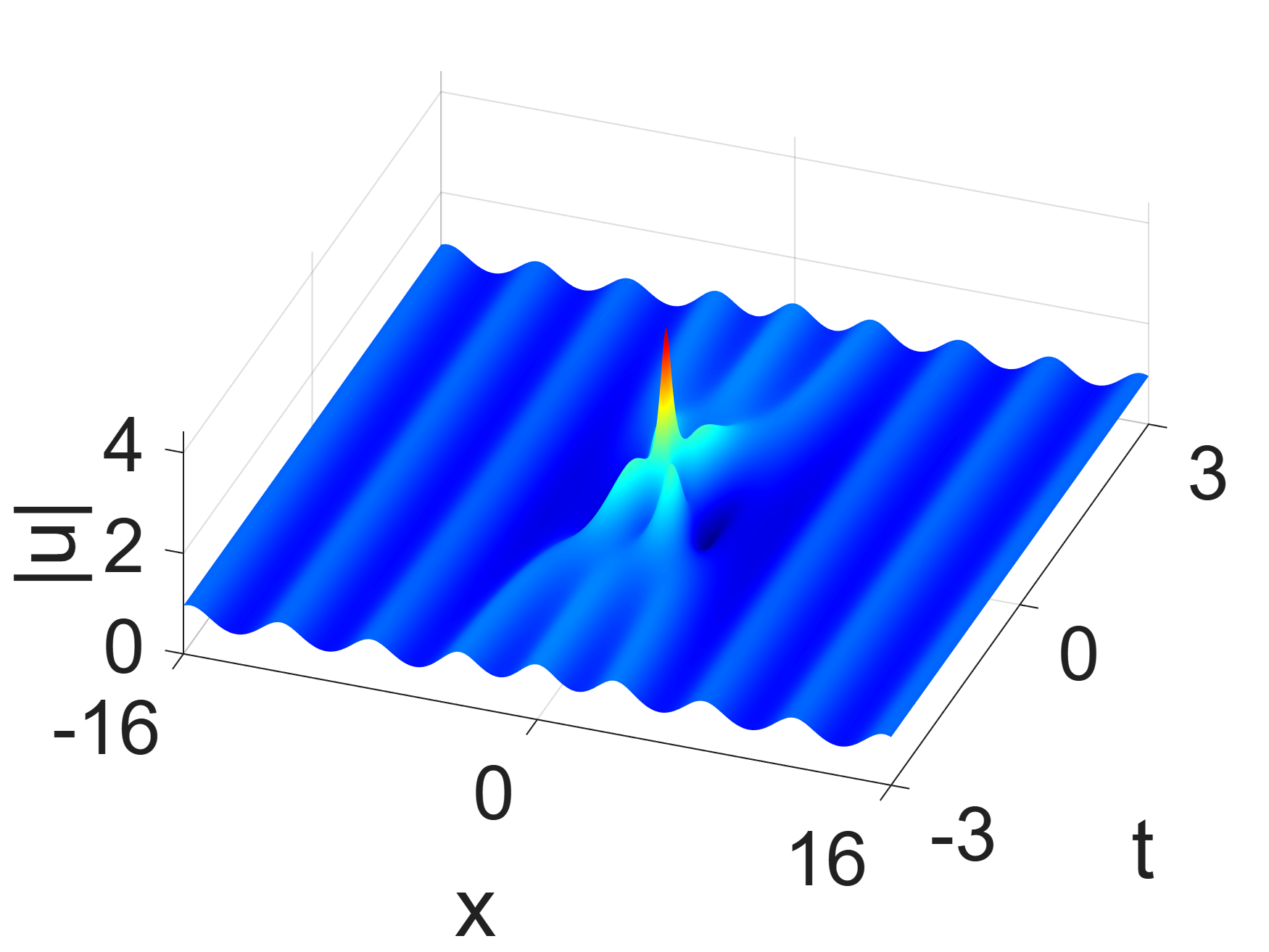}}
  \hfill
  \subfloat[$N=2$, $\cn$ background.]{%
    \includegraphics[width=0.48\textwidth]{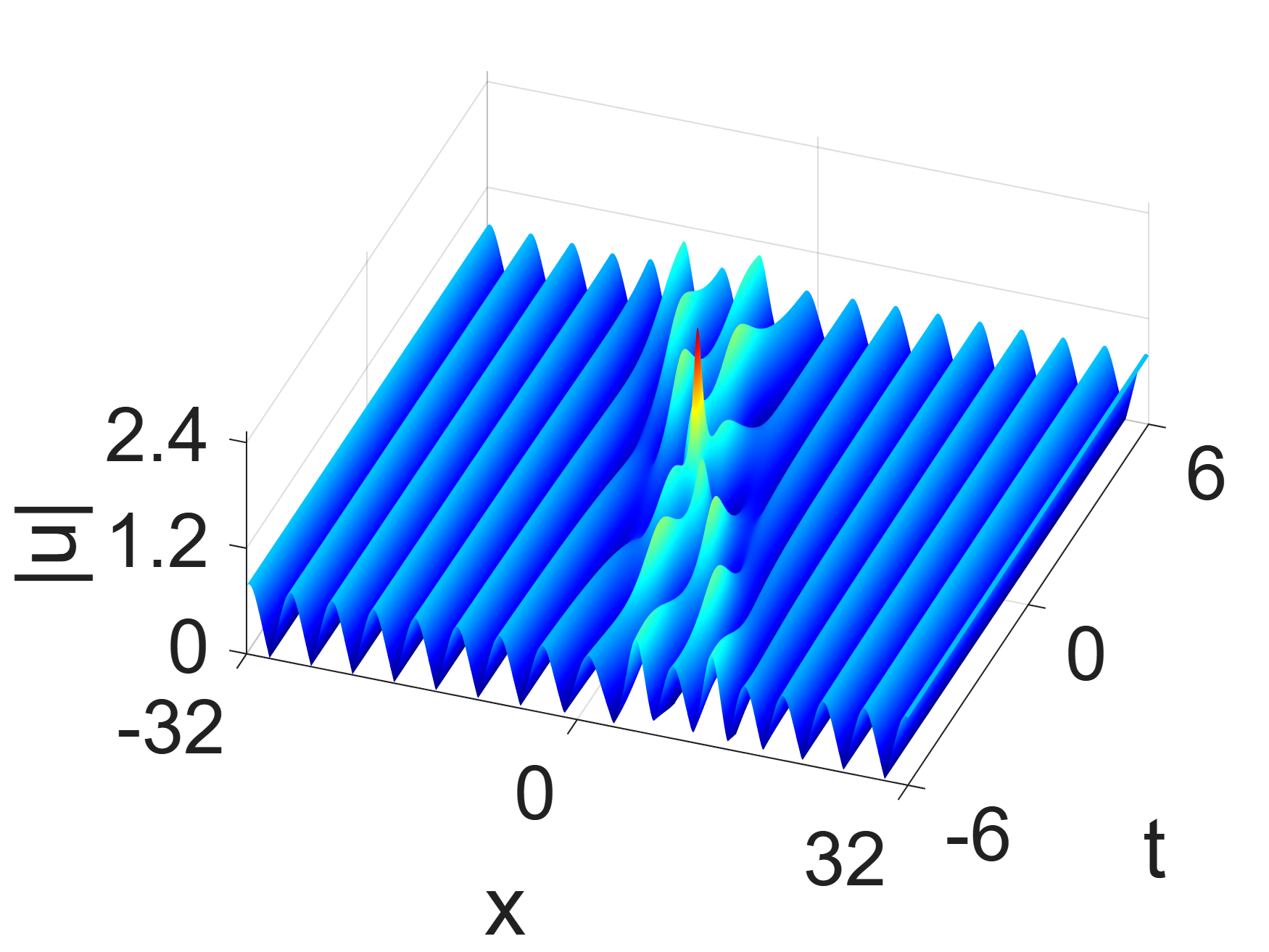}}\\
  \subfloat[$N=3$, $\dn$ background.]{%
    \includegraphics[width=0.48\textwidth]{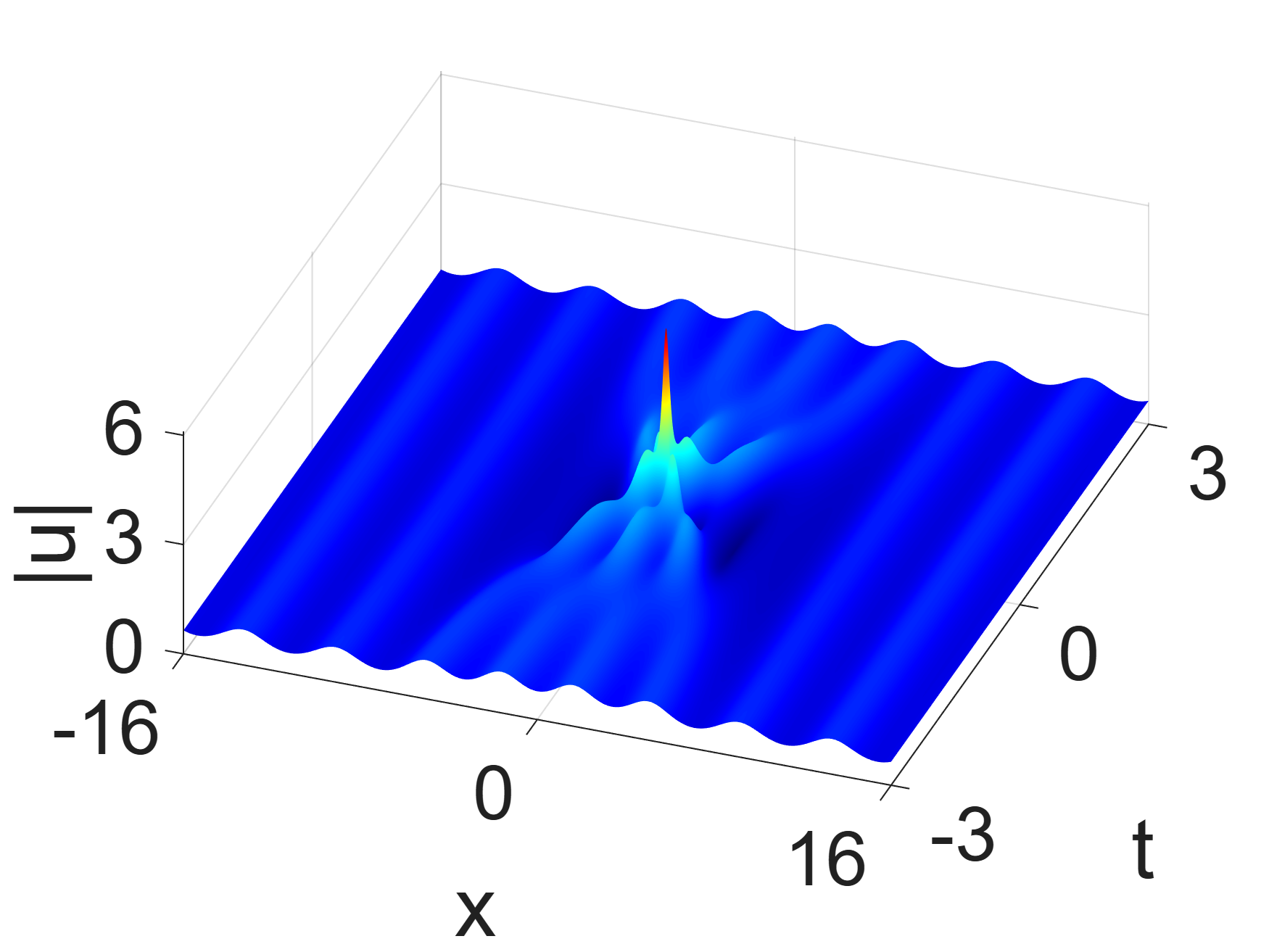}}
  \hfill
  \subfloat[$N=3$, $\cn$ background.]{%
    \includegraphics[width=0.48\textwidth]{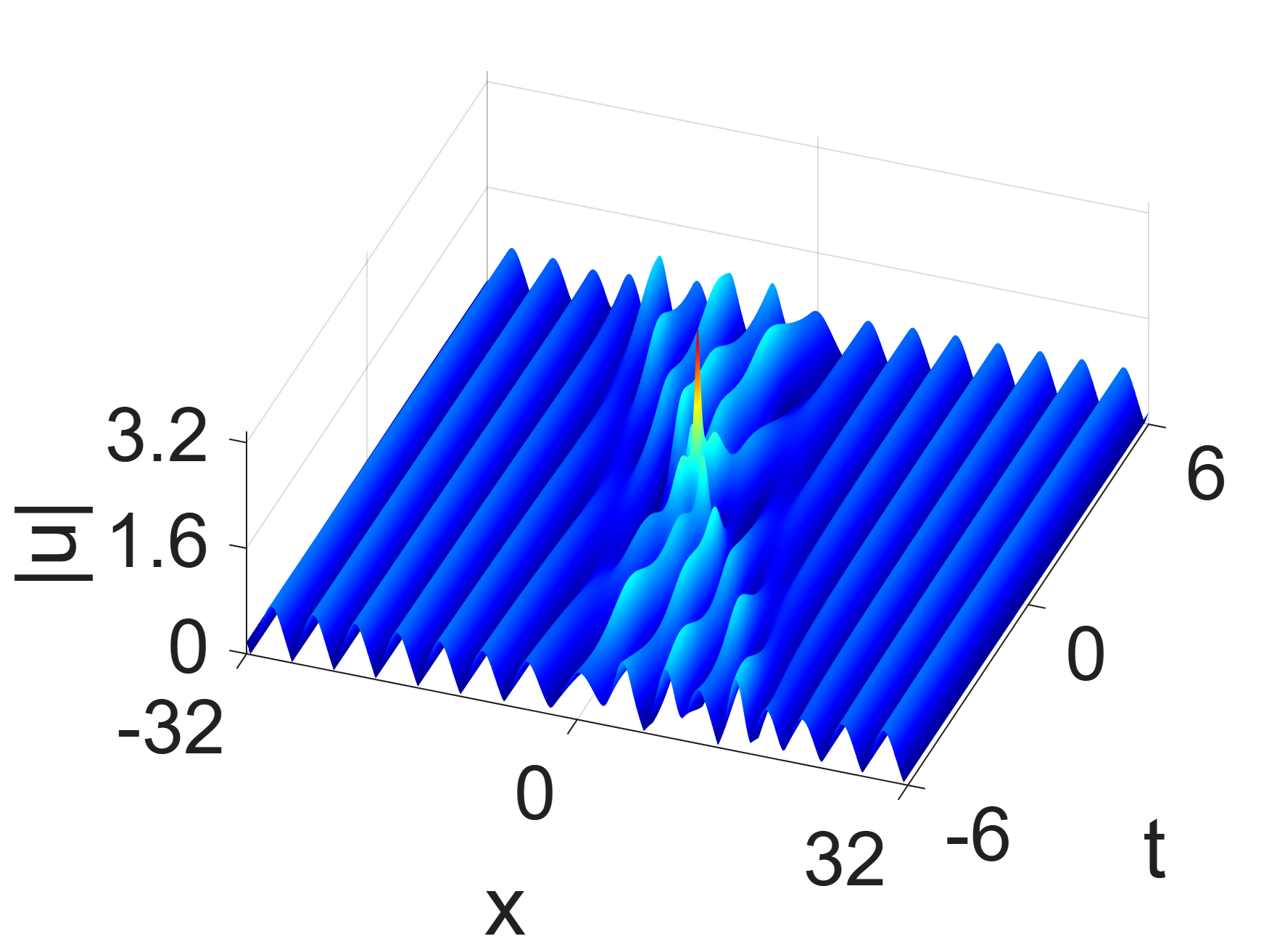}}
  \caption{The second- and third-order focusing NLS rogue-wave amplitudes
    $|u|$ with $\nu=1$, $m=0.64$, $a=c/2$, and all phase parameters
    $a_k=0$. In (a) and (c), $c=\omega_1$. In (b) and (d), $c=\omega_1+\i\omega_2$.}
  \label{fig:nls-rogue-higher}
\end{figure}

\begin{figure}[!htbp]
  \centering
  \subfloat[$N=2$, $\dn$ background.]{%
    \includegraphics[width=0.48\textwidth]{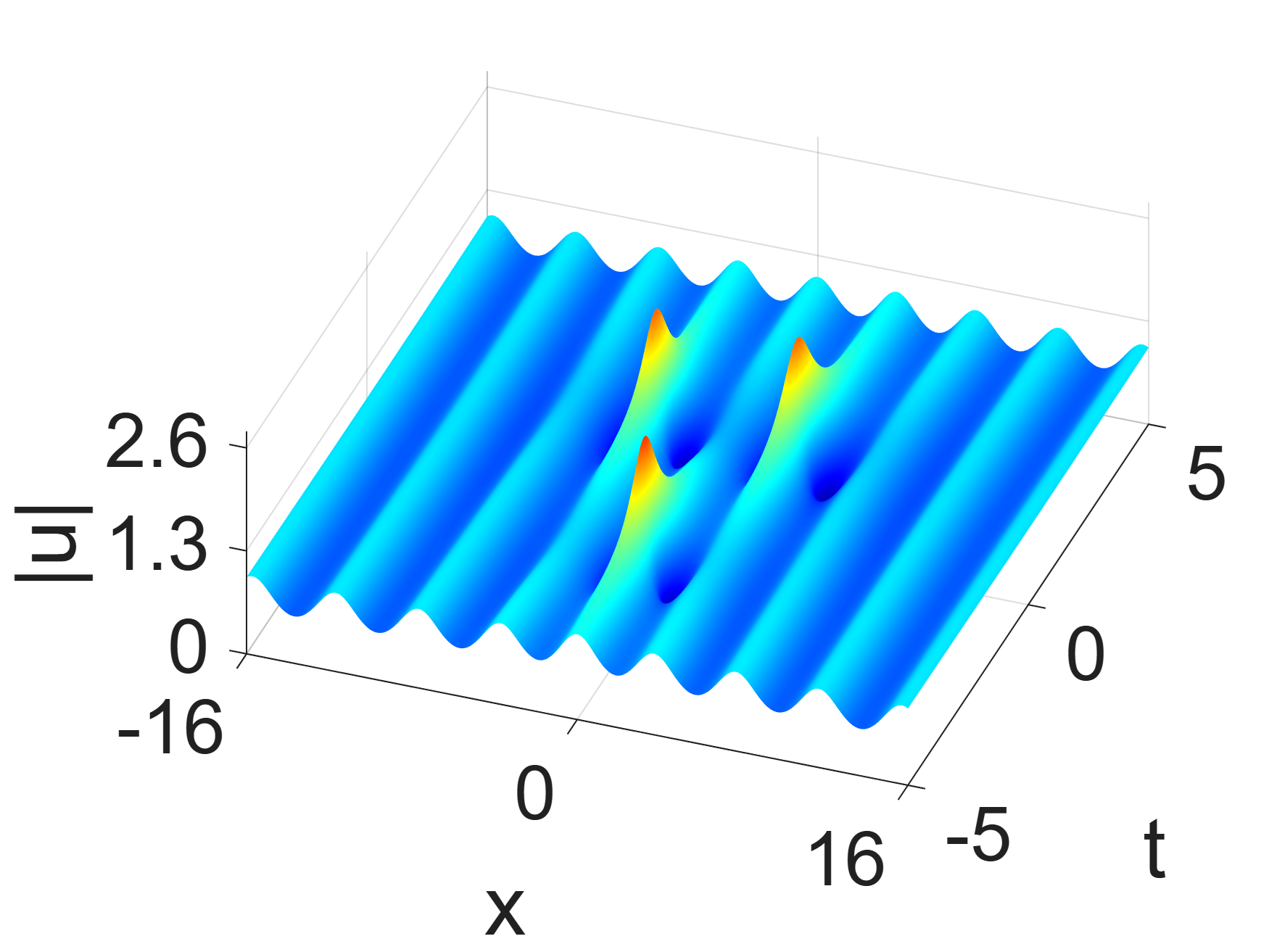}}
  \hfill
  \subfloat[$N=2$, $\cn$ background.]{%
    \includegraphics[width=0.48\textwidth]{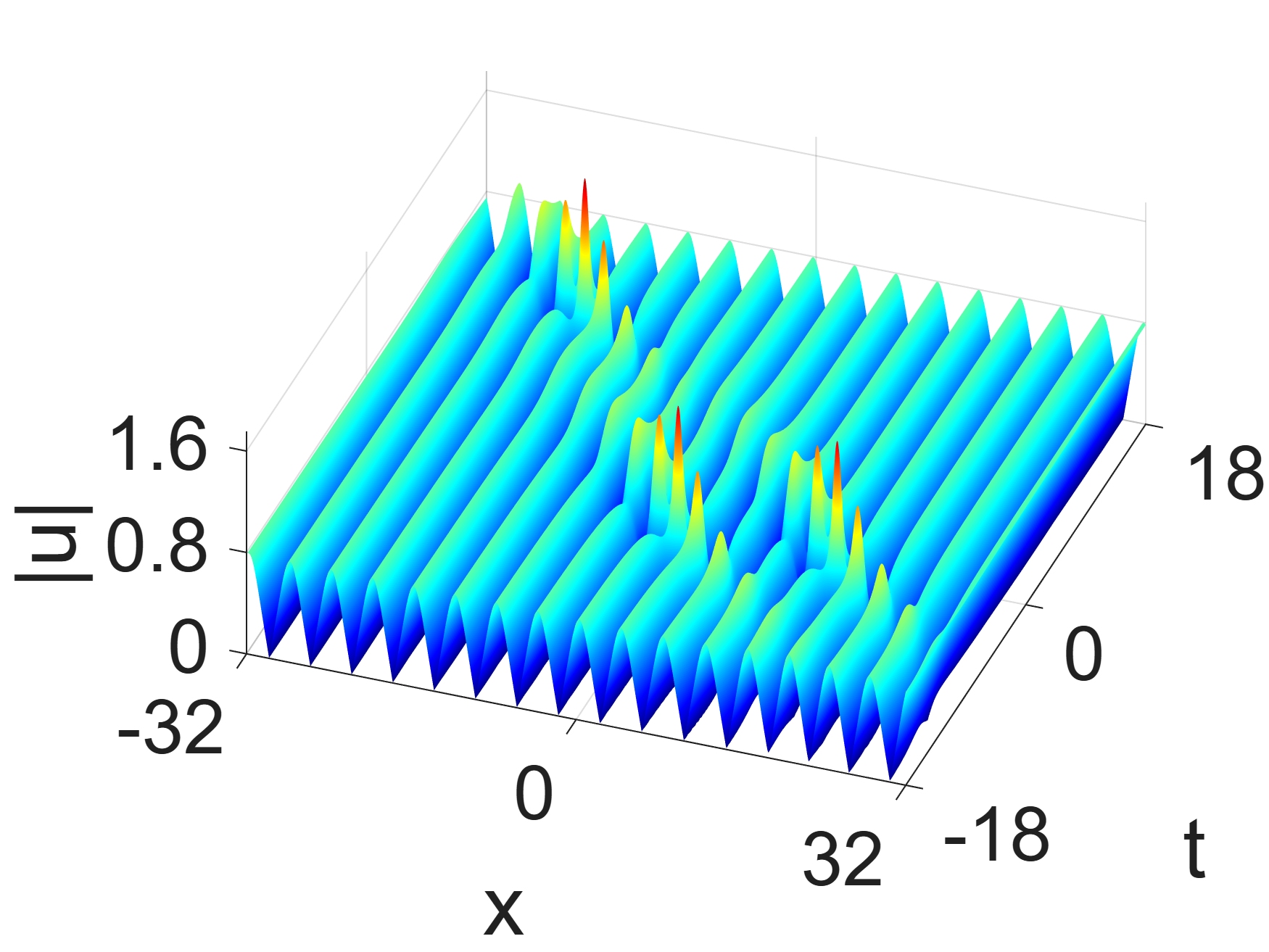}}\\
  \subfloat[$N=3$, $\dn$ background.]{%
    \includegraphics[width=0.48\textwidth]{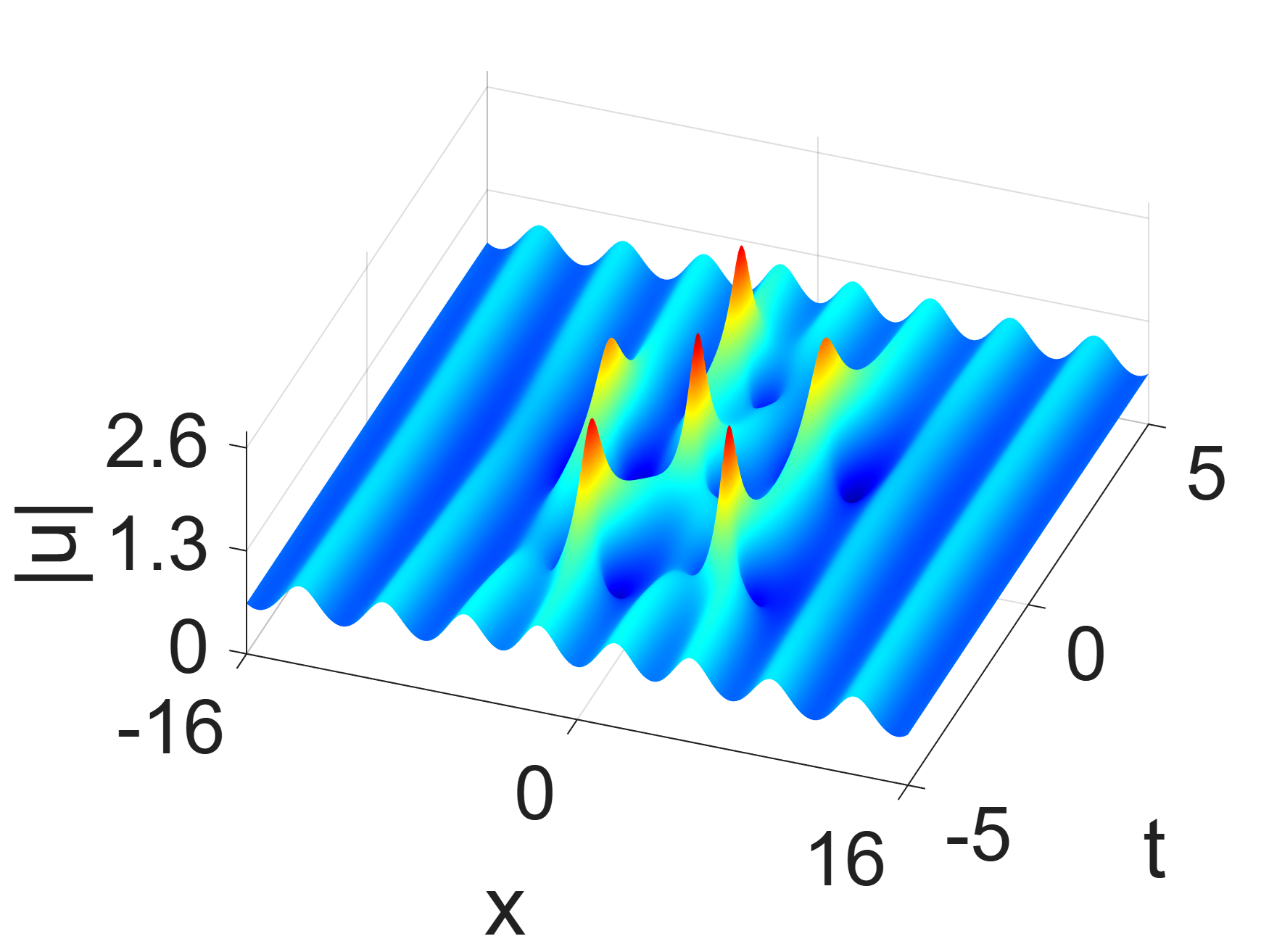}}
  \hfill
  \subfloat[$N=3$, $\cn$ background.]{%
    \includegraphics[width=0.48\textwidth]{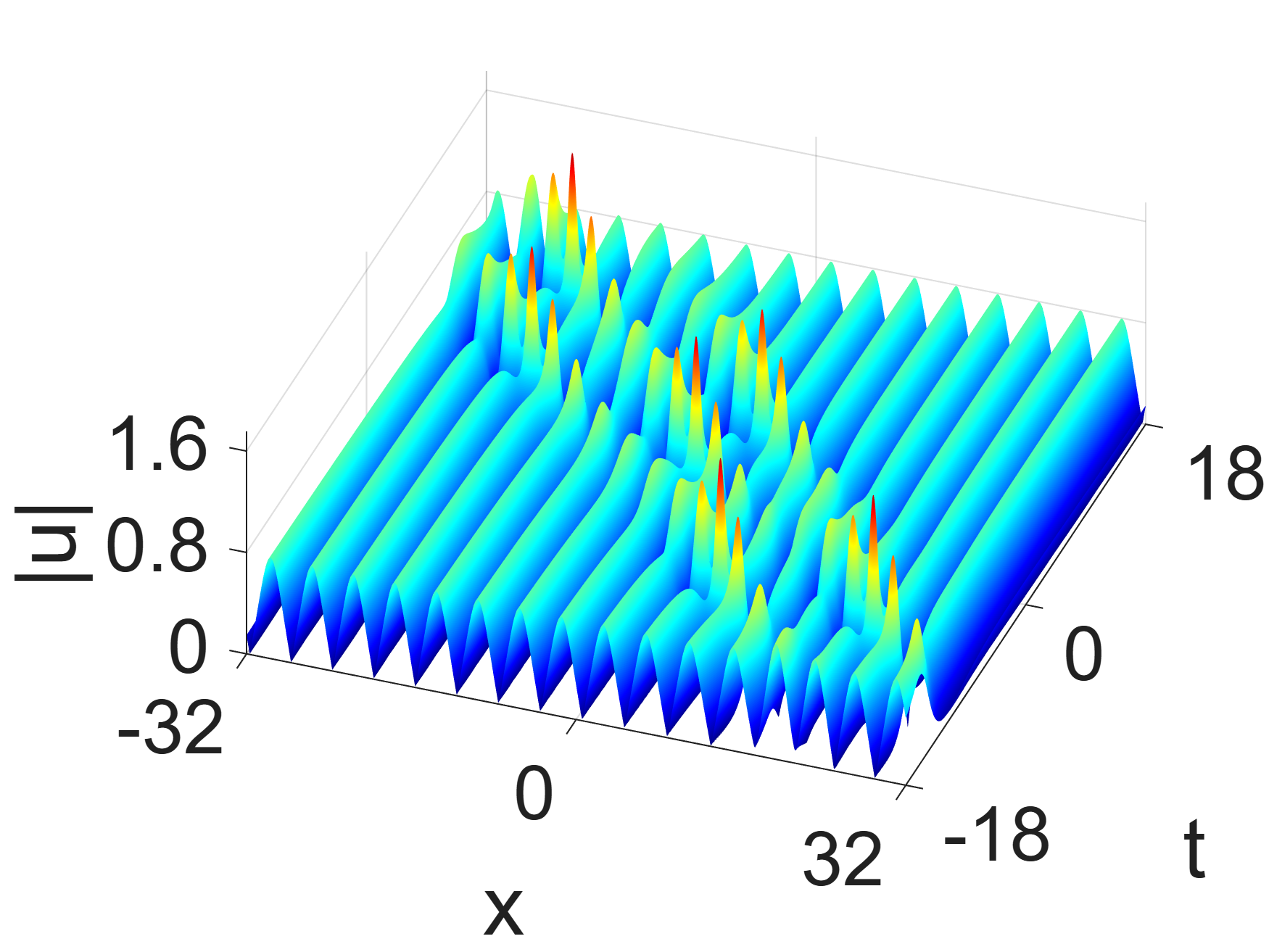}}
  \caption{Separated peaks of the focusing NLS rogue-wave amplitude $|u|$ with
    $\nu=1$, $m=0.64$, and $a=c/2$. Panels (a,b) have $a_3=36\i$ and panels
    (c,d) have $a_5=500$, with all other $a_k=0$ in each case.
    Here $c=\omega_1$ on the $\dn$ background and $c=\omega_1+\i\omega_2$ on the $\cn$ background.}
  \label{fig:nls-rogue-separated}
\end{figure}

Figure~\ref{fig:nls-rogue-higher} shows the centered second- and third-order
rogue waves on the $\dn$ and $\cn$ backgrounds.
In Figure~\ref{fig:nls-rogue-separated}, a nonzero $a_3$ separates the
second-order wave into three dominant peaks on each background, and a
nonzero $a_5$ gives six dominant peaks in the third-order wave, one near
the origin and five around it.

\FloatBarrier
\begin{proposition}[Far-field behavior]
\label{prop:nls-rogue-tail}
For the data of Theorem~\ref{thm:nls-rogue}, fix $N\geq1$
and the phase parameters. At \(|x|+|t|\longrightarrow\infty\), we have
\begin{equation}
 \begin{aligned}
 u(x,t)
 ={}&
 \frac{\rho}{\sigma(c)}
 e^{-\zeta(c)x+3\i\wp(c)t}
 \left[\frac{\Phi_c(-\bar a)}{\Phi_c(a)}\right]^N
 \frac{\sigma(\xi_1+N\omega_1)}
      {\sigma(\xi_0+N\omega_1)}+
 O\!\left((|x|+|t|)^{-1}\right),
 \end{aligned}
 \label{nls-rogue-tail}
\end{equation}
uniformly in all space--time directions.
\end{proposition}

\begin{proof}
Equation~\eqref{nls-rogue-schur-entry} can be rewritten as
\[
 \widetilde m_{ij}^{(n)}
 =
 \sum_{r=0}^{i}\sum_{s=0}^{j}
 \binom{r+s}{r}
 p_{r+s}(\widetilde{\bm h}(n))
 p_{i-r}(\widetilde{\bm x}^{+}(n))
 p_{j-s}(\widetilde{\bm x}^{-}(n)),
 \quad 0\leq i,j\leq 2N-1,
\]
where
\begin{align*}
\tilde{\bm x}^{\pm}(n)
&=\left(
x_1^{\pm}(n)+\frac{\zeta(\omega_1)x}{\omega_1},
x_2^{\pm}(n),x_3^{\pm}(n),\ldots
\right),\\
\tilde{\bm h}(n)
&=\left(
h_1(n)-\frac{\zeta(\omega_1)x}{\omega_1},
h_2(n),h_3(n),\ldots
\right).
\end{align*}
With these shifted arguments, two
applications of Cauchy--Binet give
\[
\begin{aligned}
\frac{\tau_n}{\sigma(\xi_n)[m^{(n)}(a,\bar a)]^N}
={}&\sum_{\substack{0\le r_1<\cdots<r_N\le 2N-1\\
                     0\le s_1<\cdots<s_N\le 2N-1}}
 \det_{i,j}\!\left(
 \binom{r_i+s_j}{r_i}p_{r_i+s_j}(\tilde{\bm h}(n))
 \right)\\
&{}\times
 \underbrace{\det_{i,j}\bigl(
 p_{2i-1-r_j}(\tilde{\bm x}^{+}(n))
 \bigr)}_{\deg_{x,t}\le N^2-\sum_j r_j}
 \underbrace{\det_{i,j}\bigl(
 p_{2i-1-s_j}(\tilde{\bm x}^{-}(n))
 \bigr)}_{\deg_{x,t}\le N^2-\sum_j s_j}.
\end{aligned}
\]
Here $1\le i,j\le N$, and negative indices in $p_k$ and $1/k!$ give zero.
Since the outer components are affine in $x,t$, only $[\tilde x_1^\pm(n)]^k/k!$
can contribute degree $k$ to $p_k$. Summing the subscripts in each
determinant term gives the indicated bounds. As $r_j,s_j\ge j-1$, only
$r_j=s_j=j-1$ can attain degree $N(N+1)$, through
$[\tilde x_1^+(n)\tilde x_1^-(n)]^{N(N+1)/2}$. Each outer minor contributes the coefficient
\[
 \det_{i,j}\!\left(\frac{1}{(2i-j)!}\right)
 =\prod_{i=1}^N\frac{2^{i-1}(i-1)!}{(2i-1)!}.
\]
Indeed, after multiplying row $i$ by $(2i-1)!$, column reduction of the
monic polynomials in $2i-1$ gives the lower triangular entries
$\prod_{k=1}^{j-1}2(i-k)$.

On the block $0,\ldots,N-1$ the Schur convolution matrices are unit
triangular. Thus $\sigma(\xi_n)[m^{(n)}(a,\bar a)]^N$ times the
consecutive middle minor equals
\[
 \sigma(\xi_n)\det_{0\le i,j<N}(m_{ij}^{(n)})
 =\frac{e^{N\theta(a,\bar a)}\sigma(\xi_n+N\omega_1)}
        {\sigma(\omega_1)^{N^2}}
  \left[\frac{\Phi_c(-\bar a)}{\Phi_c(a)}\right]^{nN},
\]
by the confluent limit of \eqref{cauchy} after extracting the separate
factors in \eqref{nls-rogue-kernel}. The shifted first components $\tilde x_1^\pm(n)$ have conjugate
linear parts by \eqref{nls-rogue-plus}--\eqref{nls-rogue-minus}. Hence
\[
\begin{aligned}
&\frac{\sigma(\omega_1)^{N^2}e^{-N\theta(a,\bar a)-n\zeta(c)x}\tau_n}
      {\sigma(\xi_0+N\omega_1)}\\
&\quad=\left[\prod_{i=1}^N\frac{2^{i-1}(i-1)!}{(2i-1)!}\right]^2
 e^{-n\zeta(c)x}\left[\frac{\Phi_c(-\bar a)}{\Phi_c(a)}\right]^{nN}
 \frac{\sigma(\xi_n+N\omega_1)}{\sigma(\xi_0+N\omega_1)}\\
&\quad{}\times
 \left|\left(\wp(a)+\frac{\zeta(\omega_1)}{\omega_1}\right)x
          -\i\wp'(a)t\right|^{N(N+1)}
 +O\!\left((|x|+|t|)^{N(N+1)-1}\right).
\end{aligned}
\]
The remainder contains the lower powers for the consecutive indices and
all other index choices. To see uniformity, absorb $\Phi_{\xi_n}(\omega_1)$
into each row of the middle minor. Its entries are then Taylor coefficients
of $e^{-\zeta(\omega_1)x(\lambda+\mu)/\omega_1}
\Phi_{\xi_n}(\omega_1+\lambda+\mu)$. At each lattice pole in $\xi_n$ the
residue factors in $\lambda,\mu$, so the residue matrix has rank at most one.
Each minor has at most a simple pole, canceled by $\sigma(\xi_n)$.
The denominator $\sigma(\xi_0+N\omega_1)$ never vanishes on $\R$, and
\eqref{quasi} gives the multiplier $e^{2n[\zeta(\omega_1)c-\omega_1\zeta(c)]}=\pm1$
under $x\mapsto x+2\omega_1$. Each normalized coefficient is therefore
a bounded function of $x$ alone.

Integrating \eqref{wp-shift-jacobi} and pairing the values of $\dn^2$
a distance $K(m)$ apart, whose product is $1-m$, gives
\[
 \nu^2\sqrt{1-m}
 <e_1+\frac{\zeta(\omega_1)}{\omega_1}
 =\frac{\nu^2}{2\omega_1}\int_0^{2\omega_1}\dn^2(\nu x\mid m)\,dx
 <\nu^2 .
\]
Both bounds are strict since $\dn^2$ is nonconstant and at most one.
As $2a\equiv c$, half-period addition and the Weierstrass equation give
the absolute real Jacobian of the linear form above as
\[
 \left|\Re\!\left[\left(\wp(a)+\frac{\zeta(\omega_1)}{\omega_1}\right)
                    \overline{\wp'(a)}\right]\right|
 =\begin{cases}
 |\wp'(a)|\bigl(e_1+\zeta(\omega_1)/\omega_1\pm\nu^2\sqrt{1-m}\bigr),
     &c=\omega_1,\\
 2\nu^3\sqrt m(1-m)\bigl(-e_2-\zeta(\omega_1)/\omega_1\bigr),
     &c=\omega_1+\i\omega_2 .
 \end{cases}
\]
Both values are positive by the integral bounds, $e_1-e_2=\nu^2$ and
$\wp'(a)\ne0$. The modulus of the linear form is therefore at least a positive
multiple of $|x|+|t|$. The leading elliptic
coefficient for $n=0$ is one, so division in \eqref{nls-tau-quotient}
gives \eqref{nls-rogue-tail} with the stated uniform error.
\end{proof}

For $a=c/2$ we have $-\bar a=a-\omega_1$ and $a+c=2c-a$, so \eqref{quasi} gives
$e^{\omega_1\zeta(c)}\tfrac{\Phi_c(-\bar a)}{\Phi_c(a)}
=-e^{c\zeta(\omega_1)-\omega_1\zeta(c)}$.
Evaluating the seeds \eqref{seed-dn}--\eqref{seed-cn} at $x+N\omega_1$
in \eqref{nls-rogue-tail} yields
\begin{equation}
\begin{aligned}
 u(x,t)&=
 (-1)^N\nu\,\dn\!\bigl(\nu(x+N\omega_1)\mid m\bigr)
            e^{\i\nu^2(2-m)t}+O\!\left((|x|+|t|)^{-1}\right),&& c=\omega_1,\\
  u(x,t)&=(-\i)^N\nu\sqrt m\,\cn\!\bigl(\nu(x+N\omega_1)\mid m\bigr)
            e^{\i\nu^2(2m-1)t}+O\!\left((|x|+|t|)^{-1}\right),&& c=\omega_1+\i\omega_2.
\end{aligned}
\label{nls-rogue-tail-jacobi}
\end{equation}

\subsection{The Peregrine limit}
\label{subsec:nls-rogue-peregrine}

Take $N=1$, $c=\omega_1$, $a=c/2$ and $a_1=0$.
Let $m\to0$ with $\nu$ fixed. Then
\[
 \omega_1\longrightarrow\frac{\pi}{2\nu},
 \quad
 a\longrightarrow\frac{\pi}{4\nu},
 \quad
 3\wp(c)\longrightarrow2\nu^2.
\]
By \eqref{nls-shifted-trig-kernel}, the kernel satisfies
\[
 m^{(n)}(p,q)
 \longrightarrow
 \frac{\nu[-\tan(\nu p)\cot(\nu q)]^n}
      {\sin(\nu(p+q))}
 e^{-\nu[\cot(\nu p)+\cot(\nu q)]x
       -\i\nu^2[\cot^2(\nu p)-\cot^2(\nu q)]t}.
\]
The logarithmic derivatives at the evaluation points satisfy
\[
 \begin{aligned}
 (A_1\log m^{(n)})(a,\bar a)
 &\longrightarrow 2\nu^2x+4\i\nu^3t+2n\nu,\\
 (B_1\log m^{(n)})(a,\bar a)
 &\longrightarrow 2\nu^2x-4\i\nu^3t-2n\nu,\\
 (A_1B_1\log m^{(n)})(a,\bar a)
 &\longrightarrow \nu^2.
 \end{aligned}
\]
Hence, by the product rule, for $n=0,1$,
\[
 \begin{aligned}
 \lim_{m\to0}\widetilde m_{11}^{(n)}
 &=
 (2\nu^2x+4\i\nu^3t+2n\nu)
 (2\nu^2x-4\i\nu^3t-2n\nu)+\nu^2\\
 &=
 \nu^2\left(
 1+4\nu^2x^2+16\nu^4t^2-4n^2-16\i n\nu^2t
 \right).
 \end{aligned}
\]
For $N=1$, \eqref{nls-tau-quotient} and
Theorem~\ref{thm:nls-rogue-schur} give
\begin{equation}
 u(x,t)
 =
 \frac{\rho}{\sigma(c)}
 e^{-\zeta(c)x+3\i\wp(c)t}
 \frac{\Phi_c(-\bar a)}{\Phi_c(a)}
 \frac{\sigma(\xi_1+\omega_1)}{\sigma(\xi_0+\omega_1)}
 \frac{\widetilde m_{11}^{(1)}}{\widetilde m_{11}^{(0)}}.
 \label{nls-rogue-first-field}
\end{equation}
The prefactor in \eqref{nls-rogue-first-field} tends to
$-\nu e^{2\i\nu^2t}$. Therefore
\begin{equation}
 \lim_{m\to0}u(x,t)
 =
 -\nu e^{2\i\nu^2t}
 \left[
 1-\frac{4(1+4\i\nu^2t)}
          {1+4\nu^2x^2+16\nu^4t^2}
 \right].
 \label{nls-rogue-Peregrine}
\end{equation}
This is the centered Peregrine solution in
\eqref{Peregrine-limit}, with $(X,T)=(x,t)$ and an overall
phase factor $-1$. Its amplitude is shown in Figure~\ref{fig:nls-rogue-fundamental}(c).
Here the spectral derivatives are taken before $m\to0$.
Appendix~\ref{subsec:AB-Peregrine} obtains the same profile
by first taking the constant-background limit and then
coalescing the breather parameter.
\section{Concluding remarks}\label[section]{sec:conclusion}

We have constructed soliton solutions on elliptic backgrounds for
the Toda lattice, sine-Gordon equation, and focusing and defocusing
NLS equations within a common KP--Toda framework. Building on the
elliptic discrete KP and modified KP results of
\cite{shi2026elliptic}, we have introduced auxiliary continuous
flows through a second Miwa expansion and derived the mixed
KP--Toda hierarchy together with its Gram determinant
tau functions. A dimension reduction yields the one-dimensional
Toda lattice, while a two-periodic reduction with independent
continuous flows gives the sine-Gordon equation. Suitable
dimension and complex conjugate reductions yield focusing NLS
solutions on the $\dn$ and $\cn$ backgrounds and defocusing NLS
solutions on the $\sn$ background.

The present paper uses these three equations as representative
examples to demonstrate a systematic method for constructing
soliton solutions on elliptic backgrounds by the KP-Toda hierarchy reductions.
We have obtained explicit seed and one-soliton formulas, the
two-soliton Toda solution and the sine-Gordon breather from a
conjugate spectral pair. Sufficient spectral conditions establish
reality and regularity at arbitrary finite $N$, including mixed
real and conjugate-pair spectral values in the sine-Gordon equation.
The trigonometric and hyperbolic limits connect the NLS determinants
with plane-wave breathers, bright solitons, multiple-pole and dark solitons. In
particular, the fixed-origin and translated plateau limits of the
$\sn$ family distinguish a black-soliton seed from a uniform
background. 

A first direction is to apply elliptic hierarchy reductions to
other physically important equations in nonlinear optics,
plasma dynamics, resonant wave interactions, and relativistic field
theory. For the derivative generalized NLS equations, Chen and
Feng~\cite{ChenFeng2021DNLS} derived bright and dark solitons from
a common KP bilinear structure; Bo Yang, Junchao Chen,
and Jianke Yang~\cite{YangChenYang2020DNLSRogue} derived general
rogue waves on plane-wave backgrounds.
For the Sasa--Satsuma
equation, the bright and dark soliton constructions of Shi, Liu,
and Feng~\cite{ShiLiuFeng2025Hirota} suggest studying how higher-order
dispersion and derivative nonlinearities affect localized
excitations and their collisions on elliptic carriers. The
KP--Toda construction of dark solitons, breathers, and rogue waves
for the Fokas--Lenells equation by Zhang, Ma, and
Feng~\cite{ZhangMaFeng2024FL} motivates seeking elliptic-background
solitons and breathers through the corresponding reduction of
mixed continuous flows. For the Yajima--Oikawa system, the general
mixed soliton formulas of Chen et al.~\cite{ChenEtAl2015YO} and
the recent nondegenerate multihump bright solitons of Huang et
al.~\cite{HuangEtAl2025YO}, both obtained by KP reductions for
multicomponent systems, provide starting points for constructing
compatible elliptic backgrounds of the long-wave and short-wave
fields and studying localized excitations sustained by their
resonant coupling. Finally, the bright, dark, and breather
solutions of the massive Thirring model obtained by Chen and
Feng~\cite{ChenFeng2023MT} from the KP--Toda hierarchy suggest
extending its two-field reduction to elliptic backgrounds and
examining the phase relations and scattering of the resulting
localized waves. A common objective for these models is to derive
the appropriate elliptic tau functions and reduction constraints,
establish sufficient regularity conditions, and recover the known
soliton families in suitable background limits.

A second direction is to extend the scalar reductions developed
here to multicomponent systems. For coupled NLS equations, the
constant-background theory includes the dark--dark solitons
of Ohta, Wang, and Yang~\cite{OhtaWangYang2011} and the vector
soliton families with bright, dark, or mixed components constructed
by Feng~\cite{Feng2014}. In the mixed case, the dark components
approach nonzero constant-amplitude carriers, while the bright
components decay to zero. Related constructions are available for the coupled
Sasa--Satsuma equation. Gilson, Hietarinta, Nimmo, and
Ohta~\cite{GilsonHietarintaNimmoOhta2003} obtained bilinearizations
and multisoliton formulas for a two-component generalization of
the Sasa--Satsuma equation by reduction of the three-component KP
hierarchy. For the coupled Sasa--Satsuma equation with nonzero
backgrounds, Guangxiong Zhang, Shi, Wu, and
Feng~\cite{ZhangShiWuFeng2025CSS} constructed dark solitons,
breathers, and their mixtures through KP--Toda reduction, while
Zhang, Chen, Feng, and Wu~\cite{ZhangChenFengWu2025CSSRogue}
derived general rogue waves and mixed rogue-wave and W-shaped
soliton solutions. Under mixed boundary conditions, Shi, Chen,
Zhang, Wu, and Feng~\cite{ShiChenZhangWuFeng2026CSSMixed}
obtained bright--dark solitons by reducing the four-component
Hirota system. These constructions suggest seeking elliptic tau
functions for coupled NLS and Sasa--Satsuma systems, with reduction
conditions that determine compatible background profiles and
spectral data for the different components. Recent Darboux
constructions for the Manakov system already exhibit localized
vector states on elliptic backgrounds~\cite{LiuEtAl2026ManakovElliptic}.
A further objective is to incorporate such states into a common
determinant formulation, with compatible complex conjugate
reductions and sufficient nonvanishing conditions for general
multisoliton data. For the coupled Sasa--Satsuma equation, this
would also open the study of vector dark solitons, breathers,
bright--dark states, and rogue-wave limits on elliptic carriers.
Such a formulation would allow the collision-induced changes
in component amplitudes and polarization to be studied together
with the phase displacements of the periodic backgrounds, and
would connect the resulting families with their constant-background
limits.


A third direction concerns $(2+1)$-dimensional systems. The
Davey--Stewartson equations offer a concrete setting in which to
test the additional spatial freedom of the hierarchy. On nonzero constant-amplitude backgrounds,
Biondini, Kireyev, and Maruno~\cite{BiondiniKireyevMaruno2022DS}
constructed dark line solitons and resonant web configurations of
the defocusing DS-II equation, while Ohta and
Yang~\cite{OhtaYang2012DSI} obtained line rogue waves and their
interactions for DS-I. The elliptic travelling waves classified by
Biondini and Kireyev~\cite{BiondiniKireyev2022DS} supply candidate
backgrounds for extending these constructions. Within the present
method, the central task is to retain two independent spatial flows
and obtain elliptic tau functions satisfying both the wave equation
and the accompanying mean-field constraint. This would provide a
route to line solitons, resonant interactions, and rogue-wave limits
on periodic carriers. Questions include how the orientation of a
line soliton relative to the background affects its interactions,
which spectral degenerations yield localization in both spatial
directions, and what restrictions ensure that the corresponding
tau quotients remain nonsingular.

\section*{Acknowledgments}
B.-F.~Feng expresses his sincere gratitude to Yasuhiro Ohta
and Kenichi Maruno for many years of fruitful collaboration
on integrable systems, particularly discrete integrable
systems. He also thanks Mark Ablowitz, Gino Biondini, Liming Ling, Mark Hoefer, Frank Nijhoff, Dmitry Pelinovsky, Jianke Yang, Guofu Yu and 
Da-jun Zhang
for valuable discussions
about soliton solutions on elliptic backgrounds.
B.-F. ~Feng gratefully acknowledges the support from the School of Mathematical and Statistical Sciences (SMSS) Research Collaboration Enhancement Program.

The authors acknowledge supplementary assistance from ChatGPT. The main ideas and proofs were developed and completed by the authors, while ChatGPT assisted with the detailed calculations, the development of code for generating the figures, and the polishing of the English in the manuscript.
\appendix

\section{Constant-background limits of the NLS solutions}
\label{sec:nls-limits}

We now take the limits of the full NLS tau quotients constructed
in Section~\ref{sec:nls}. The three elliptic seeds lead to three
classical families: the $\dn$ determinant gives plane-wave
breathers, the $\cn$ determinant gives bright solitons on zero
background, and a translated $\sn$ determinant gives dark
solitons on a nonzero constant background. In the focusing cases,
$N$ counts spectral pairs and the elliptic determinant has size
$2N$; in the defocusing case, $N$ counts individual spectral
points and the determinant has size $N$.


\subsection{The seeds and the limiting procedure}

The Jacobi degenerations of \eqref{seed-dn}--\eqref{seed-sn} give
\begin{center}
\renewcommand{\arraystretch}{1.35}
\begin{tabular}{@{}lll@{}}
\toprule
Seed & $m\to0$ & $m\to1$\\
\midrule
$u_{0,\dn}$ & $\nu e^{2\i \nu^2t}$ &
                  $\nu\sech(\nu x)e^{\i \nu^2t}$\\
$u_{0,\cn}$ & $0$ &
                  $\nu\sech(\nu x)e^{\i \nu^2t}$\\
$u_{0,\sn}$ & $0$ &
                  $\nu\tanh(\nu x)e^{-2\i \nu^2t}$\\
\bottomrule
\end{tabular}
\end{center}
Thus $m\to0$ is the constant-background limit for the focusing
families. For the defocusing family we use $m\to1$ together
with a spatial translation to a plateau of the $\sn$ seed.

As $m\to0$, the fixed-argument Weierstrass degenerations are
\begin{equation}
 \begin{aligned}
 \sigma(z)&\longrightarrow \nu^{-1}e^{\nu^2z^2/6}\sin(\nu z),\\
 \zeta(z)&\longrightarrow \frac{\nu^2z}{3}+\nu\cot(\nu z),\\
 \wp(z)&\longrightarrow-\frac{\nu^2}{3}+\nu^2\csc^2(\nu z),
 \quad \omega_1\longrightarrow\frac{\pi}{2\nu}.
 \end{aligned}
 \label{trig-degeneration}
\end{equation}
Let \( \eta_1=\zeta(\omega_1)\),
\(q=e^{-\pi\omega_2/\omega_1}\). As $m\to0$, with $\nu$ fixed,
\begin{equation}
\omega_1\longrightarrow\frac{\pi}{2\nu},
\quad
\omega_2\longrightarrow\infty,
\quad
q\longrightarrow0,
\end{equation}
and
\begin{equation}
\frac{\eta_1}{\omega_1}\longrightarrow\frac{\nu^2}{3},
\quad
\sigma(v)\longrightarrow
e^{\nu^2v^2/6}\frac{\sin(\nu v)}{\nu}.
\end{equation}
\begin{align}
    e^{-\zeta(i\omega_2)v}\Phi_{x+i\omega_2}(v)
=
\frac{e^{\frac{\eta_1}{2\omega_1}(2xv+v^2)}}{\sigma(v)}
\frac{\vartheta_4\!\left(\frac{\pi(x+v)}{2\omega_1},q\right)}
     {\vartheta_4\!\left(\frac{\pi x}{2\omega_1},q\right)} 
      \longrightarrow\frac{\nu e^{\nu^2xv/3}}{\sin(\nu v)}.
 \label{nls-shifted-trig-kernel}
\end{align}
This identity accounts for the moving contour in
\eqref{nls-kernel}. For the $\cn$ data, the spectral sums and
$c=\omega_1+\i\omega_2$ also move with the half-period; their
quasi-periodic factors are simplified before taking the limit.


\subsection{The \texorpdfstring{$\dn$}{dn} family: Kuznetsov--Ma and multibreather limits}
\label{subsec:dn-limits}


\subsubsection*{Kuznetsov--Ma breather}

Take the real subfamily of \eqref{focus-data}, with $c=\omega_1$,
$p=p_1$, $c_1>0$, and fixed $\theta=\nu p\in(0,\pi/4)$.
Then $(p_1,p_2)=(p,p+c)$ and $(q_1,q_2)=(p+c,p)$.
Define
\begin{equation}
 \begin{aligned}
 \beta&=\frac{\nu}{\sin2\theta}>\nu,\quad
 \chi=\nu\cot2\theta,\quad \Omega=4\beta\chi,\\
 C_0&=\frac{\nu}{\sin2\theta\cos2\theta},\quad
 x_c=\frac{\log(C_0/c_1)}{2\chi}.
 \end{aligned}
 \label{KM-data}
\end{equation}
Substituting \eqref{trig-degeneration} and
\eqref{nls-shifted-trig-kernel} into \eqref{nls-kernel} and expanding
 $\det M_n$ yields
\begin{equation}
 \begin{aligned}
 F_n^{\rm dn}:=\lim_{m\to0}\det M_n
   ={}&c_1^2+\frac{c_1\nu}{\cos2\theta}e^{-2\chi x}
       \bigl(\tan^{2n}\theta\,e^{-\i\Omega t}
             +\cot^{2n}\theta\,e^{\i\Omega t}\bigr)\\
      &+C_0^2e^{-4\chi x}.
 \end{aligned}
 \label{dn-one-limit-tau}
\end{equation}
Set $X=x-x_c$ and $T=t-\pi/\Omega$.
Dividing $F_0^{\rm dn}$ and $F_1^{\rm dn}$ by the common factor
$2c_1C_0e^{-2\chi x}$ gives 
\begin{equation}
 \begin{aligned}
 \mathfrak f_{\rm KM}
    &=\cosh(2\chi X)-\frac \nu\beta\cos(\Omega T),\\
 \mathfrak g_{\rm KM}
    &=\mathfrak f_{\rm KM}
      -\frac{2\chi^2}{\nu\beta}\cos(\Omega T)
      -\frac{2\i\chi}{\nu}\sin(\Omega T).
 \end{aligned}
 \label{KM-tau}
\end{equation}
Consequently, \eqref{nls-tau-quotient} has the limit
\begin{equation}
 u_{\rm KM}
 =e^{2\i \nu^2t}\left[
 \nu-\frac{2\chi\{\chi\cos(\Omega T)+\i\beta\sin(\Omega T)\}}
          {\beta\cosh(2\chi X)-\nu\cos(\Omega T)}\right].
 \label{KM}
\end{equation}
This is the Kuznetsov--Ma breather. Since
$\beta^2-\chi^2=\nu^2$ and
$\mathfrak f_{\rm KM}\geq1-\nu/\beta>0$, it is nonsingular.
Its intensity period is $2\pi/\Omega=\pi/(2\beta\chi)$,
and it approaches $\nu e^{2\i \nu^2t}$ as $|X|\to\infty$.


\subsubsection*{Multibreather solution}

Take the real subfamily of \eqref{focus-data}, with distinct
$\theta_j=\nu p_j\in(0,\pi/4)$ and $c_j>0$. Here
$q_j=p_j+c$, $p_{N+j}=p_j+c$, and $q_{N+j}=p_j$.
Write $C=\diag(c_1,\ldots,c_N)$ and define
\begin{equation}
 \begin{aligned}
 \kappa_j&=\nu\cot\theta_j,\quad
 \lambda_j=\nu\tan\theta_j,\quad
 H_{ij}=\frac{\nu}{\sin(\theta_i+\theta_j)},\\
 E&=\diag(e^{-\kappa_jx-\i\kappa_j^2t})_{j=1}^N,\quad
 V=\diag(e^{\lambda_jx-\i\lambda_j^2t})_{j=1}^N,\\
 A_{ij}&=\frac{\nu}{\cos(\theta_i+\theta_j)}
       e^{-(\kappa_i-\lambda_j)x
                       -\i(\kappa_i^2-\lambda_j^2)t},\\
 B_+&=EHE^\dagger,\quad B_-=VHV^\dagger.
 \end{aligned}
 \label{dn-N-block-data}
\end{equation}
The full matrix and its discrete shifts have the limits
\begin{equation}
 \begin{aligned}
 \mathbb K_{\rm dn}&=\begin{pmatrix}A&B_+\\-B_-&A^\dagger\end{pmatrix},\\
 M_n&\longrightarrow
       \begin{pmatrix}C&0\\0&C\end{pmatrix}
       +T_{\rm dn}^{\,n}\mathbb K_{\rm dn}T_{\rm dn}^{\,n},\\
 T_{\rm dn}&=\diag(\tan\theta_1,\ldots,\tan\theta_N,
                         -\cot\theta_1,\ldots,-\cot\theta_N).
 \end{aligned}
 \label{dn-N-kernel-limit}
\end{equation}
Consequently, we have
\begin{equation}
 F_n^{\rm dn}=\lim_{m\to0}\det M_n=
 \det\!\left[
   \begin{pmatrix}C&0\\0&C\end{pmatrix}
       +T_{\rm dn}^{\,n}\mathbb K_{\rm dn}T_{\rm dn}^{\,n}\right].
 \label{dn-N-tau}
\end{equation}
Then
\begin{equation}
 \lim_{m\to0}u_N^{(\omega_1)}
    =u_N^{\rm dn,0}
    =\nu e^{2\i \nu^2t}\frac{F_1^{\rm dn}}{F_0^{\rm dn}}.
 \label{dn-N-limit}
\end{equation}
This is a plane-wave $N$-breather family; $N=1$ reproduces
\eqref{KM}. 

To verify positivity, the Cauchy conversion
\begin{equation}
 H_{ij}=\frac{(\nu/\sin\theta_i)(\nu/\sin\theta_j)}
                    {\kappa_i+\kappa_j}
 \label{nls-trig-Cauchy}
\end{equation}
shows that $H$, $B_+$ and $B_-$ are positive definite. Indeed,
$(\kappa_i+\kappa_j)^{-1}
=\int_0^\infty e^{-\kappa_i y}e^{-\kappa_j y}\,d y$.
With $L=C+A$, the Schur complement gives
\begin{equation}
 F_0^{\rm dn}
   =\det B_+\,\det(B_-+L^\dagger B_+^{-1}L)>0.
 \label{dn-N-positive}
\end{equation}

\subsection{Akhmediev continuation and the Peregrine limit}
\label{subsec:AB-Peregrine}
For $\chi=\i\gamma$, where $0<\gamma<\nu$,  set
$\beta=\sqrt{\nu^2-\gamma^2}$, $\Omega_{\rm AB}=4\beta\gamma$.
As $m\to0$, the one-breather formulas give
\begin{equation}
 \begin{aligned}
 \mathfrak f_{\rm AB}
    &=\cosh(\Omega_{\rm AB} T)-\frac\beta \nu\cos(2\gamma X),\\
 \mathfrak g_{\rm AB}
    &=\mathfrak f_{\rm AB}
      -\frac{2\gamma^2}{\nu^2}\cosh(\Omega_{\rm AB} T)
      -\frac{2\i\beta\gamma}{\nu^2}\sinh(\Omega_{\rm AB} T).
 \end{aligned}
 \label{AB-tau}
\end{equation}
This gives
the Akhmediev breather
\begin{equation}
 u_{\rm AB}=e^{2\i \nu^2t}\left[
 \nu-\frac{2\gamma\{\gamma\cosh(\Omega_{\rm AB} T)+\i\beta\sinh(\Omega_{\rm AB} T)\}}
          {\nu\cosh(\Omega_{\rm AB} T)-\beta\cos(2\gamma X)}\right].
 \label{AB-limit}
\end{equation}

Next 
let $\chi\to0$, so that $\beta\to\nu$.
The unshifted data in \eqref{dn-one-limit-tau} have temporal
center $t_\chi=\pi/\Omega=\pi/(4\beta\chi)$. At $t=t_\chi+T$,
the carrier $e^{2\i\nu^2t}$ contains the factor $e^{2\i\nu^2t_\chi}$,
which has no limit as $\chi\to0$. We remove this phase before taking the limit.
To keep $x_c$ fixed, choose the norming parameter in the
limiting determinant as
\begin{equation}
 c_1=C_0e^{-2\chi x_c}.
 \label{Peregrine-centering}
\end{equation}
Holding $c_1$ fixed would generally send the center to infinity.
For fixed $X,T$, the denominator has the expansion
\[
 \beta\cosh(2\chi X)-\nu\cos(4\beta\chi T)
   =\frac{\chi^2}{2\nu}
       (1+4\nu^2X^2+16\nu^4T^2)+O(\chi^4).
\]
The numerator correction is
$2\chi^2(1+4\i \nu^2T)+O(\chi^4)$, and therefore
\begin{equation}
 \begin{aligned}
  u_{\rm P}(X,T)
    &=\lim_{\chi\to0}e^{-2\i\nu^2t_\chi}\,
                       u_{\rm KM}(x_c+X,t_\chi+T)\\
    &=\nu e^{2\i\nu^2T}
       \left[1-\frac{4(1+4\i \nu^2T)}
                        {1+4\nu^2X^2+16\nu^4T^2}\right].
 \end{aligned}
 \label{Peregrine-limit}
\end{equation}
This is the Peregrine solution, with maximum modulus $3\nu$.

\subsection{The \texorpdfstring{$\cn$}{cn} family: bright-soliton limits}
\label{subsec:cn-limits}

\subsubsection*{One bright-soliton}

Take $c=\omega_1+\i\omega_2$, with the same fixed
$\theta=\nu p\in(0,\pi/4)$ and $c_1>0$. The paired points are now
$(p_1,p_2)=(p,p+\overline c)$ and $(q_1,q_2)=(p+c,p)$.
Define
\begin{equation}
 b=\nu\cot\theta,\quad C_1=\frac{\nu}{\sin2\theta},\quad
 x_c=\frac{\log(C_1/c_1)}b.
 \label{bright-data}
\end{equation}
Applying the half-period identities before taking $m\to0$ gives
\begin{equation*}
 m_{11}^{(0)},m_{22}^{(0)}\longrightarrow c_1,\quad 
 m_{12}^{(0)}\longrightarrow C_1e^{-2bx},\quad
 m_{21}^{(0)}\longrightarrow-C_1
 \end{equation*}
such that 
\begin{equation*}
 \det M_0\longrightarrow c_1^2+C_1^2e^{-2bx}.
\end{equation*}
Although $u_{0,\cn}\to0$, the numerator has the finite limit
\begin{equation}
 u_{0,\cn}\det M_1
       \longrightarrow 2c_1bC_1e^{-bx+\i b^2t}.
 \label{cn-one-num-limit}
\end{equation}
Taking the quotient yields
\begin{equation}
 \lim_{m\to0}u_1^{(\omega_1+\i\omega_2)}
    =u_{\rm bright}
    =b\sech\bigl(b(x-x_c)\bigr)e^{\i b^2t}.
 \label{bright-limit}
\end{equation}
This is a bright soliton on zero background.

\subsubsection*{The $N$-bright soliton}

For \eqref{focus-data}, take
$\theta_j=\nu p_j\in(0,\pi/4)$ and $\kappa_j=\nu\cot\theta_j$.
Here $q_j=p_j+c$, $p_{N+j}=p_j+\overline c$, and $q_{N+j}=p_j$.
The denominator becomes
\begin{equation}
 M_0\longrightarrow
     \begin{pmatrix}C&EHE^\dagger\\-H&C\end{pmatrix},\quad
 \frac{\det M_0}{(\det C)^2}
   \longrightarrow
     \det(I+C^{-1}EHE^\dagger C^{-1}H).
 \label{cn-N-Schur}
\end{equation}
To convert this expression to the classical Cauchy form, we set
\begin{equation}
 \begin{aligned}
 C_{ij}^{\rm br}&=\frac1{\kappa_i+\kappa_j},\quad
 \calE_j^{\rm br}=\frac{\nu^2}{c_j\sin^2\theta_j}
                           e^{-\kappa_jx+\i\kappa_j^2t},\\
 A_{ij}^{\rm br}&=\frac{\calE_i^{\rm br}\overline{\calE_j^{\rm br}}}
                          {\kappa_i+\kappa_j},\quad
 Q_{\rm br}=I_N+A^{\rm br}C^{\rm br},\\
 \mathbf e&=(\calE_1^{\rm br},\ldots,\calE_N^{\rm br})^{\mathsf T},
 \quad\mathbf1=(1,\ldots,1)^{\mathsf T}.
 \end{aligned}
 \label{bright-N-data}
\end{equation}
Inserting \eqref{nls-trig-Cauchy} into \eqref{cn-N-Schur},
using diagonal similarity and $\det(I+AB)=\det(I+BA)$, gives
\begin{equation}
 f_{\rm br}=\det Q_{\rm br}
     =\lim_{m\to0}\frac{\det M_0}{(\det C)^2}.
 \label{bright-N-den}
\end{equation}
The row and column factors in \eqref{nls-trig-Cauchy} produce
exactly the norming factor $\nu^2/(c_j\sin^2\theta_j)$ in
\eqref{bright-N-data}.
For the numerator, we have
\begin{equation}
 g_{\rm br}
   :=\lim_{m\to0}
          \frac{u_{0,\cn}\det M_1}{(\det C)^2}
    =\det\begin{pmatrix}
          Q_{\rm br}&\mathbf e\\-\mathbf1^{\mathsf T}&0
         \end{pmatrix}.
 \label{bright-N-num}
\end{equation}
Hence
\begin{equation}
 \lim_{m\to0}u_N^{(\omega_1+\i\omega_2)}
    =u_N^{\rm cn,0}
    =\frac{g_{\rm br}}{f_{\rm br}}
 \label{bright-N-field}
\end{equation}
This is the standard bright-soliton Gram form for the selected
real spectral data \cite{Hirota2004}. 

The Cauchy matrix $C^{\rm br}$ and the matrix
$A^{\rm br}=\diag(\calE_j^{\rm br})C^{\rm br}
\diag(\overline{\calE_j^{\rm br}})$ are positive definite.
Therefore
\begin{equation}
 f_{\rm br}
   =\det\!\left(I_N+(C^{\rm br})^{1/2}A^{\rm br}
                                  (C^{\rm br})^{1/2}\right)>0.
 \label{bright-N-positive}
\end{equation}
The limiting tau functions satisfy
\begin{equation}
 (\i D_t+D_x^2)g_{\rm br}\cdot f_{\rm br}=0,\quad
 D_x^2f_{\rm br}\cdot f_{\rm br}
                  =2g_{\rm br}\overline{g_{\rm br}}.
 \label{bright-N-bilinear}
\end{equation}
For $N=1$, $f_{\rm br}=1+|\calE_1^{\rm br}|^2/(4\kappa_1^2)$
and $g_{\rm br}=\calE_1^{\rm br}$, which recover
\eqref{bright-limit}.

\subsubsection*{The double-pole limit of the fundamental rogue wave}
\label{subsubsec:cn-double-pole}

We now take $m\to1^-$ in the rogue-wave family of
Section~\ref{sec:nls-rogue}, with $\nu>0$ fixed. The seed has the limit
\begin{equation}
 u_{0,\cn}(x,t)\longrightarrow
 \nu\sech(\nu x)e^{\i\nu^2t}.
 \label{cn-pole-seed-limit}
\end{equation}
For the fundamental rogue wave, choose $c=\omega_1+\i\omega_2$,
$a=c/2$ and $a_1=0$, and put $X=\nu x$, $T=\nu^2t$.
The full field has the double-pole limit
\begin{equation}
 \lim_{m\to1^-}u_{1,\cn}^{\rm rw}(x,t;m)
 =U_2(x,t)
 =2\nu e^{\i T}
 \frac{(1+2\i T)\cosh X-X\sinh X}
      {\cosh^2X+X^2+4T^2}.
 \label{cn-double-pole-limit}
\end{equation}
The denominator is strictly positive, $U_2(0,0)=2\nu$, and
$U_2(x,t)\to0$ as $|x|\to\infty$ with $t$ fixed.
Thus the full rogue wave degenerates into a second-order pole
bright soliton, whereas the seed alone gives
\eqref{cn-pole-seed-limit}. This is consistent with the
two-soliton interpretation of the fundamental $\cn$ rogue-wave
limit in \cite[Section~3(d)]{ChenPelinovsky2018}. Multiple-pole
solutions and their construction by coalescing soliton parameters
are also discussed in \cite{ZhangChenGuo2022MultiplePole}.

\subsubsection*{The centered $N$-pole determinant}
\label{subsubsec:cn-N-pole}

For $N\geq2$, let $u_{N-1,\cn}^{\rm rw}$ denote the rogue wave
of order $N-1$ in Theorem~\ref{thm:nls-rogue}, with
\begin{equation}
 c=\omega_1+\i\omega_2,\quad a=c/2,\quad
 a_1=\cdots=a_{2N-3}=0.
 \label{cn-pole-centered-data}
\end{equation}
Define the dimensionless spectral variables
$\lambda,\mu$ independently and set
\begin{equation}
 \begin{aligned}
 \mathcal K(\lambda,\mu;X,T)
 &=\frac{2\cosh\!\left[(\lambda+\mu)X
                       +2\i(\lambda^2-\mu^2)T\right]}
         {\lambda+\mu},\\
 (\mathcal M_N)_{ij}
 &=\left.
   \frac{\partial_\mu^i\partial_\lambda^j}{i!j!}
   \mathcal K(\lambda,\mu;X,T)
   \right|_{\lambda=\mu=1/2},\quad 0\leq i,j\leq N-1.
 \end{aligned}
 \label{cn-pole-Gram}
\end{equation}
The indices here start at zero. Define the column vectors
$\mathbf p_N=(p_0,\ldots,p_{N-1})^{\mathsf T}$ and
$\mathbf q_N=(q_0,\ldots,q_{N-1})^{\mathsf T}$ by
\begin{equation}
 \begin{aligned}
 e^{(X+2\i T)z+2\i Tz^2}&=\sum_{j\geq0}p_jz^j,\\
 e^{(-X+2\i T)z+2\i Tz^2}&=\sum_{j\geq0}q_jz^j.
 \end{aligned}
 \label{cn-pole-border-series}
\end{equation}
These are elementary Schur polynomials with only the first two
arguments nonzero. The centered $N$-pole solution is
\begin{equation}
 \begin{aligned}
 U_N(x,t)=2\nu e^{\i T}\frac{g_N}{f_N}, \quad f_N&=\det\mathcal M_N,\quad
 g_N=\det\begin{pmatrix}
        \mathcal M_N&\mathbf q_N\\
        -\mathbf p_N^{\mathsf T}&0
       \end{pmatrix},
 \end{aligned}
 \label{cn-N-pole-field}
\end{equation}
and the elliptic degeneration is
\begin{equation}
 \lim_{m\to1^-}u_{N-1,\cn}^{\rm rw}(x,t;m)=U_N(x,t).
 \label{cn-rogue-N-pole-limit}
\end{equation}
The limit is taken on compact subsets of the real $(x,t)$-plane,
with the centered data \eqref{cn-pole-centered-data} fixed.
Formula~\eqref{cn-N-pole-field} gives the canonical centered
multiple-pole family; it does not assert the same limit for
arbitrary $m$-dependent rogue-wave phase parameters.

\subsection{The \texorpdfstring{$\sn$}{sn} family: a translated plateau and dark solitons}
\label{subsec:sn-limits}

\subsubsection*{The background and the spectral normalization}

For the spectral parameter in the defocusing case  \eqref{defocus-data}, the limit $m\to1$
at fixed $x$ retains the black-soliton seed
$\nu\tanh(\nu x)e^{-2\i \nu^2t}$. To obtain a constant background,
translate the whole elliptic solution by $x\mapsto x+R(m)$, where
\begin{equation}
 R(m)=\frac{K(m)}{2\nu}=\frac{\omega_1}{2}\longrightarrow\infty,
 \quad
 u_{0,\sn}(x+R(m),t)\longrightarrow \nu e^{-2\i \nu^2t}.
 \label{plateau-shift}
\end{equation}

Here $c=\i\omega_2\to\i\pi/(2\nu)$, and
\begin{equation}
 \begin{aligned}
 \sigma(z)&\longrightarrow \nu^{-1}e^{-\nu^2z^2/6}\sinh(\nu z),\\
 \zeta(z)&\longrightarrow-\frac{\nu^2z}{3}+\nu\coth(\nu z),\\
 \wp(z)&\longrightarrow\frac{\nu^2}{3}+\nu^2\csch^2(\nu z).
 \end{aligned}
 \label{hyper-degeneration}
\end{equation}
Keep distinct admissible spectral parameters
$p_j(m)=k_j+\epsilon_jc(m)/2$, with fixed $k_j>0$ and
$\epsilon_j=\pm1$, and set
\begin{equation}
 \begin{aligned}
 w_j&=\nu\coth\!\left(\nu k_j+\frac{\epsilon_j\i\pi}{4}\right)
            =\alpha_j+\i\beta_j,\\
 \alpha_j&>0,\quad |w_j|=\nu,\quad
 \xi_j(m)=w_jR(m)-\log(w_j+\nu)+\xi_{j0}.
 \end{aligned}
 \label{dark-N-data}
\end{equation}
The constants $\xi_{j0}\in\C$ are arbitrary, the positive
$c_j$ in \eqref{defocus-data} are held fixed, and the logarithms
are chosen consistently. Use these $\xi_j(m)$ in the phase constants
$\gamma_{ij}$ of Theorem~\ref{thm:defocusing}. 

For the limiting points
$p_j^*=k_j+\epsilon_j\i\pi/(4\nu)$ and
$v=p_i^*+\overline{p_j^*}$, the shifted kernel contains
\begin{equation}
 \nu[1+\coth(\nu v)]
       =\frac{(w_i+\nu)(\overline w_j+\nu)}{w_i+\overline w_j}.
 \label{dark-Cauchy-conversion}
\end{equation}
The half-period identities are applied before $R(m)$ diverges.
After cancellation of the Gaussian factors, the spatial and
temporal exponential is
\[
 e^{-(w_i+\overline w_j)(x+R)
                  -\i(w_i^2-\overline w_j^{\,2})t}.
\]
The constants in \eqref{dark-N-data} cancel $R$ and the factors
$w_i+\nu$ in \eqref{dark-Cauchy-conversion}. The retained shift
contributes $-\overline w_j/w_i$ after its Gaussian factor is
combined with that of the kernel. Dividing row $i$ and column $j$
by $\sqrt{c_i}$ and $\sqrt{c_j}$, respectively, gives the entrywise
limit of the normalized full matrix:
\begin{equation}
 \frac{m_{ij}^{(n)}(x+R(m),t)}{\sqrt{c_ic_j}}
   \longrightarrow\delta_{ij}
    +\left(-\frac{\overline w_j}{w_i}\right)^n
       \frac{\calE_i\overline{\calE_j}}{w_i+\overline w_j},
 \quad
 \calE_j=\frac{e^{-w_jx-\i w_j^2t+\xi_{j0}}}{\sqrt{c_j}}.
 \label{dark-kernel-limit}
\end{equation}

\subsubsection*{One-dark soliton}

For $N=1$, let $w=\alpha+\i\beta$, so that
$\alpha^2+\beta^2=\nu^2$, and put
\begin{equation}
 \eta=-2\alpha(x-2\beta t)+2\Re\xi_{10}-\log(2\alpha c_1),
 \quad
 x_c=\frac{2\Re\xi_{10}-\log(2\alpha c_1)}{2\alpha}.
 \label{dark-one-data}
\end{equation}
Then the limiting field is
\begin{equation}
 u_{\rm dark}=\nu e^{-2\i \nu^2t}
                \frac{1-(\overline w/w)e^\eta}{1+e^\eta}.
 \label{dark-limit}
\end{equation}
Equivalently,
\begin{equation}
 \begin{aligned}
 u_{\rm dark}
    &=\frac \nu w\left[
       \alpha\tanh\!\bigl(\alpha(x-2\beta t-x_c)\bigr)+\i\beta
                    \right]e^{-2\i \nu^2t},\\
 |u_{\rm dark}|^2
    &=\nu^2-\alpha^2\sech^2\!\bigl(\alpha(x-2\beta t-x_c)\bigr).
 \end{aligned}
 \label{dark-tanh}
\end{equation}
The speed is $2\beta$ and the minimum intensity is $\beta^2$.
The black soliton is obtained by continuity at $\beta=0$.

\subsubsection*{The $N$-dark soliton}

For arbitrary finite $N$, the row and column normalization gives
\[
 F_n^{\rm dark} =\lim_{m\to1}
       \frac{\det M_n(x+R(m),t)}{\prod_{j=1}^N c_j} =  \det_{1\leq i,j\leq N}\left[
       \delta_{ij}+
       \left(-\frac{\overline w_j}{w_i}\right)^n
       \frac{\calE_i\overline{\calE_j}}{w_i+\overline w_j}\right].
\]
With the
translation and phase normalization
\eqref{plateau-shift}--\eqref{dark-N-data},
\begin{equation}
 \lim_{m\to1}u_N^{(\i\omega_2)}(x+R(m),t)
    =u_N^{\rm dark}
    =\nu e^{-2\i \nu^2t}\frac{F_1^{\rm dark}}{F_0^{\rm dark}}.
 \label{dark-N}
\end{equation}
The Cauchy kernel in $F_0^{\rm dark}$ is Hermitian
positive definite for distinct $w_j$, since
\[
 \frac{\calE_i\overline{\calE_j}}{w_i+\overline w_j}
   =\int_0^\infty
       \calE_i e^{-w_i y}\,
       \overline{\calE_j e^{-w_j y}}\,d y.
\]
Consequently $F_0^{\rm dark}>0$.
Conjugation gives $F_{-1}^{\rm dark}=\overline{F_1^{\rm dark}}$,
and the limiting bilinear equations are
\begin{equation}
 \begin{aligned}
 (\i D_t+D_x^2)F_1^{\rm dark}\cdot F_0^{\rm dark}&=0,\\
 (D_x^2-2\nu^2)F_0^{\rm dark}\cdot F_0^{\rm dark}
     &=-2\nu^2F_1^{\rm dark}\overline{F_1^{\rm dark}}.
 \end{aligned}
 \label{dark-N-bilinear}
\end{equation}
They give the defocusing NLS equation for \eqref{dark-N}.



\bibliographystyle{unsrtnat}
\bibliography{citeNLSToda}
\end{document}